\documentclass[11pt,a4paper,twocolumn]{article}

\usepackage[T1]{fontenc}
\usepackage[utf8]{inputenc}
\usepackage[english]{babel}
\usepackage{amsmath}
\usepackage{graphicx}
\usepackage[version=4]{mhchem}
\usepackage{upgreek}
\usepackage{textgreek}
\usepackage{booktabs}
\usepackage{array}
\usepackage{pdflscape}
\usepackage[expansion=false]{microtype}
\usepackage{setspace}
\usepackage[margin=2.5cm]{geometry}
\usepackage{xurl}
\usepackage[colorlinks=true,allcolors=blue]{hyperref}
\usepackage[labelfont=bf,font=small]{caption}
\usepackage{authblk}
\usepackage[numbers,sort&compress]{natbib}

\usepackage{sansmath}
\sansmath

\newcommand{\SsS}{\mathcal{S}_{\mathrm{S}}}
\newcommand{\SsV}{\mathcal{S}_{\mathrm{V}}}

\title{\bfseries\LARGE Architecting water into silicon and silica}

\author[1,2]{Manfred~May}
\author[1,2]{Philipp~Timm}
\author[3]{Maria~Isabelle~Maiwald}
\author[3]{Serhan~Acikgöz}
\author[3,4]{Dirk~Herzog}
\author[5]{Jingxuan~Zeng}
\author[6]{Imke~Greving}
\author[2,6,7]{Sami~Wirtensohn}
\author[8,9]{Berit~Zeller-Plumhoff}
\author[10]{Andreas~Moschallski}
\author[10]{Arne~Speerforck}
\author[3,4]{Ingomar~Kelbassa}
\author[5]{Michael~Fröba}
\author[11]{Howard~A.~Stone}
\author[1,2]{Manuel~Brinker}
\author[1,2,12,13]{Patrick~Huber}

\affil[1]{Institute for Materials and X-ray Physics, Hamburg University of Technology, Hamburg, Germany}
\affil[2]{Centre for X-ray and Nano Science CXNS, Deutsches Elektronen-Synchrotron DESY, Hamburg, Germany}
\affil[3]{Institute for Industrialization of Smart Materials, Hamburg University of Technology, Hamburg, Germany}
\affil[4]{Fraunhofer Research Institution for Additive Manufacturing Technologies IAPT, Hamburg, Germany}
\affil[5]{Institute of Inorganic and Applied Chemistry, University of Hamburg, Hamburg, Germany}
\affil[6]{Institute of Materials Physics, Helmholtz-Zentrum Hereon, Geesthacht, Germany}
\affil[7]{Research Group Biomedical Imaging Physics, Department of Physics, TUM School of Natural Sciences \& \newline Munich Institute of Biomedical Engineering, Technical University of Munich, Garching, Germany}
\affil[8]{Data-Driven Analysis and Design of Materials, Faculty of Mechanical Engineering and Marine Technologies, \newline University of Rostock, Rostock, Germany}
\affil[9]{Institute of Metallic Biomaterials, Helmholtz-Zentrum Hereon, Geesthacht, Germany}
\affil[10]{Institute for Technical Thermodynamics, Hamburg University of Technology, Hamburg, Germany}
\affil[11]{Department of Mechanical and Aerospace Engineering, Princeton University, Princeton, NJ, USA}
\affil[12]{Centre for Molecular Water Science CMWS, Deutsches Elektronen-Synchrotron DESY, Hamburg, Germany}
\affil[13]{United Nations University Hub on Engineering to Face Climate Change at the Hamburg University of Technology, \newline United Nations University Institute for Water, Environment and Health, Hamburg, Germany}
\date{}

\renewcommand{\topfraction}{0.9}

\renewcommand{\bottomfraction}{0.8}
\renewcommand{\textfraction}{0.07}
\renewcommand{\floatpagefraction}{0.85}

\makeatletter
\DeclareRobustCommand{\figcite}[1]{{\@fileswfalse\cite{#1}}}
\DeclareRobustCommand{\figcitenum}[1]{{\@fileswfalse\citenum{#1}}}
\makeatother
\newcolumntype{L}[1]{>{\raggedright\arraybackslash}p{#1}}
\newcolumntype{C}[1]{>{\centering\arraybackslash}p{#1}}
\makeatletter
\renewcommand\@seccntformat[1]{%
  \expandafter\ifx\csname the#1\endcsname\thesection\else\csname the#1\endcsname\quad\fi}
\let\orig@l@section\l@section
\renewcommand\l@section[2]{\orig@l@section{\let\numberline\@gobble#1}{#2}}
\makeatother
\begin{document}
\maketitle

\begin{abstract}
\noindent
\textbf{Biological materials derive a wide range of functions from a few abundant elements, often by integrating water as a working fluid into hierarchical architectures\cite{Wegst2015,Eder2018,Ball1999}. Engineered materials, by contrast, are usually designed through composition and treat water as a processing medium or an external operating environment\cite{Dargaville2022}. Here we combine scalable additive manufacturing and self-organized porosity\cite{Martin2017,Erlebacher2001} to vascularize freeform silicon and silica monoliths through a hydraulically connected hierarchy spanning seven orders of magnitude. Laser-printed networks program centimetre-scale transport, while nanopores generate capillary suction and a large internal interface. This division of labour decouples liquid delivery from interfacial area, overcoming the trade-off imposed by a single pore size\cite{Vincent2024}. Water traverses three centimetres of a vascularized monolith in nine minutes, versus twelve hours in benchmark nanoporous glass\cite{Gruener2009,Sanchez2024}, and rewiring a printed, tree-shaped monolith changes its filling time sixfold. With mesoporous walls, water activates the internal interface about 80 times faster than in the benchmark, about seven times beyond the ideal capillary-bundle limit. Rapid delivery sustains pump-free cooling and drives reversible expansion: the monolith expands three times as far as the benchmark, in minutes rather than hours. Hierarchical vascularization integrates water as a working fluid into rigid inorganic matter. Using the two most abundant elements of Earth's crust and the most abundant liquid on the planet's surface, it establishes architecture, rather than composition, as the design principle for water-driven materials. Carrying heat, ions, protons and dissolved molecules, water could become for such materials what electrons are for electronics: the internal carrier through which architecture acquires function.}

\end{abstract}
\vspace{0.5cm}

\begin{figure*}[htbp]
\centering
\includegraphics[width=\linewidth]{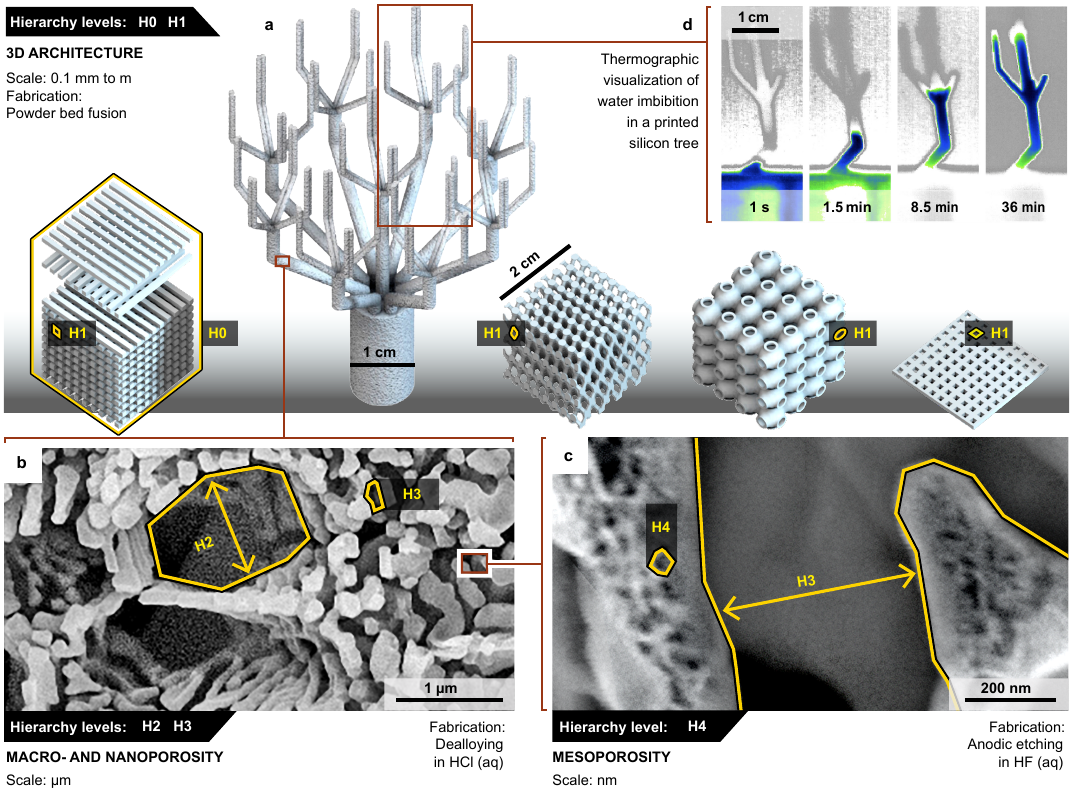}
\caption{\textbf{Hierarchical vascularization separates water delivery from interfacial function.} \textbf{a}, Laser powder-bed fusion defines the macroscopic hydraulic
topology (H0/H1): a tree is the principal architecture. Grid, gyroid, Schwarz--P and planar lattices show the route is not tied to one geometry.
\textbf{b}, Dealloying converts the printed Al--Si precursor into bicontinuous silicon: micrometre cavities (H2) carry water, the nanoporous
framework (H3) generates capillary suction and interfacial area. \textbf{c}, Electrochemical porosification adds mesopores (H4)
inside the ligaments. \textbf{d}, Infrared thermography reveals water climbing an opaque silicon tree (Si10) as a cold front.}
\label{fig:architecture}
\end{figure*}
\begin{figure*}[!t]
\centering
\includegraphics[width=\linewidth]{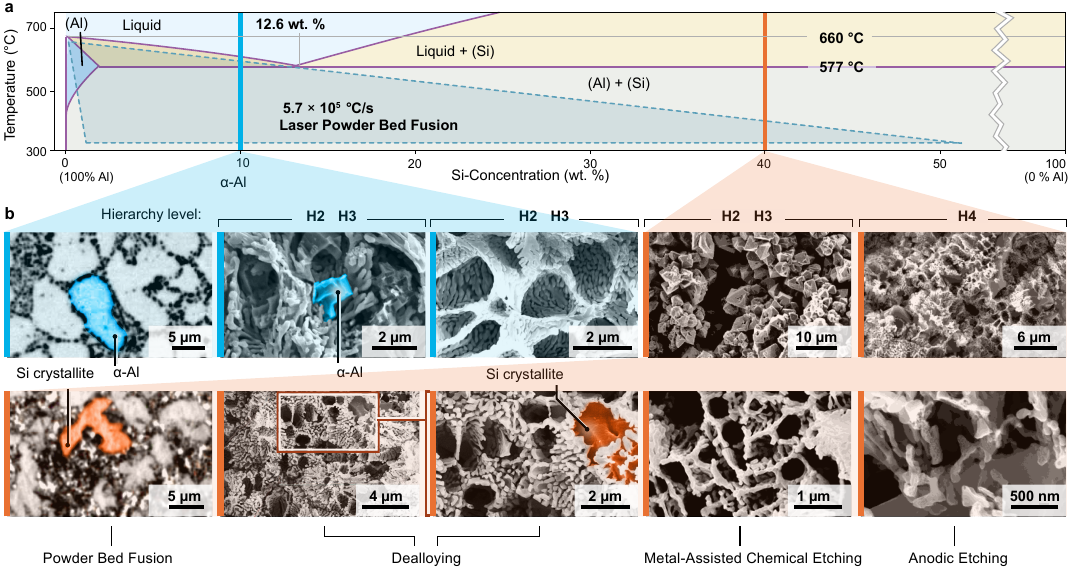}
\caption{\textbf{Printing and dealloying create a vascular silicon hierarchy.}
\textbf{a}, Equilibrium Al--Si phase diagram (solid lines; adapted from ref.~\figcitenum{MurrayMcAlister1984}) and kinetic diagram under laser powder-bed fusion conditions at the indicated cooling rate (dashed lines; calculated after ref.~\figcitenum{Katti2025}). Rapid solidification produces micrometre-scale primary $\alpha$-Al cells in AlSi10Mg (blue). AlSi40 (orange) contains primary Si crystallites. These solidification structures template the subsequent pore hierarchy.
\textbf{b}, Dealloying converts the printed precursor into bicontinuous silicon (H2/H3). Anodic etching adds mesopores within the ligaments (H4) while preserving the framework. The alternative metal-assisted chemical etching (MACE) route, which adds no mesopores, is described in Supplementary Note~1. Both etching routes are shown for Si40.}
\label{fig:manufacturing}
\end{figure*}
Water inside a porous solid can couple transport to deformation, heat removal and interfacial chemistry. It can swell a solid skeleton\cite{Sanchez2024}, replenish an evaporating exterior and mediate reactions at internal surfaces\cite{Ball1999}. Biological tissues exploit these couplings together\cite{Wegst2015,Eder2018}. Engineered inorganic materials more often transport, store or exclude water\cite{Dargaville2022}. Yet electrochemical\cite{SimonGogotsi2008} and electrochemo-mechanical energy conversion\cite{Biener2009,Brinker2022}, hydrovoltaics\cite{Zhang2018}, sorption\cite{Kim2017} and evaporative cooling all require rapid delivery to an extended interface\cite{Thelen2026}. Microelectronics is already moving its coolant into the silicon itself: microchannels co-designed with the device now cool the chip from within\cite{vanErp2020}.

Such channels deliver rapidly but wet little surface, whereas nanopores offer vast surface but deliver slowly. No single pore size optimizes both. Large pores conduct, small pores pull and provide area: the capillary imbibition rate grows with pore radius $r$, while the internal area per unit volume falls as $1/r$. In a homogeneous porous solid, faster delivery therefore comes at the expense of internal surface area\cite{Gheorghiu2004,Nakanishi2007}. Plants resolve this trade-off with a hierarchical architecture: wide conduits transport water over metres, finer structures generate capillary pressure and area, and branched networks route the flow\cite{Wheeler2008,Stroock2014,Zheng2017}.

Reproducing this division of labour in an engineered solid requires three things at once: a designed network at the centimetre scale, nanometre pores that generate suction and interface, and a continuous liquid path between them. Existing routes provide two at most. Printed polymer lattices position gas--liquid interfaces deterministically\cite{Truby2016,Dudukovic2021,Mueller2018}, and laser-printed metal wicks combine designed channels with process-induced pores\cite{Peng2025,Kodio2026}, but their finest features remain micrometres to hundreds of micrometres wide, too coarse for megapascal suction, a large internal interface or a mechanical response to wetting. Bidisperse porous layers with vascular structure do couple wide and narrow pores\cite{Vincent2024,gries_waferscale_2023}, but only as planar, wafer-bound films without a three-dimensional network. Printed nanoporous gold, glasses and ceramics combine shape with fine porosity\cite{Zhu2018,Moore2020,Putz2018,Yu2025}, yet as millimetre-scale objects from specialty inks whose pores have not been put to work by capillary flow. Printed silica glass loses its porosity on sintering\cite{Kotz2017}, ink-printed silicon microlattices sinter to coarse pores\cite{Moser2021}, and dealloying of laser-melted AlSi10Mg has been confined to the surface\cite{Jeong2025}. Printed sorbent frameworks that pair fractal channels with nanopores accelerate sorption tenfold, but are fed by vapour, not liquid\cite{Bai2026}. What is missing is a scalable route to a solid in which a designed macroscopic network feeds self-organized nanoporosity with liquid water by capillarity alone, so that transport and interface are assigned to distinct but hydraulically connected levels.

Here we vascularize silicon and silica across seven orders of magnitude, from centimetre-scale printed networks to nanometre-scale pores. Laser powder-bed fusion of a standard aluminium--silicon alloy sets the macroscopic topology, many parts per build. Dealloying, electrochemical porosification, oxidation and pseudomorphic transformation add finer, hydraulically connected levels in batch steps that keep the printed shape, and the thin walls let oxidation convert silicon throughout into silica. Local imbibition still follows classical Lucas--Washburn $\sqrt{t}$ kinetics, but topology determines where and when water arrives. By adding mesoporous walls to a rapidly supplied network, the complete hierarchy surpasses the ideal capillary-bundle limit of a single pore size and turns autonomous water transport into evaporative cooling at the exterior and rapid expansion at the internal interface.

\begin{figure*}[t]
\includegraphics[width=\linewidth]{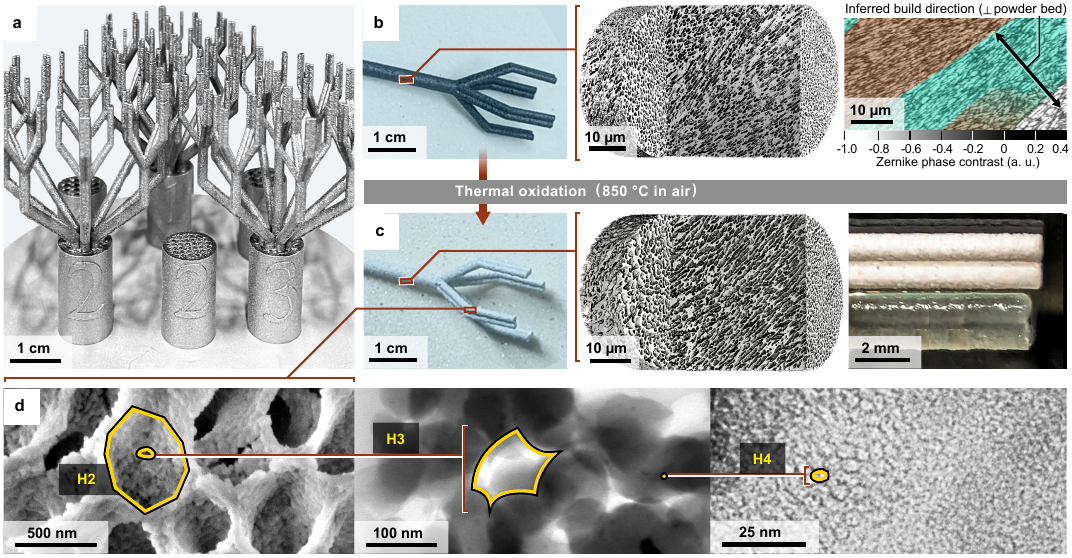}
\caption{\textbf{Oxidation preserves vascular pathways, while mesostructuring multiplies interfacial area.}
\textbf{a}, Al--Si trees printed in one build. \textbf{b,c}, Si10 tree before (\textbf{b}) and after (\textbf{c}) oxidation at 850\,\textdegree C, with X-ray nanotomography renderings of a strut. In \textbf{b}, directional dark-field imaging resolves the pore orientation relative to the build direction. In \textbf{c}, glycerol renders the oxidized rods transparent, showing that liquid reaches the whole pore space. X-ray diffraction detects no remaining crystalline silicon (Extended Data Fig.~\ref{fig:PXRD_pristine}).
\textbf{d}, Electron micrographs of the Silica10 framework (left), a dense Silica10 ligament (centre) and a Silica10Meso ligament with ordered MCM-41-type mesopores (right), which raise the volumetric interfacial area 37-fold. Centre and right show different specimens, not a magnified view.}
\label{fig:oxidation}
\end{figure*}

\subsection*{Vascularizing silicon and silica}
We construct the hierarchy sequentially (Figs.~\ref{fig:architecture} and~\ref{fig:manufacturing}).\nocite{MurrayMcAlister1984,Katti2025} Laser powder-bed fusion (PBF-LB/M) defines the body (H0) and its network of struts and cells (H1). A tree is the principal test geometry: all its struts lie at the surface, where thermography can follow the water, and its single junction makes the effect of topology readable. Grids, gyroids, Schwarz--P structures and planar lattices show that the route is not tied to this geometry (Fig.~\ref{fig:architecture}a, Extended Data Fig.~\ref{fig:printing}, Methods and Supplementary Table~4). Their transport is not analysed here. Near-eutectic AlSi10Mg and hypereutectic AlSi40 provide distinct solidification templates for the finer levels, whose dimensions can be tuned through the laser scan velocity (Methods).

At the cooling rates of PBF-LB/M, AlSi10Mg departs strongly from equilibrium solidification: the kinetic Al--Si diagram shifts the effective eutectic towards lower temperature and higher silicon content, favouring micrometre-scale primary $\alpha$-Al cells (Fig.~\ref{fig:manufacturing}a). AlSi40 instead contains primary Si crystallites. Aluminium is then removed by selective dealloying\cite{Erlebacher2001}, which preserves the printed topology in trees and lattice cubes alike. Dealloyed AlSi10Mg and AlSi40 are denoted Si10 and Si40, and their oxidized forms Silica10 and Silica40. The Al-rich regions become micrometre cavities (H2), while the Al--Si eutectic becomes an interconnected framework (H3) with 50--200~nm silicon ligaments and inter-ligament gaps of tens of nanometres (Fig.~\ref{fig:manufacturing}b, Extended Data Figs.~\ref{fig:pref_ori}--\ref{fig:delamination} and Supplementary Tables~2 and~3).

A further level (H4) can be introduced within the ligaments by electrochemical porosification (Methods). Anodic etching adds mesopores while preserving the coral-like H2/H3 framework and increases the specific surface area of Si40 by 44\% (Fig.~\ref{fig:manufacturing}b and Extended Data Figs.~\ref{fig:MACEandAE} and~\ref{fig:PXRD_pristine}).

\begin{figure*}[tbp]
\centering
\captionsetup{font=footnotesize}
\includegraphics[width=\linewidth]{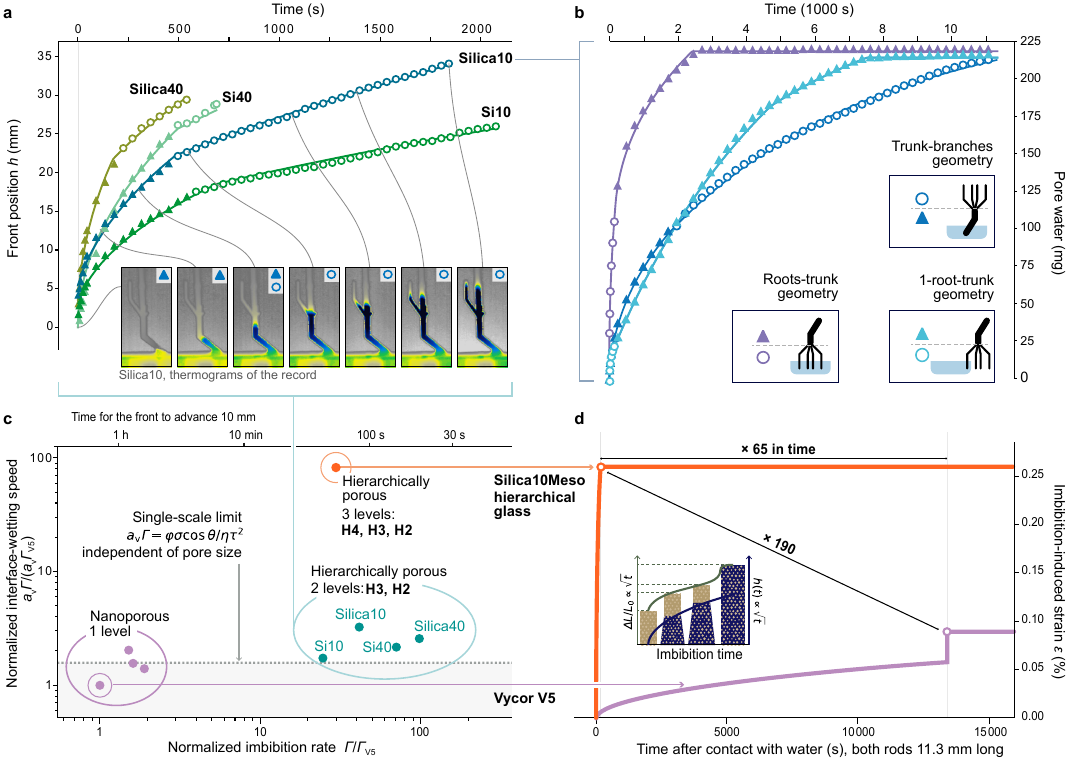}
\caption{\textbf{Hierarchical vascularization programs transport and accelerates interfacial function.}
\textbf{a}, Capillary rise in four vascularized trees, tracked by infrared thermography.  Lines, network fit. Inset, thermograms of the Silica10 record.
\textbf{b}, Water uptake by a Silica10 tree fed through its trunk, one root or four roots. Lines, one parameter set of the network model for all three wirings.
\textbf{c}, Hydraulic design map: interface-wetting speed $a_v\Gamma$ against imbibition rate $\Gamma$, both normalized to Vycor 7930 V5. Violet, single-scale nanoporous references (Supplementary Table~1). Top axis, time for the front to advance 10~mm. The dotted line is the single-scale limit for the porosity and tortuosity of Vycor. Recalculated for the porosity of Silica10Meso with the same tortuosity, this limit lies 24-fold below its measured value, and the ideal capillary-bundle limit $\varphi\sigma/\eta$ ($\tau=1$, $\theta=0$) 6.8-fold below (Supplementary Note~2).
\textbf{d}, Water-triggered strain of a Silica10Meso rod and of Vycor 7930. Inset, the strain follows the filling height.}
\label{fig:imbibition}
\end{figure*}

Thermal oxidation at $850\,^\circ$C converts Si10 fully into silica and produces a partially oxidized Si--SiO$_2$ structure from Si40, in which a silicon core remains. Full conversion follows from the hierarchy: within days at $850\,^\circ$C, oxidation consumes some tens of nanometres of silicon, a surface layer on a bulk wafer but the half-width of every ligament here. The vascular network matters here a second time: oxygen reaches the interior of the centimetre-sized monolith through the same open pores that later carry water, so every ligament oxidizes from its own surface, whereas a dense part of the same shape would acquire only an oxide skin. Both oxidized architectures retain the macroscopic and micrometre-scale pore hierarchy (Fig.~\ref{fig:oxidation}a--c, Extended Data Fig.~\ref{fig:PSD} and Methods). For Silica10, X-ray nanotomography
and refractive-index matching confirm that the resulting silica remains a
continuously interconnected porous monolith throughout the struts (Fig.~\ref{fig:oxidation}c, Methods and Supplementary Tables~2 and~3).

In silica, the same level (H4) is reached pseudomorphically. In alkaline cetyltrimethylammonium bromide (CTAB), silica dissolves and reprecipitates locally around surfactant micelles (Methods). Calcination removes the template and leaves an ordered MCM-41-type mesopore system. The resulting Silica10Meso retains the external form and coarser conduits, but raises the BET area from 33 to 606~m$^2$\,g$^{-1}$ and the volumetric interfacial area from 13.6 to 500~m$^2$\,cm$^{-3}$ (Fig.~\ref{fig:oxidation}d, Extended Data Fig.~\ref{fig:sorption}).

Printing and dealloying therefore establish the delivery network, whereas electrochemical porosification, oxidation and pseudomorphic transformation mainly set the chemistry and area of the interface it supplies.

\subsection*{Printed topology programs capillary rise}

We brought each architecture into contact with a water reservoir and followed the water by infrared thermography. Porous silicon provides no useful optical contrast on filling, but evaporation cools the newly wetted surface, so the water appears as a cold front in both light-absorbing silicon and light-scattering silica (Fig.~\ref{fig:architecture}d and Extended Data Fig.~\ref{fig:gamma_trunk}). The same records therefore capture transport and the cooling it delivers. Hydrophilic silicon, through its native oxide, and silica generate concave menisci and megapascal-scale negative Laplace pressures\cite{Huber2015}. Within a uniform section before a junction, the front follows the capillary-viscous Lucas--Washburn law established for water in nanopores\cite{Gruener2009}, $h^2-h_0^2=\Gamma(t-t_0)$, where $h_0$ and $t_0$ account for the initial contact condition, with trunk rates $\Gamma=0.52\pm0.07$ to $2.08\pm0.38$~mm$^2$\,s$^{-1}$ (Fig.~\ref{fig:imbibition}a). Bifurcation and evaporation alter the later trajectory, but the local capillary law persists. Gravity is negligible on this scale (Methods and Supplementary Note~3).

Pore architecture and wall chemistry set the local rate. Silica40 is fastest, whereas the more porous Si10 is slowest. Oxidation increases $\Gamma$ by factors of 1.7 (Si10 to Silica10) and 1.4 (Si40 to Silica40). Adding ordered wall mesopores slows imbibition only moderately: water rises in a Silica10Meso rod at $0.61$~mm$^2$\,s$^{-1}$, compared with $0.88$~mm$^2$\,s$^{-1}$ in Silica10 (Extended Data Fig.~\ref{fig:elastocap}d).

Topology determines how this local response is deployed. We supplied the same four-branch Silica10 tree through its trunk or, turned upside down, through one or all four of its branches, which then act as roots (Fig.~\ref{fig:imbibition}b). Four-root feeding combines a larger inlet area with shorter paths and reduces the time to 90\% filling by a factor of about 6 (5.6) relative to trunk feeding.

One set of transport coefficients describes all three wirings, and the mass-derived rates agree with thermography within uncertainty (Supplementary Note~4). The sixfold difference therefore arises from access area and path length alone.

This conclusion can be tested locally. If the transport coefficient is the same throughout the tree, the front should change pace only where the printed cross-section changes. Inverting the thermal records position by position, a non-destructive reading of the structure along the full printed length, confirms this\cite{Elizalde2014}: the rate is nearly constant within each trunk, and where the trunk divides into branches of about twice its cross-section, the apparent rate falls to about half its trunk value (0.47--0.59), as the printed area ratio of 0.49 predicts, whereas $\Gamma$ itself barely changes (Supplementary Note~4). The transport record thus reads out the designed node itself. Pore architecture sets the local coefficient, printed wiring sets the system filling time, and hydraulic continuity connects the two over the full printed length.

To measure what the hierarchy gains, the natural benchmark is Vycor, the archetypal single-scale nanoporous glass. Vycor~7930 V5 imbibes water at $0.021$~mm$^{2}$\,s$^{-1}$\cite{Gruener2009}, making the vascularized architectures 25--99 times faster. Silica40 covers 3~cm in 9~min. In our own measurements on 3-cm blocks of Vycor~7930, water needs about 12~h to cover the same height. Fast delivery is only half of the requirement, however: water must also activate a large interface. The design map therefore compares the imbibition rate $\Gamma$ with the interface-wetting speed $a_v\Gamma$, where $a_v$ is the internal surface area per unit volume (Fig.~\ref{fig:imbibition}c).

For cylindrical pores of radius $r$, $a_v=2\varphi/r$ and $\Gamma=\sigma r\cos\theta/(2\eta\tau^2)$, with porosity $\varphi$, tortuosity $\tau$, contact angle $\theta$, and surface tension $\sigma$ and viscosity $\eta$ of water. Their product, $a_v\Gamma=\varphi\sigma\cos\theta/(\eta\tau^2)\leq\varphi\sigma/\eta$, is independent of $r$: finer single-scale pores gain area only by losing delivery speed. Vascularization moves the trees to faster delivery but leaves them in the same band of interface-wetting speed as Vycor.

Silica10Meso breaks this coupling: its walls have pores finer than those of Vycor (geometric hydraulic radii $2\varphi/a_v$ of $2.5$ and $3.3$~nm), yet water fills it 30 times faster and wets its internal surface about 80 times faster (Fig.~\ref{fig:imbibition}c). Its optically measured $\Gamma=0.61$~mm$^2$\,s$^{-1}$ and $a_v=500$~m$^2$\,cm$^{-3}$ give $a_v\Gamma\simeq300$~m\,s$^{-1}$, more than 20 times the trees and about seven times the ideal capillary-bundle limit $\varphi\sigma/\eta$, the upper bound of Lucas--Washburn flow for any single pore size at the same porosity (Supplementary Note~2).

Fast delivery becomes useful where water, on arrival, produces cooling at the exterior or strain within the porous walls. The time for water to reach either scales as $L^{2}/\Gamma$, and neither response can begin before the water arrives (Supplementary Note~2).

\begin{figure*}[tbp]
\centering
\captionsetup{font=footnotesize}
\includegraphics[width=\textwidth]{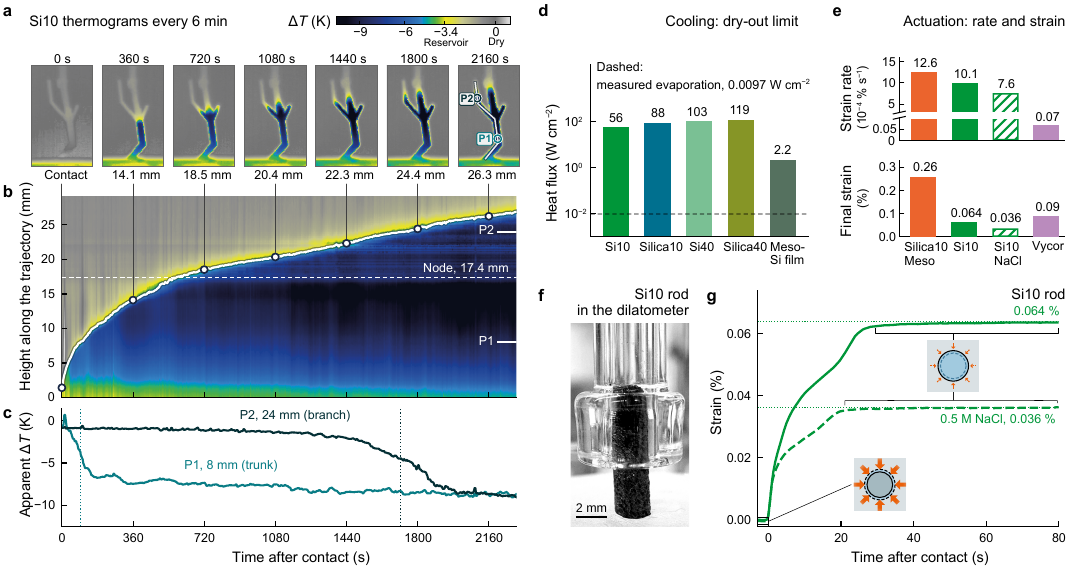}
\caption{\textbf{Delivered water cools vascularized silicon and silica, and swells them within minutes.}
\textbf{a}, Infrared thermograms of a Si10 tree, taken every 6~min after contact with the reservoir. The colour shows the apparent temperature change $\Delta T$ relative to the dry background. The last frame shows the trajectory along trunk and branch with the probe positions P1 and P2.
\textbf{b}, $\Delta T$ along this trajectory as a function of time. The white line marks the imbibition front, located where the cooling reaches half its final depth.
\textbf{c}, $\Delta T$ at P1 (trunk) and P2 (branch). Each point cools when the front arrives (dotted lines) and stays cold while the front moves on.
\textbf{d}, Capillary dry-out limit $q_{\mathrm{cap}}$, the largest evaporative heat flux that capillary supply can sustain over a supply length of 1~mm, for the four vascularized materials and a single-scale mesoporous film. The dashed line marks the evaporative flux of Silica10 in still air (Supplementary Note~4).
\textbf{e}, Mean strain rate (stroke divided by completion time; top, broken axis) and final strain (bottom) for rods of equal length ($11.3$~mm; Si10 and Vycor~7930 rescaled with $t\propto L^{2}$).
\textbf{f}, The Si10 rod in the dilatometer.
\textbf{g}, Axial strain of the Si10 rod wetted from a drop of deionized water (solid line) or of $0.5$~M aqueous NaCl (dashed line). Sketches: a single pore, dry and wetted. Inward arrows show the pressure that surface stress exerts on the pore wall. Wetting relaxes it and the pore widens (exaggerated).}
\label{fig:cooling}
\end{figure*}

\subsection*{Cooling outside, rapid expansion inside}

At the exterior, the cold front is the function at work: wetted and cooled regions coincide. In the Si10 tree, each point of the printed path cools as the front arrives and stays 8--10~K below the dry background, about 5~K colder than the reservoir that feeds it, while the front moves on into the branches (Fig.~\ref{fig:cooling}a--c). Continuous capillary replenishment sustains about 9~K for Silica10 and 6~K for Si40, without a pump or moving parts (Supplementary Note~6). Two limits govern this response. The first is the wet-bulb temperature, set by ambient temperature and humidity. The measured contrasts are consistent with ordinary laboratory air. Within this limit, architecture sets how rapidly cooling spreads and how much evaporating area can be replenished (Fig.~\ref{fig:cooling}b).

The second limit is the water flux that capillary flow can sustain before dry-out. Combining Darcy flow with the measured Lucas--Washburn coefficient gives the calculated supply ceiling $q_{\mathrm{cap}}=\rho h_{fg}\varphi\Gamma/(2L)$ for a hydraulic supply length $L$, with $\rho$ and $h_{fg}$ the density and latent heat of vaporization of water (Methods). At $L=1$~mm the ceiling lies at $56$--$119$~W\,cm$^{-2}$ for the vascularized architectures, more than $5000$ times the evaporative flux in still air obtained from the gravimetric records and $26$--$56$ times that of a single-scale mesoporous silicon film (Fig.~\ref{fig:cooling}d and Supplementary Note~8). The ceiling scales as $1/L$, so the comparison between materials does not depend on this choice. Such ceilings lie in the range in which the wicks of silicon vapour chambers and copper heat pipes operate\cite{Li2025}. Unlike these lithographic or sintered wicks, the vascularized monolith draws megapascal suction from nanometre pores throughout its volume, and it is made of the materials of the chips such coolers serve\cite{vanErp2020}.

At the internal surface, the same water arrival is converted into deformation. That rigid porous solids swell when they take up a fluid has been known for a century as the Bangham effect\cite{Meehan1927,BanghamFakhoury1928}, an instance of elastocapillarity, the elastic response of a solid to capillary and interfacial forces\cite{Gor2017}. Wetting lowers the surface stress of the pore walls and expands the skeleton, while the negative Laplace pressure behind advancing menisci compresses it. The measured strain is the balance of the two.

Even solids as stiff as glass or silicon deform in this way, because the pressures inside nanometre pores reach several hundred atmospheres (tens of megapascals). Each pore widens by only picometres. A macroscopic deformation results because this happens in several $10^{17}$ pores of a centimetre-scale rod, all filled within minutes (Supplementary Note~7). In a single-scale nanoporous solid, these pores are reached one after another by a single slow front\cite{Sanchez2024}. Here coarse conduits distribute the water, so that the mesoporous walls are supplied nearly in parallel and convert arrival into elastocapillary strain.

Two rods test this division of labour. The first has the delivery network but no wall mesopores: a Si10 rod fills within about a minute, yet lengthens by only $0.064\,\%$, and returns to its initial length on drying (Fig.~\ref{fig:cooling}e--g and Supplementary Note~7). Water arrives quickly but finds little surface to act on. The response also depends on the liquid. In $0.5$~M aqueous NaCl the same rod fills at the rate expected from the slightly higher surface tension and viscosity, with unchanged normalized kinetics, but the stroke falls to $0.036\,\%$, consistent with charge regulation at the oxidized silicon surface, although differences in pre-imbibition hydration cannot be excluded (Fig.~\ref{fig:cooling}g and Supplementary Note~7). Wall chemistry also sets the pace: the rod fills three times faster than the Si10 tree of Fig.~\ref{fig:imbibition}a, consistent with a more wettable native oxide (Supplementary Note~5). Working fluid and wall chemistry thus affect the response, but without fine wall pores the stroke stays small.

The second rod adds the mesoporous walls. On contact with water, an 11.3-mm Silica10Meso rod lengthens by 0.26\%, four times the stroke of Si10, within 206~s (Fig.~\ref{fig:imbibition}d). The expansion keeps pace with the water and is complete when the front reaches the top of the rod (Fig.~\ref{fig:imbibition}d, inset; Extended Data Fig.~\ref{fig:elastocap}d). The expansion is reversible: over three wetting--drying cycles the strains repeat to within 1--7\% after the first cycle (Extended Data Fig.~\ref{fig:elastocap}a--c). Against Vycor~7930 of the same length, the stroke is 2.9 times larger and complete 65 times sooner, an about 190-fold higher mean strain rate (Fig.~\ref{fig:cooling}e). The surface-stress change, $\Delta f=-103$ to $-109$~mJ\,m$^{-2}$, is similar to the $-116$~mJ\,m$^{-2}$ of Vycor\cite{Sanchez2024}. Finer pores and a more compliant skeleton amplify it, and Laplace contraction, 36\% of the Vycor stroke, contributes only 1.8\% here (Extended Data Fig.~\ref{fig:elastocap}a--c). Hierarchically vascularized silica and silicon monoliths thus swell as a whole within minutes, where single-scale nanoporous solids of the same length require hours.

Vascularization therefore offers three handles on the Bangham effect: coarse paths and wall wettability set the response time, mesopore area and skeleton compliance set the stroke, and the working fluid sets what arrives at the interface. The stroke remains small, as in piezoelectric actuators, and soft, water-responsive organic matter such as bacterial spores and polymer films deforms far more\cite{Harrellson2023,Ma2013}. Here, however, it is generated by stiff inorganic walls without electrodes or power, and in electrolytes the same delivery could set the pace of electrochemical actuation\cite{Biener2009,Brinker2022}.

\subsection*{Towards water-driven materials}

Capillary delivery, evaporative cooling and elastocapillary expansion are three readings of one connected water pathway. The hierarchy provides partially separable controls: external shape (H0) sets travel distance and exposed area, the printed network (H1) routes water, the dealloyed framework (H2/H3) sets capillary pull and permeability, and wall mesopores (H4) set interfacial area. Rewiring one tree changes its filling time sixfold without changing the material, whereas mesostructuring raises interfacial area 37-fold and retains about 70\% of the delivery rate.

The hierarchy also connects vascular materials to nanofluidics: in channels a few molecules wide, water layers, slips or sticks, couples to the electronic excitations of the confining solid and conducts protons well enough to serve as the sole electrolyte of a capacitor\cite{Bonn2026,Aluru2023,Artemov2026}. Such effects are usually studied in single channels fed from outside\cite{radha2016molecular} or in slowly filling single-scale monoliths\cite{Gruener2009}. Here the finest pores are supplied rapidly by the surrounding network while their wall chemistry remains accessible, offering a route to take nanofluidics from single channels into macroscopic matter.

We envisage water-driven materials, \emph{Blue Materials}, in which water, as in biological materials, is not merely present around a solid but architecturally integrated as a working fluid whose function is programmed across scales\cite{Fratzl2009,Thelen2026}. Water brings more than itself: heat, ions, protons and dissolved molecules travel with it. Cooling and expansion are only the first functions that a vascularized solid can draw from its working fluid. An aqueous electrolyte is imbibed and delivered as readily as water, which brings electrochemical and electrochemo-mechanical functions within reach\cite{SimonGogotsi2008,Brinker2022}, and flow past charged pore walls can generate electricity\cite{Zhang2018}.

The route also lends itself to scale-up: every step, from printing a standard alloy to mesostructuring, is an industrial or batch process that keeps the printed shape. Nor is the approach confined to silicon and silica. Selective dealloying applies to many alloys whose components differ in nobility\cite{Erlebacher2001}. Nanoporous gold has been printed with hierarchical porosity\cite{Zhu2018} and actuates through its surface chemistry\cite{Biener2009}, so a vascular network could supply it with electrolyte as rapidly as with water here. Porous carbons store charge in electrochemical capacitors, whose rate is limited by ion transport through their pores\cite{SimonGogotsi2008}. In each case, function resides at the nanoscale wall but is limited by delivery, the coupling that vascularization could resolve.

Inorganic matter can thus be designed from its working fluid outwards: architecture decides where water goes, how fast it arrives and what it does there. 

\section*{Methods}
\small

\subsection*{Fabrication of hierarchical architectures (H0 + H1)}

Macroscopic Al--Si architectures were fabricated by laser powder-bed fusion
(PBF-LB/M) from two commercial precursor alloys, near-eutectic AlSi10Mg and
hypereutectic AlSi40 (Gränges Powder Metallurgy GmbH, Velbert, Germany).
Tree architectures and process-parameter studies were produced on a TruPrint 1000 (Trumpf SE + Co.\ KG, Ditzingen, Germany; 55~\textmu m laser spot, build area 100~mm in diameter) at a volumetric energy density of 36.5~J\,mm$^{-3}$. Larger grids, plates and Schwarz--P architectures were fabricated on an EOS M290 (EOS GmbH, Krailling, Germany; build volume $250\times250\times325$~mm$^{3}$, 400~W laser, build plate preheated to 200\,\textdegree C) at 35~J\,mm$^{-3}$ (Supplementary Table~4). The pore dimensions follow from the solidification microstructure and can be tuned through the laser scan velocity\cite{huang_fabrication_2017}. Lattice geometries
were adapted from ref.~\citenum{fisher_catalog_2023}.

\subsection*{Dealloying (H2 + H3) and electrochemical porosification (H4)}

Printed architectures were converted into porous silicon by selective
dealloying in 1~M aqueous HCl, prepared from 37\,\% HCl, for 24~h at room
temperature. Aluminium removal proceeds according to
$\ce{2Al + 6HCl -> 2AlCl3 + 3H2 ^}$ and
$\ce{Al2O3 + 6HCl -> 2AlCl3 + 3H2O}$. The acid concentration was limited to
1~M because higher concentrations increased hydrogen evolution and could
mechanically damage the structures. Unless otherwise stated, a fourfold
molar excess of HCl relative to the aluminium content was used. Hydrogen
evolution during dealloying of AlSi10Mg was quantified by water displacement
using a Kern balance (Kern \& Sohn GmbH, Balingen, Germany) controlled by a
custom LabVIEW routine. Across 29 AlSi40 specimens, dealloying removed $59.6\pm0.8$\,\% of the mass, that is, 99\,\% of the aluminium\cite{Timm2023}.

AlSi10Mg architectures showed a tendency to delaminate along printing-layer
interfaces, where preferential $\upalpha$-Al segregation produces a less
interconnected precursor silicon network (Extended Data Fig.~\ref{fig:delamination}). For AlSi10Mg the
HCl excess was therefore reduced to twofold, which suppressed this delamination.

Anodic etching was performed galvanostatically in an HF (48\,\%):ethanol
(99.8\,\%) electrolyte (2:3 by volume) using a PTFE cell with a Pt-mesh
counter electrode\cite{Thelen2026ACS}. Electrical contact was established through an Au wire
and conductive Ag paint. A current density of 8.4~\textmu A\,cm$^{-2}$,
normalized to the specific surface area of Si40, was applied with a voltage
cut-off of 1~V to suppress parasitic side reactions. The cell is shown in
Extended Data Fig.~\ref{fig:MACEandAE}b. After etching, specimens were rinsed sequentially with ethanol
and pentane and dried under ambient conditions.

Metal-assisted chemical etching (MACE) of Si40, explored as an alternative route to H4, is described in Supplementary Note~1 and
Extended Data Fig.~\ref{fig:MACEandAE}a.

\subsection*{Thermal oxidation}

Dealloyed silicon architectures were thermally oxidized in air in a muffle
furnace at 850\,\textdegree C. Si10 architectures were oxidized for 72~h, after which no Si reflection remains in X-ray diffraction (Extended Data Fig.~\ref{fig:PXRD_pristine}a) and the oxidized struts become transparent in index-matching glycerol (87\,\% aqueous; Fig.~\ref{fig:oxidation}c). For Si40, the oxidation time was extended to
144~h to maximize conversion. Oxidation nevertheless remained incomplete
because of the micrometre-sized primary Si crystallites, reaching
$72.2\pm0.5\,\%$ conversion, so that the Silica40 ligaments retain a silicon core. On planar silicon, these conditions grow an oxide of about $0.1$~\textmu m, consuming some tens of nanometres of silicon\cite{DealGrove1965}. This is comparable to the half-width of the 50--200-nm Si10 ligaments, which oxygen reaches through the open pore network, but far below the size of the micrometre-sized primary crystallites of Si40, which therefore keep a silicon core.

\subsection*{Pseudomorphic transformation to MCM-41-type mesoporous walls (H4)}

Ordered MCM-41-type mesopores\cite{Kresge1992} were introduced into the walls of Silica10 by
pseudomorphic transformation, following Babin et al.\cite{Babin2007,speil_outside_2021}
with minor modifications. CTAB (98\,\%, Alfa~Aesar, 58~mg, 0.16~mmol),
NaOH ($\geq 99\,\%$, Merck, 4.3~mg, 0.11~mmol) and deionized water
(3.79~g, 0.210~mol) were combined in a borosilicate bottle and stirred for
30~min at room temperature. A Silica10 monolith (32~mg, 0.53~mmol
SiO$_2$) was then immersed in the solution and the sealed vessel held at
115\,\textdegree C for 4~days. The nominal molar composition of the synthesis
mixture was 1~SiO$_2$ : 0.3~CTAB : 0.2~NaOH : 400~H$_2$O. The monolith was
then washed three times each with deionized water and ethanol
($\geq 99.8\,\%$, Fisher~Chemical) and dried overnight at
80\,\textdegree C. The CTAB template was removed by calcination in air at
550\,\textdegree C for 8~h (heating rate 30\,\textdegree C\,h$^{-1}$).

\subsection*{Structural characterization}

Phase composition was analysed by laboratory X-ray diffraction using a D8
Advance diffractometer (Bruker AXS, Karlsruhe, Germany) with Cu K$\upalpha$
radiation ($\lambda=0.154$~nm) in $\Theta$--$\Theta$ geometry. Transmission
X-ray scattering measurements were performed at beamline P08 of PETRA III
(DESY) at 25~keV, with the specimen oriented such that the rectangular laser
scan tracks were perpendicular to the incident beam, using a Perkin-Elmer flat-panel
detector ($2048\times2048$ pixels, 200~\textmu m) whose geometry was calibrated with a
LaB$_6$ standard.

Nitrogen adsorption--desorption isotherms were recorded at 77~K (3Flex,
Micromeritics; specimens degassed at 150\,\textdegree C for 20~h). Specific
surface areas were determined by the Brunauer--Emmett--Teller (BET)
method\cite{Brunauer1938,Thommes2015}, and mesopore volumes and mesopore-size
distributions by non-local density functional theory
(NLDFT)\cite{Landers2013,Thommes2015} as implemented in MicroActive 7.01
(Micromeritics). Water vapour isotherms were recorded at 298.15~K (VSTAR,
Quantachrome; evaluation with Vstar Isotherms Analysis 2.0.3).

X-ray nanotomography was performed at the nano-branch of imaging beamline
P05 at PETRA III (DESY), operated by Helmholtz-Zentrum Hereon, using
transmission X-ray microscopy at 11~keV with Zernike phase contrast
\cite{flenner_pushing_2020,flenner_hard_2022} and directional dark-field
imaging\cite{Wirtensohn2024,Wirtensohn2025}. Tomographic projections were acquired over 180\textdegree{} using a
Hamamatsu C12849-101U detector ($2048\times2048$ pixels, 6.5~\textmu m
pixel size) coupled to a 10~\textmu m Gadox scintillator, giving an effective
voxel size of 45.6~nm. Structural orientation was reconstructed from four
independent illumination directions\cite{Wirtensohn2025}.

Tomographic reconstruction used the P05 processing pipeline based on
\texttt{tomopy}\cite{gursoy_tomopy_2014}, followed by four iterations of
non-local-means denoising\cite{Bruns2017}. Material and pore phases were
segmented using the Trainable WEKA Segmentation plugin\cite{Arganda-Carreras2017}
in Fiji/ImageJ\cite{Schindelin2012}. Subsequent analysis was performed in
Avizo 3D 2024.2 (Thermo Fisher Scientific, Waltham, MA, USA). Porosity was calculated
from voxel statistics. Pore and ligament thicknesses were determined using
the BoneJ framework\cite{Doube2010,Domander2021} based on established
local-thickness algorithms\cite{Hildebrand1997,Dougherty2007}. Tomographic
porosities represent lower bounds because intraligament nanoporosity is
below the spatial resolution. Pore-size distributions from the local-thickness method describe
maximal inscribed spheres rather than pore-throat diameters. The optics and the segmentation steps are detailed in Supplementary Note~1.

\subsection*{Electron microscopy, elemental mapping and metallography}

SEM imaging was performed using a Zeiss Supra VP 55, typically at accelerating voltages below 10 kV to minimize charging effects. Cavity and ligament dimensions of the dealloyed architectures (Supplementary Tables~2 and~3) were measured on scanning electron
micrographs. Native oxide islands on the printed precursor were identified by energy-dispersive X-ray spectroscopy (Extended Data Fig.~\ref{fig:DAspeed}c). Cross-sections of the as-printed microstructure (Extended Data Fig.~\ref{fig:delamination}c) were prepared by metallographic sectioning and polishing. Residual aluminium doping of the dealloyed silicon was confirmed by a hot-point-probe measurement. Optical microscopy was performed using a Leica M205C.

\subsection*{Porosity, surface area and tortuosity}

Porosities were determined gravimetrically from the mass change upon dealloying and oxidation, assuming constant external dimensions. BET specific surface areas $S_m$ were converted to volumetric internal surface area as $a_v=S_m\rho_s(1-\varphi)$, with $\rho_s$ the skeletal density. Geometric tortuosity was obtained from Dijkstra shortest-path analysis between 1000 randomly selected void pairs on segmented micrographs (Supplementary Note~5).

\subsection*{Single-scale reference materials}

The mesoporous silicon film used as the chemistry-matched single-scale reference was prepared by electrochemical etching of silicon\cite{Canham2018} and characterized on the same conventions as the architectures ($\varphi=0.550$,
$\Gamma=0.032$~mm$^{2}$\,s$^{-1}$; Supplementary Table~1). Imbibition into the film was measured with optical interferometry \cite{Dittrich2024}. Imbibition rates for Vycor~7930, historically the first nanoporous glass\cite{Nordberg1944} and used in pioneering flow measurements\cite{Debye1959}, were measured in our laboratory on monoliths about 3~cm high, with the front followed to the top (ref.~\citenum{Gruener2009}). 

\subsection*{Hydraulic characterization}

The lower end of each specimen was brought into contact with a reservoir of deionized water at about $23\,^\circ$C, and the advancing front was recorded continuously by infrared thermography (VarioCam hr, InfraTec GmbH, Dresden, Germany; $640\times480$ pixels, 100~mK, 50~Hz). The exported thermograms, one frame per second with a colour bar that rescales from frame to frame, were decoded to the colour-bar scale of each frame. The apparent temperature was sampled along the centreline of each conduit and normalized at every position between its dry and its final wetted state, and the front was located where this normalized cooling crosses one half. The front height $h$ is the arc length along the centreline from the water surface. The image scale ($6.4$--$8.0$ pixels per mm) is known to $\pm5\,\%$. On simulated records the half-depth front returns the imposed $\Gamma$ to within $-1$ to $+4\,\%$ in the median (Supplementary Note~3, Extended Data Fig.~\ref{fig:gamma_trunk}c).

The advancing front was analysed using the Lucas--Washburn equation\cite{lucas_ueber_1918,washburn_dynamics_1921}
\begin{equation}
h^{2}(t)-h_0^{2}=\Gamma(t-t_0),
\end{equation}
with the imbibition rate \begin{equation} \Gamma=\frac{\sigma r_{\mathrm{eff}}\cos\theta} {2\eta\tau^{2}}, \label{eq:gamma} \end{equation} where $r_{\mathrm{eff}}$ is the effective transport radius of the hierarchical pore network and the other symbols are those of the main text.

Gravity is omitted from this description: at the highest front position it reduces the capillary driving pressure by at most $1.3\,\%$ in the widest H2 cavities and by less than $0.05\,\%$ in the pore population that sets $\Gamma$ (Supplementary Note~3).

For each specimen, $\Gamma$ was determined from the trunk stage of the record, in which the cross-sectional area $A_t$ and the wetted perimeter $P_t$ are constant, by reading the record position by position with $\Gamma(h)=\mathrm{d}(h^{2})/\mathrm{d}t+j_eP_th^{2}/(\varphi A_t)$, the derivative being taken on first-passage times by windowed regression (Supplementary Note~4). Above a contact zone near the reservoir, $\Gamma(h)$ settles on a plateau. Its median is the $\Gamma$ used throughout. The uncertainties, $13$--$18\,\%$, combine the spread of the reading with the image scale, the front criterion and the centreline geometry (Supplementary Note~3). The gravimetric records of Fig.~\ref{fig:imbibition}b were read in the same way from the pore water. The closed-form trunk solution with evaporation\cite{Fries2008} is used only to fix the initial front position $h_0$ (Supplementary Note~3 and Supplementary Table~5).

For Silica10Meso, the front was filmed in reflected light in a straight rod ($2.3$~mm diameter; Extended Data Fig.~\ref{fig:elastocap}d). Dry silica is white and darkens on wetting, and the front was located row by row where the darkening reaches half its final value, its height measured from the water surface. $\Gamma$ follows from a fit of $h^2=h_0^2+\Gamma t$ up to $11.3$~mm.

Darcy permeability was related to the imbibition response using the Kozeny--Carman relation,
\begin{equation}
k=\frac{\varphi r_{\mathrm{eff}}^{2}}{8\tau^{2}},
\end{equation}
which, combined with Eq.~\eqref{eq:gamma}, gives
\begin{equation}
k=\frac{\varphi\tau^{2}\eta^{2}\Gamma^{2}}
{2\sigma^{2}\cos^{2}\theta}.
\label{eq:perm}
\end{equation}

Permeabilities were evaluated using the measured porosity and the conservative assumptions $\tau=1.2$, $\theta=0$, $\eta=1.0\times10^{-3}$~Pa\,s and $\sigma=0.072$~N\,m$^{-1}$. The in-pore wettability of the dealloyed silicon and of the oxidized silica, and the tortuosity that the measured imbibition rates imply, are analysed in Supplementary Note~5\cite{BrinkerScherer1990,Huber2015,Butt2026,Israelachvili2011,Spencer2023}.

\subsection*{Hydraulic wiring and network modelling}

Hydraulic wiring was investigated on one four-branch Silica10 tree, suspended from a balance (Sartorius BP211D, Sartorius AG, Göttingen, Germany; 0.2~s sampling)
and lowered until its trunk, one root or all four roots touched a water reservoir. The external water held by the menisci, together with the buoyancy of the
immersed skeleton, was measured as the step in the balance reading when the tree was lifted
out of the bath at the end of each run, and subtracted, so that the observable is the pore
water taken up in absolute mass. The three records were fitted jointly with the hydraulic network model, with one set of
material parameters for all three wirings. Because the mass is absolute, the fit fixes the
level of the imbibition rate as well as its distribution (Supplementary Note~4).

\subsection*{Evaporative cooling and hydraulic dry-out}

Evaporative cooling was measured during spontaneous imbibition using the
same infrared thermography setup described above. The thermograms give apparent temperatures at a fixed emissivity setting (Supplementary Note~6). The absolute reading of the uncooled camera drifted by several kelvin during a record. The cooling amplitude was therefore evaluated as the difference between the wetted region and the dry background within the same frame. For Fig.~\ref{fig:cooling}, the frames were sampled along the front trajectory. The evaporative flux is
obtained from the hydraulic network model (Supplementary Note~4 and
Supplementary Table~6) and converted to heat flux with the latent heat of vaporization. The wet-bulb analysis is given in Supplementary
Note~6.

The capillary supply limit for evaporative cooling was calculated from
\begin{equation}
q_{\mathrm{cap}}
=\rho h_{fg}\frac{k}{\eta}
\frac{\Delta P_c}{L},
\end{equation}
where $L$ is the hydraulic supply length and
$\Delta P_c=2\sigma\cos\theta/r_{\mathrm{eff}}$. Combining this expression
with Eqs.~\eqref{eq:gamma} and~\eqref{eq:perm} eliminates both tortuosity
and contact angle,
\begin{equation}
q_{\mathrm{cap}}
=\frac{\rho h_{fg}\varphi\Gamma}{2L},
\label{eq:qcap}
\end{equation}
so that the predicted dry-out limit depends only on the measured
imbibition rate, porosity and hydraulic length. Values in
Supplementary Table~1 were calculated using
$\rho=998$~kg\,m$^{-3}$, $h_{fg}=2.45\times10^{6}$~J\,kg$^{-1}$ and $L=1$~mm. Water properties at $20\,^\circ$C were used as a common reference for the derived comparisons. The hydraulic experiments themselves were performed at about $23\,^\circ$C.

\subsection*{Dilatometry}

Imbibition-induced strain was recorded with a vertical dilatometer (Linseis L75 VS500). The principal data set comprises one Silica10Meso rod, $2.6$~mm in diameter and $11.3$~mm long, measured over three wetting--drying cycles (Extended Data Fig.~\ref{fig:elastocap}a--c) and a Si10 rod, $2.1$~mm in diameter and $7.44$~mm long (Fig.~\ref{fig:cooling}g). Each rod was mounted with a nominal loading force of $200$~mN. The rod was brought into contact with a reservoir of deionized water, and its axial length change was followed from contact until the strain entered its final plateau. The experiments were conducted in an air-conditioned laboratory at $20\,^\circ$C and $45\,\%$ relative humidity. The first-cycle stroke time was defined by the onset of the final strain plateau. The corresponding $L^{2}/t=0.62$~mm$^{2}$\,s$^{-1}$ is used only as a consistency check on filling time. The Silica10Meso point in Fig.~\ref{fig:imbibition}c uses the directly measured optical rate of $0.61$~mm$^{2}$\,s$^{-1}$. In a separate rod, the optical front reached the same height $20$~s earlier (Extended Data Fig.~\ref{fig:elastocap}d), consistent with strain completion being governed primarily by front arrival.

The Si10 rod was wetted from a drop of deionized water or of $0.5$~M aqueous NaCl. The water and salt runs were recorded six days apart, so a difference in pre-imbibition hydration cannot be excluded (Supplementary Note~7). For comparison with the other rods its records are rescaled to $11.3$~mm with $t\propto L^{2}$ (Fig.~\ref{fig:cooling}e,g and Supplementary Note~7).

Reference data for unimodal Vycor~7930 are our own dilatometric measurements (ref.~\citenum{Sanchez2024}), recorded on an $11.99$~mm rod at $50\,\%$ relative humidity and rescaled here to $11.3$~mm using $t\propto L^{2}$. Mean strain rates quoted in the text are the total stroke divided by the completion time. Both strains grow as $\sqrt{t}$, so their instantaneous rate is unbounded at first contact and falls throughout the run. The mean rate is the simplest measure that characterizes a whole run.

\subsection*{Data analysis and uncertainty}

Front positions, mass uptake, thermographic data and structural
measurements were analysed using custom Python routines and ImageJ/Fiji.
For quantities derived from $\Gamma$, porosity and geometric measurements, uncertainty propagation
followed the corresponding analytical relations. Where conservative
assumptions were used, these are stated explicitly rather than included as
statistical uncertainties. The design map, the network model, the wiring analysis, wettability and tortuosity, the wet-bulb calculation and the wick comparison are detailed in Supplementary Notes~2--8.

\subsection*{Statistics and reproducibility}
Each curve of Fig.~\ref{fig:imbibition}a is one tree. For every material, further specimens cut from at least two printed subtrees were weighed and filmed while taking up water, with ambient temperature and humidity logged, in more than 40 further imbibition and drying runs. Specimens without an open surface groove, that is single or taped strands, give rates within about $15\,\%$ of the tree values (Supplementary Note~4). The Silica10 imbibition rate was reproduced on a second, independently made tree measured gravimetrically ($0.96$ against $0.88\pm0.11$~mm$^{2}$\,s$^{-1}$ from thermography; Supplementary Note~4), on which the three wirings of Fig.~\ref{fig:imbibition}b were also measured. The actuation data comprise one Silica10Meso rod over three wetting--drying cycles, a second Silica10Meso rod for the optical front, and one Si10 rod. Of its three water runs, the one shown (Fig.~\ref{fig:cooling}g) is the only one in which a single drop filled the rod. Of its two runs in $0.5$~M NaCl, the second, recorded directly after the first, gave a similar stroke ($0.039\,\%$) at a lower rate. Quoted uncertainties are measurement and fit uncertainties, not specimen-to-specimen scatter.

\subsection*{Use of AI tools}

Claude (Anthropic) and ChatGPT (OpenAI) were used for language editing and for assistance with the analysis and visualization scripts. Claude, ChatGPT and Nature Research Assistant (Springer Nature) were used for editorial review, for consistency checks across the main text and Supplementary Information, and for checking references. No image or video was generated by artificial intelligence. All data, analyses and conclusions were verified by the authors, who take full responsibility for the published work.

\subsection*{Data availability}

The primary records of this study, the analysis code and its results, and the Source Data will be deposited in TORE, the research data repository of Hamburg University of Technology, upon publication and assigned a DOI (data under CC~BY~4.0, code under the MIT licence). Until then, they are available from the corresponding author on request. The completed deposit will contain the infrared recordings of the four imbibition experiments and the front records derived from them, the un-normalized balance records of the wiring experiment, the dilatometric records, the laboratory and synchrotron X-ray diffraction data, the electron micrographs, the sorption isotherms and the tomographic reconstructions, together with every value entering the hydraulic analyses and a registry that links each record to its specimen and fabrication route.

\subsection*{Code availability}

The Python scripts that locate the imbibition fronts in the infrared recordings and reproduce the imbibition rates, the network fits, the capillary inversions, the hydraulic design map and the elastocapillary analysis of the dilatometry, and the scripts that evaluate the X-ray diffraction and scattering data and the instrument metadata of the electron micrographs, are included in the same deposit (MIT licence). Other custom routines are available from the corresponding author upon reasonable request.

\normalsize

\section*{Acknowledgements}

We thank Lukas Madlindl for imbibition measurements on the reference materials, Martin Künsting for the graphic design of the figures and Gränges Powder Metallurgy for supplying the AlSi40 powder. This work was supported by the Deutsche Forschungsgemeinschaft (DFG) under Germany's Excellence Strategy through EXC 3120/1 ``\mbox{BlueMat}: Water-Driven Materials'' (project number 533771286, \url{https://www.tuhh.de/bluemat/}), through the projects ``Aqueous Electrolytes in Nanoporous Media: Structure, Dynamics and Electrochemo-Mechanical Actuation'' (project number 509293944) and ``Dynamic Electrowetting at Nanoporous Surfaces: Switchable Spreading, Imbibition, and Elastocapillarity'' (project number 422879465), the latter within the Priority Programme SPP 2171 ``Dynamic Wetting of Flexible, Adaptive, and Switchable Substrates'', and through the Collaborative Research Centres CRC 986 ``Tailor-Made Multi-Scale Materials Systems'' (project number 192346071) and CRC 1615 ``SMART REACTORS --- Reactors for Future Process Engineering'' (project number 503850735). This work has also received funding from the European Innovation Council (EIC) under the European Union's Horizon 2020 research and innovation programme under grant agreement number 964524 EHAWEDRY: ``Energy harvesting via wetting-drying cycles with nanoporous electrodes'' (H2020-FETOPEN-2018-2020).

\section*{Author contributions}

M.M., D.H., I.K. and P.H. conceived the study. M.M. and P.T. performed the dealloying experiments and analysed the resulting data. M.M. and P.H. carried out the structural characterization and imbibition experiments. M.M., M.I.M., S.A., D.H. and I.K. designed and fabricated the architectures by PBF-LB/M. A.S. and A.M. performed the thermographic measurements. M.B. carried out the nitrogen sorption and the dilatometry experiments. I.G. and S.W. designed and assisted during the nanotomography experiments and performed the directional dark-field experiment and analysis. J.Z. and M.F. performed the pseudomorphic transformation. M.M., H.A.S. and P.H. analysed the imbibition experiments. H.A.S. and P.H. performed the capillary-inversion analysis. B.Z.-P. carried out the data analysis of the nanotomography data. M.M., D.H. and P.H. wrote the manuscript with input from all authors.

\section*{Competing interests}

The authors declare no competing interests.

\section*{Additional information}

The Supplementary Information follows the Extended Data in this document. Correspondence and requests for materials should be addressed to P.H.

\clearpage
\onecolumn
\section*{Extended Data}
\setcounter{figure}{0}
\renewcommand{\figurename}{Extended Data Fig.}
\renewcommand{\theHfigure}{ED.\arabic{figure}}

\begin{figure}[htbp]
\centering
\includegraphics[width=\linewidth]{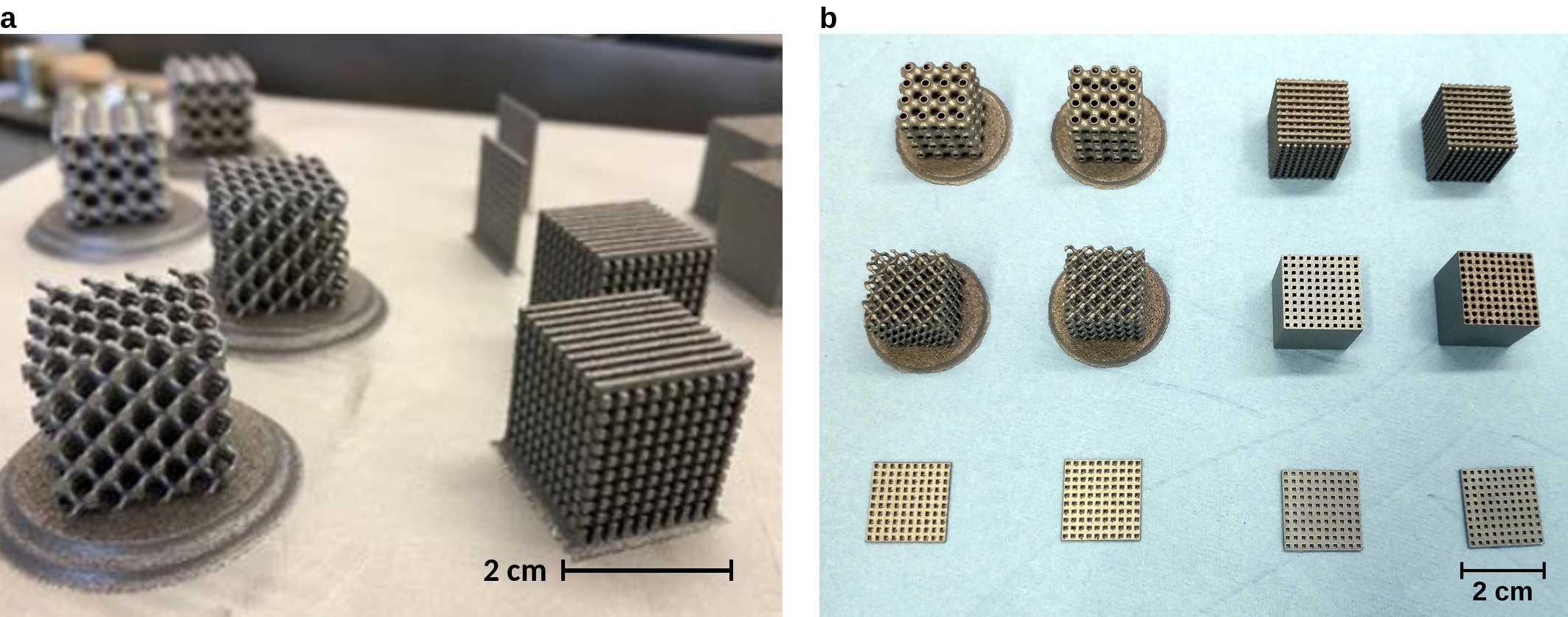}
\caption{\textbf{Printed AlSi40 lattices in freely chosen geometries.}
\textbf{a}, Gyroid, Schwarz--P and strut-grid lattices on their build plate after printing. Bar, 2~cm, at the depth of the front strut-grid cube (oblique view).
\textbf{b}, Sandblasted AlSi40 Schwarz--P, strut-grid and gyroid lattices, channel cubes and planar lattices, the geometries drawn in Fig.~\ref{fig:architecture}a. Scale bar, 2~cm.}
\label{fig:printing}
\end{figure}
\clearpage

\begin{figure}[htbp]
\centering
\includegraphics[width=0.9\linewidth]{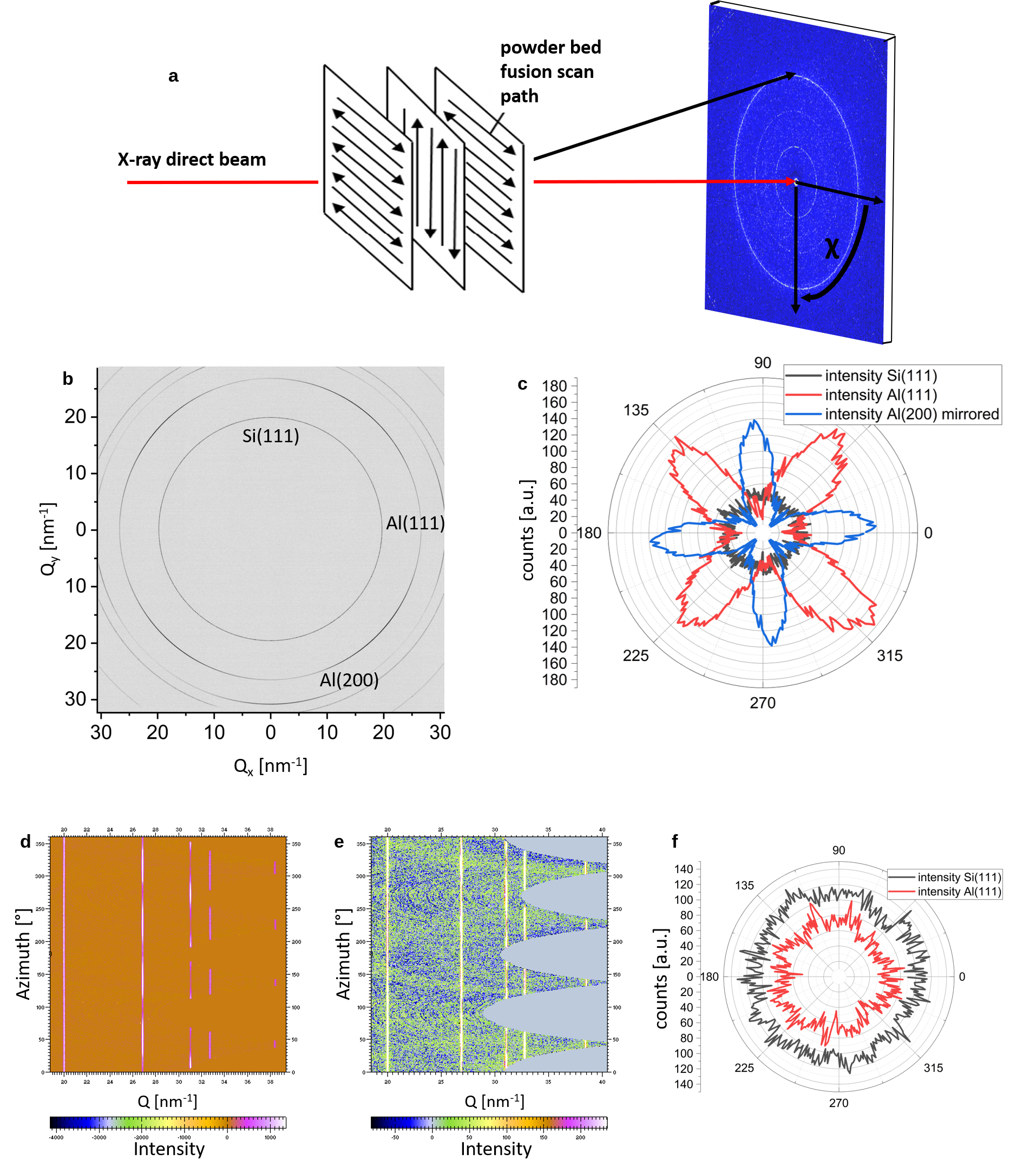}
\caption{\textbf{Directional solidification textures printed AlSi10Mg, whereas primary silicon crystallites suppress the texture in AlSi40.}
\textbf{a}, Experimental geometry. The scan path indicates the orientation of the laser scan tracks within the printed AlSi alloy.
\textbf{b}, Two-dimensional synchrotron transmission X-ray diffraction pattern of AlSi10Mg showing the Bragg rings.
\textbf{c}, Azimuthal intensity distributions of the Si(111), Al(111) and Al(200) reflections at fixed scattering vector, plotted as a function of the azimuthal angle $\chi$, measured counterclockwise from the incident X-ray beam ($E=25$~keV). The anisotropic intensity distribution demonstrates the preferred crystallographic orientation generated during PBF-LB/M. The limited detector area truncates part of the Al(200) reflection. The missing intensity around $90^\circ$ was mirrored solely for visual clarity (see \textbf{d},~\textbf{e}).
\textbf{d}, Azimuthally resolved synchrotron X-ray scattering intensity of AlSi10Mg plotted as a function of wave-vector transfer $Q$ and azimuthal angle. The intensity scale is adjusted to enhance the visibility of the diffraction rings.
\textbf{e}, Corresponding scattering map highlighting the detector regions inaccessible because of the finite detector size (grey).
\textbf{f}, Polar plots of the Si(111) and Al(111) reflections of AlSi40. In contrast to AlSi10Mg (\textbf{c}), the nearly isotropic intensity distribution indicates the absence of pronounced in-plane crystallographic texture, consistent with primary silicon crystallites acting as randomly oriented nucleation sites for the subsequent $\upalpha$-Al phase.}
\label{fig:pref_ori}
\end{figure}
\clearpage

\begin{figure}[htbp]
\centering
\includegraphics[width=0.8\linewidth]{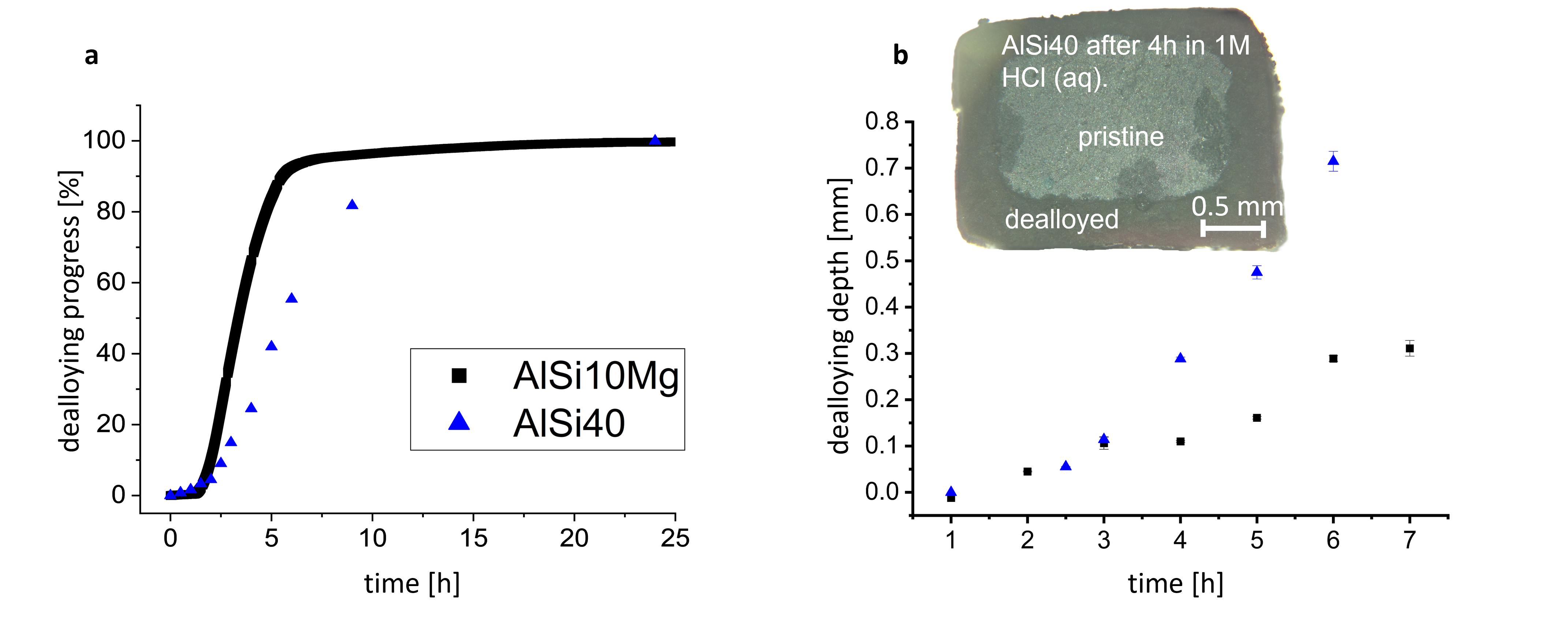}\\[3mm]
\makebox[0.8\linewidth][l]{\textbf{c}}\\[1mm]
\includegraphics[width=0.8\linewidth]{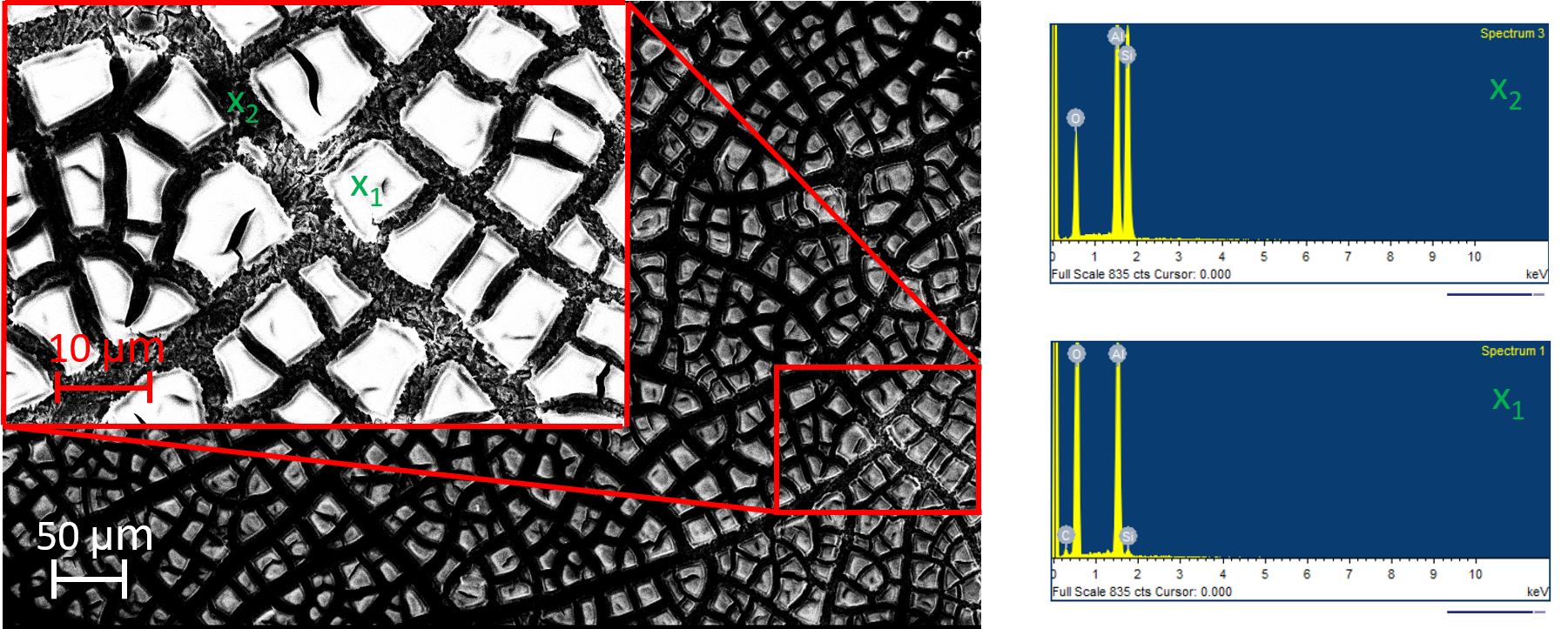}
\caption{\textbf{Selective dealloying proceeds through a passivation-limited induction period followed by rapid aluminium removal.} Dealloying was carried out at room temperature using a fourfold stoichiometric excess of 1~M aqueous HCl relative to the aluminium content. \textbf{a}, Gravimetric dealloying kinetics of bulk specimens ($1\times1\times1$~cm$^{3}$). \textbf{b}, Optical microscopy of thinner specimens resolving the advancing dealloying front. Both precursor alloys exhibit an initial induction period of 0.5--2~h caused by dissolution of the native \ce{Al2O3} layer, during which the front advances at approximately 50~\textmu m\,h$^{-1}$. More than 90\,\% of the aluminium is removed between 2 and 10~h. \textbf{c}, Native alumina locally delays the onset of selective dealloying.
Optical micrographs of an AlSi10Mg surface after 1~h immersion in 1~M aqueous HCl. The bright islands are identified as native \ce{Al2O3} by energy-dispersive X-ray spectroscopy (EDX) elemental mapping (right). Selective dealloying proceeds preferentially between these passivating oxide islands, where the characteristic coral-like silicon network has already formed, identifying the native oxide as the microscopic origin of the induction period shown in \textbf{a}.}
\label{fig:DAspeed}\label{fig:Al2O3}
\end{figure}
\clearpage

\begin{figure}[htbp]
\centering
\includegraphics[width=0.62\linewidth]{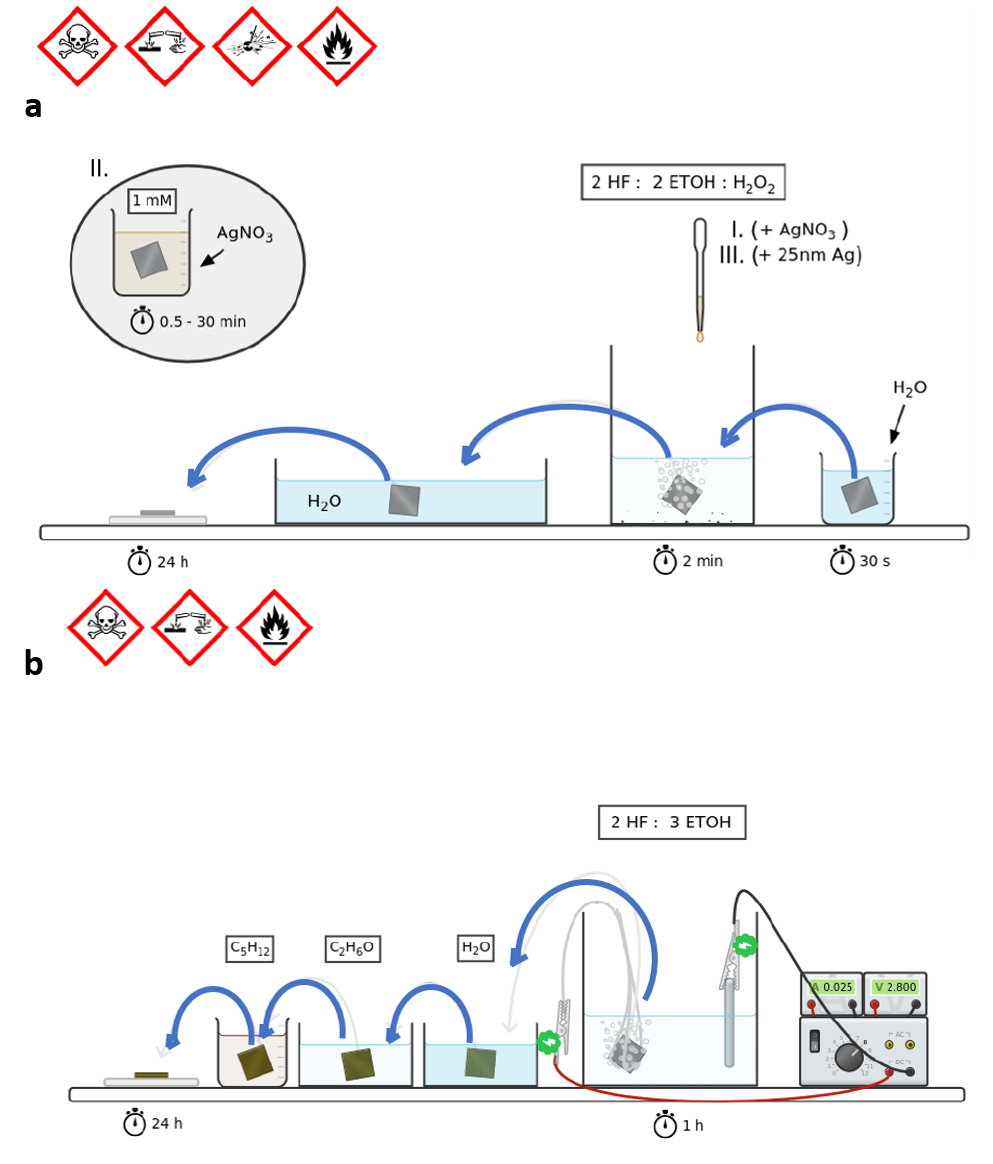}\\[3mm]
\makebox[0.62\linewidth][l]{\textbf{c}}\\[1mm]
\includegraphics[width=0.5\linewidth]{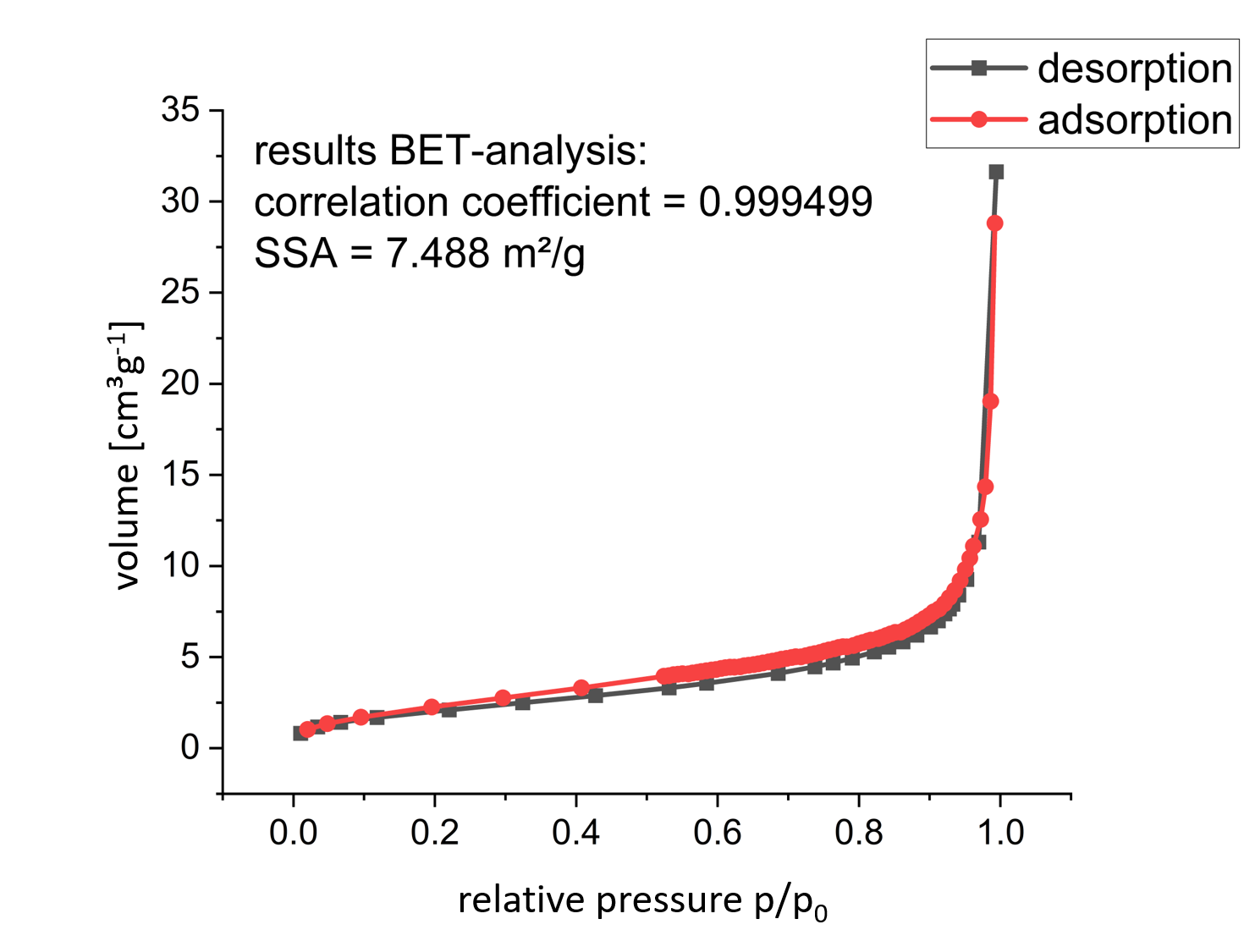}
\caption{\textbf{Electrochemical routes for generating the finest hierarchical level (H4).}
\textbf{a}, Three silver-delivery protocols for metal-assisted chemical etching (MACE) of Si40: (I) direct addition of \ce{AgNO3} to the etching solution; (II) precipitation of Ag from a 1~mM \ce{AgNO3} solution; and (III) addition of 25~nm Ag nanoparticles to the etching solution. For protocol~II, the pore network must be completely filled with water before silver deposition to prevent violent reaction during in situ precipitation.
\textbf{b}, Experimental setup and procedure for anodic etching (AE). \textbf{c}, Anodic etching increases the internal surface area while largely preserving the original pore architecture. Nitrogen adsorption--desorption isotherm and corresponding BET analysis of anodically etched Si40 (Si40-AE). Anodic etching increases the specific surface area by 44\,\%, whereas the newly generated mesopore population remains too small to produce a resolvable adsorption--desorption hysteresis, indicating that the hierarchical framework is only modified locally.}
\label{fig:MACEandAE}\label{fig:N2}
\end{figure}
\clearpage

\begin{figure}[p]
\centering
\includegraphics[width=\linewidth,height=0.70\textheight,keepaspectratio]{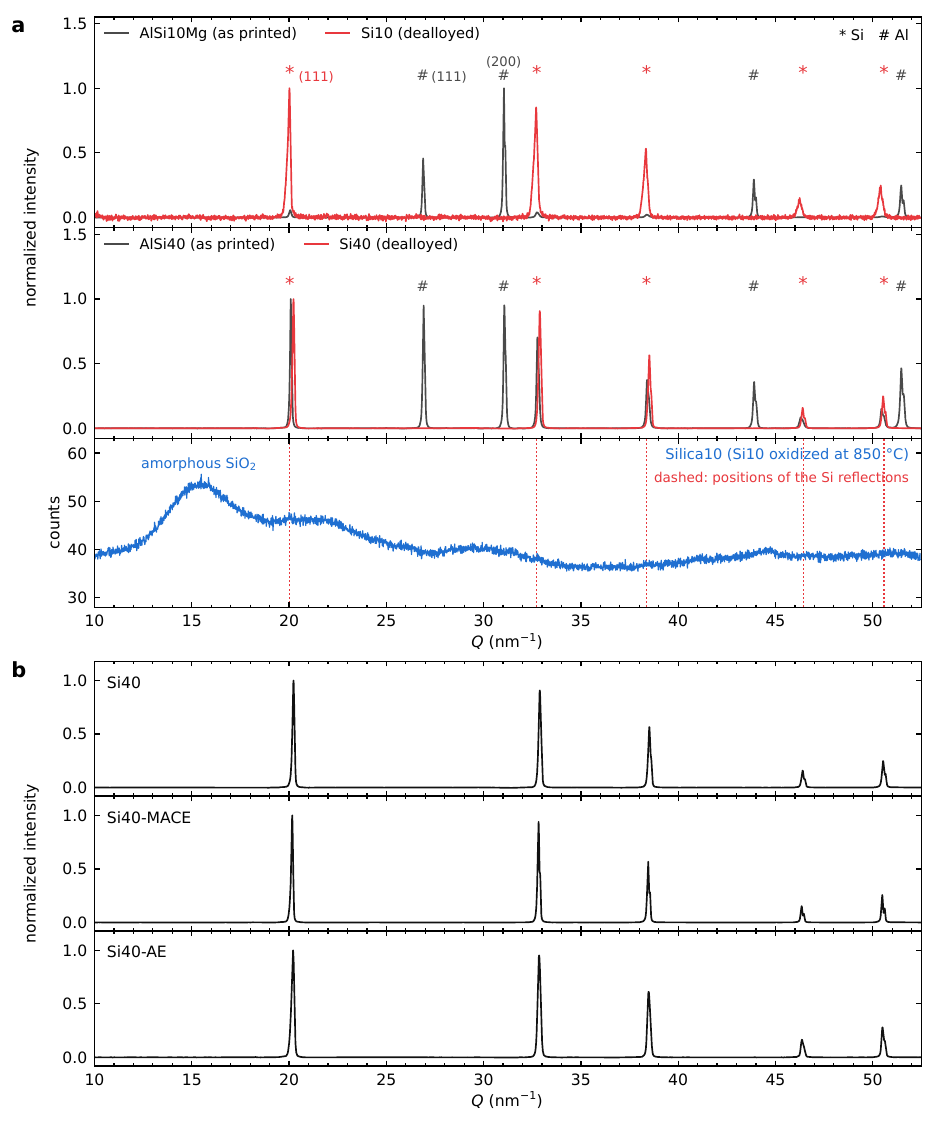}
\caption{\textbf{Dealloying and both porosification routes preserve crystalline silicon, and oxidation converts it into amorphous silica.} Laboratory X-ray diffraction against $Q=4\pi\sin\theta/\lambda$, after subtraction of a smooth background; intensities normalized to the strongest reflection. \textbf{a}, As-printed and dealloyed AlSi10Mg (top) and AlSi40 (middle), and Si10 after oxidation at 850\,\textdegree C (Silica10, bottom; counts as measured). Complete disappearance of the Al reflections confirms quantitative removal of the aluminium phase, while the unchanged Si reflections show that the crystalline silicon framework is preserved. No \ce{Mg2Si} phase is detected in the AlSi10Mg specimens. After oxidation no Si reflection remains (dashed lines, positions of the Si reflections). Only the broad scattering of amorphous silica is observed. \textbf{b}, Si40 after metal-assisted chemical etching and after anodic etching. Only crystalline silicon reflections are observed, and neither treatment measurably changes their widths or positions: long-range crystalline order is retained throughout the ligaments and crystallites despite hierarchical pore formation.}
\label{fig:PXRD_pristine}\label{fig:PXRD_Si40}
\end{figure}
\clearpage

\begin{figure}[htbp]
\centering
\includegraphics[width=0.9\linewidth]{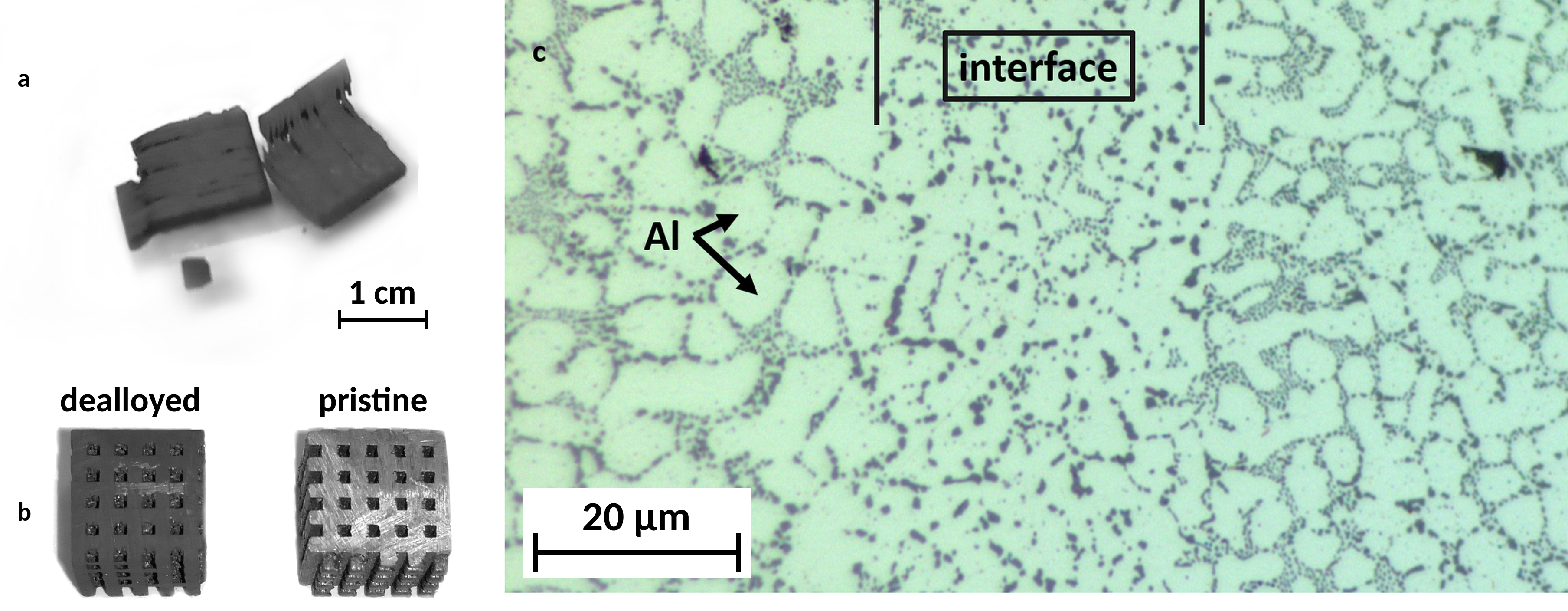}
\caption{\textbf{Solidification microstructure determines the mechanical stability during dealloying.}
\textbf{a}, Delamination of an AlSi10Mg specimen during selective dealloying, occurring preferentially along the interfaces between adjacent laser scan tracks.
\textbf{b}, AlSi40 lattice cubes as printed (right) and after 24~h of complete dealloying (left), which keeps the printed shape. Background removed.
\textbf{c}, Polished cross-section of the as-printed AlSi10Mg microstructure. At the interfaces between neighbouring scan tracks, the primary $\upalpha$-Al phase (white) segregates while the Al--Si eutectic—the precursor of the coral-like silicon network—is least interconnected. During solidification, the decreasing solubility of Si in Al causes silicon to be rejected into the advancing melt, producing this segregation pattern\cite{prashanth_microstructure_2014}. The resulting discontinuous silicon framework locally weakens the structure and promotes delamination during selective dealloying, whereas the interconnected primary silicon crystallites in AlSi40 preserve mechanical integrity.}
\label{fig:delamination}
\end{figure}
\clearpage

\begin{figure}[htbp]
\centering
\includegraphics[width=0.9\linewidth]{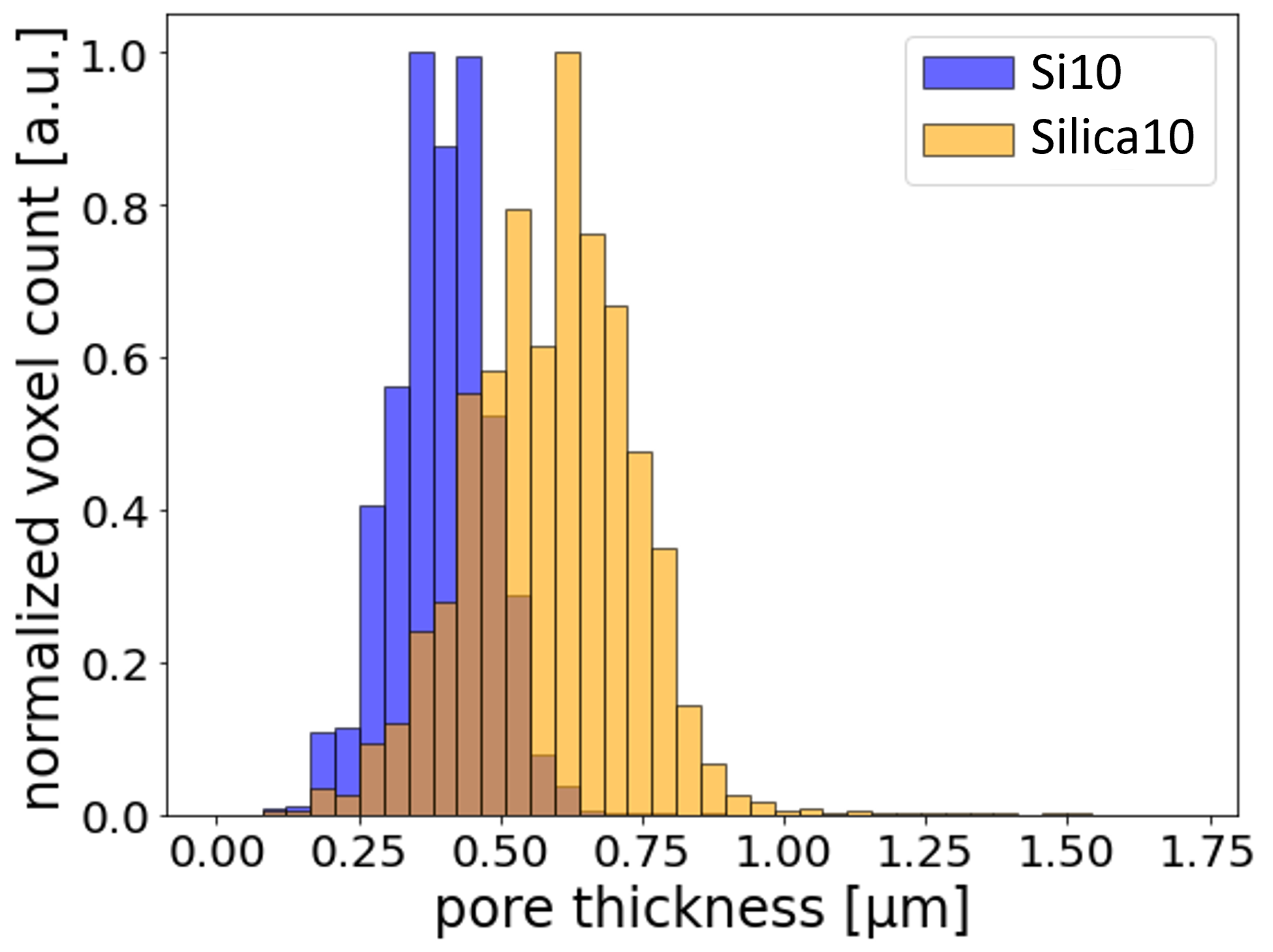}
\caption{\textbf{Thermal oxidation preserves the macroporous hierarchy.} H2 pore-size distributions of Si10 and Silica10 obtained from X-ray nanotomography. Thermal oxidation shifts the mean cavity size from 0.42 to 0.63~\textmu m and keeps the micrometre-scale pore network open. Pore-thickness distributions were calculated from maximal inscribed spheres, rebinned into groups of ten bins, and normalized to the maximum voxel count.}
\label{fig:PSD}
\end{figure}
\clearpage

\begin{figure}[htbp]
\centering
\includegraphics[width=0.9\linewidth]{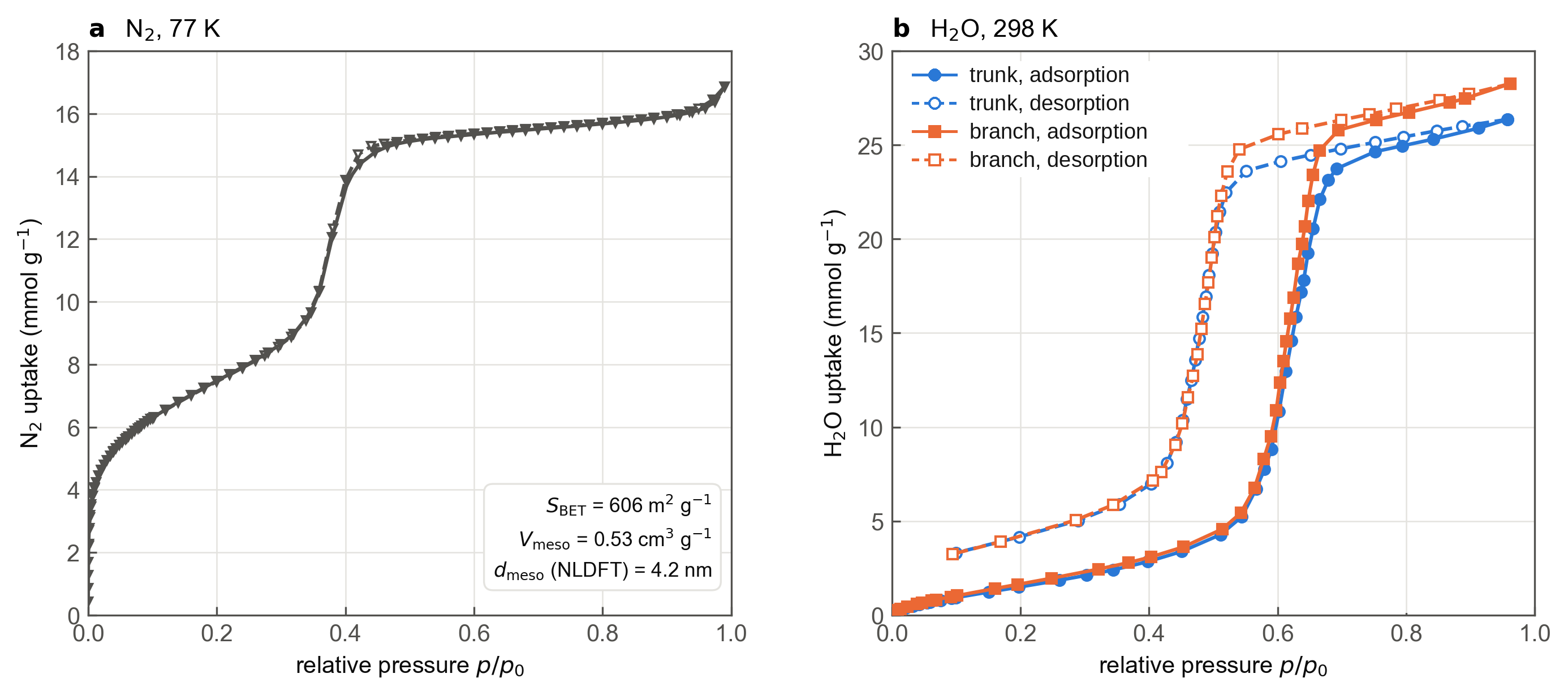}
\caption{\textbf{Nitrogen and water-vapour physisorption characterization of the transformed monolith.}
  \textbf{a}, Nitrogen adsorption--desorption isotherm (77~K) of the transformed silica (Silica10Meso). The BET specific surface area $S_\mathrm{BET}$, the mesopore volume $V_\mathrm{meso}$ and the NLDFT-derived mesopore diameter $d_\mathrm{meso}$ are indicated in the panel.
  \textbf{b}, Water-vapour adsorption--desorption isotherms (298~K) of the trunk and branch regions of the monolith. The similar isotherms indicate comparable pore characteristics in both regions. The desorption branches remain open at low relative pressure owing to rehydroxylation of the calcined silica surface.}
\label{fig:sorption}
\end{figure}
\clearpage

\begin{figure}[htbp]
\centering
\includegraphics[width=\linewidth,height=0.6\textheight,keepaspectratio]{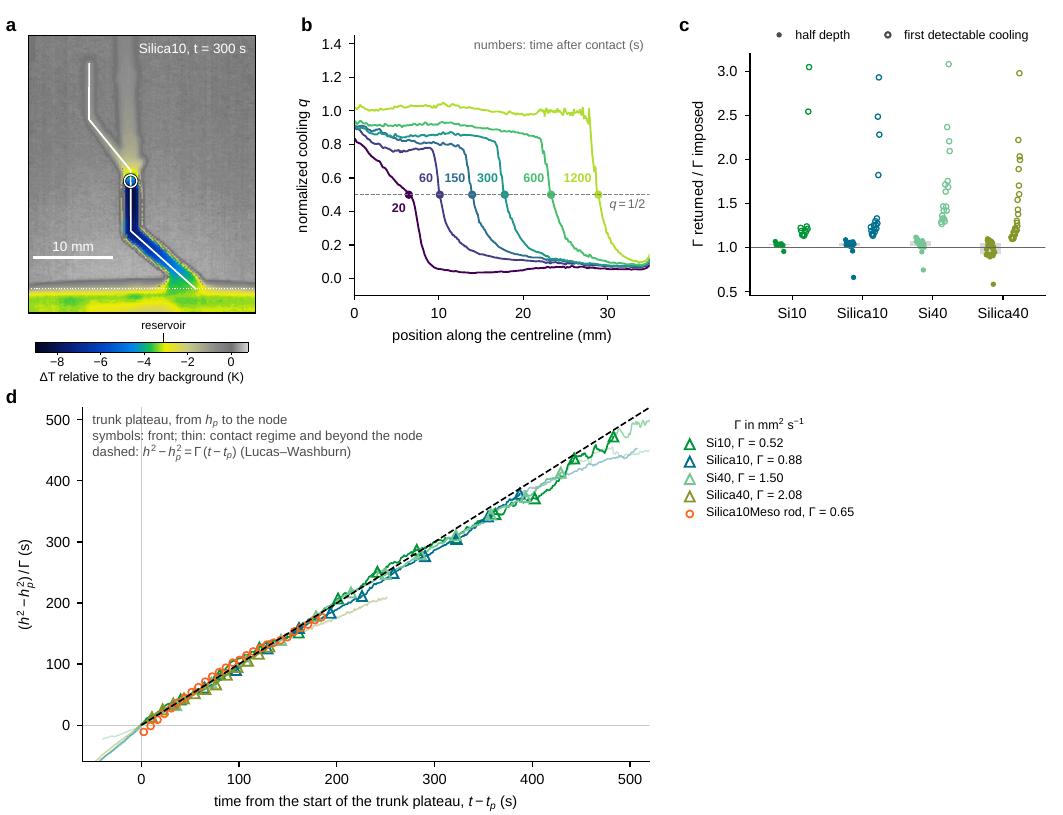}
\caption{\textbf{From thermograms to imbibition rates.}
\textbf{a}, Silica10 recording at $t=300$~s with the fitted centreline and the front at half the depth of the local cooling (circle); dotted, water line. Colour, apparent temperature $\Delta T$ relative to the dry background of the same frame (emissivity not corrected). The reservoir is $3.1$~K colder than the background.
\textbf{b}, Normalized cooling $q$ along that centreline at successive times (s after contact). The front is where $q$ crosses one half.
\textbf{c}, Simulated records: imbibition rate returned by the half-depth front (filled; grey boxes, interquartile range) and by the first detectable cooling (open), relative to the imposed value, for all thermal parameters that reproduce the measured front width.
\textbf{d}, Master curve of the trunk stage: each record anchored at the start of its trunk plateau ($h_p$, $t_p$) and divided by its plateau $\Gamma$; symbols, plateau to the node; thin lines, contact regime and beyond the node; circles, Silica10Meso rod (Extended Data Fig.~\ref{fig:elastocap}d), from contact; dashed, Lucas--Washburn (Supplementary Note~3).}
\label{fig:gamma_trunk}
\end{figure}
\clearpage

\begin{figure}[htbp]
\centering
\includegraphics[width=\linewidth]{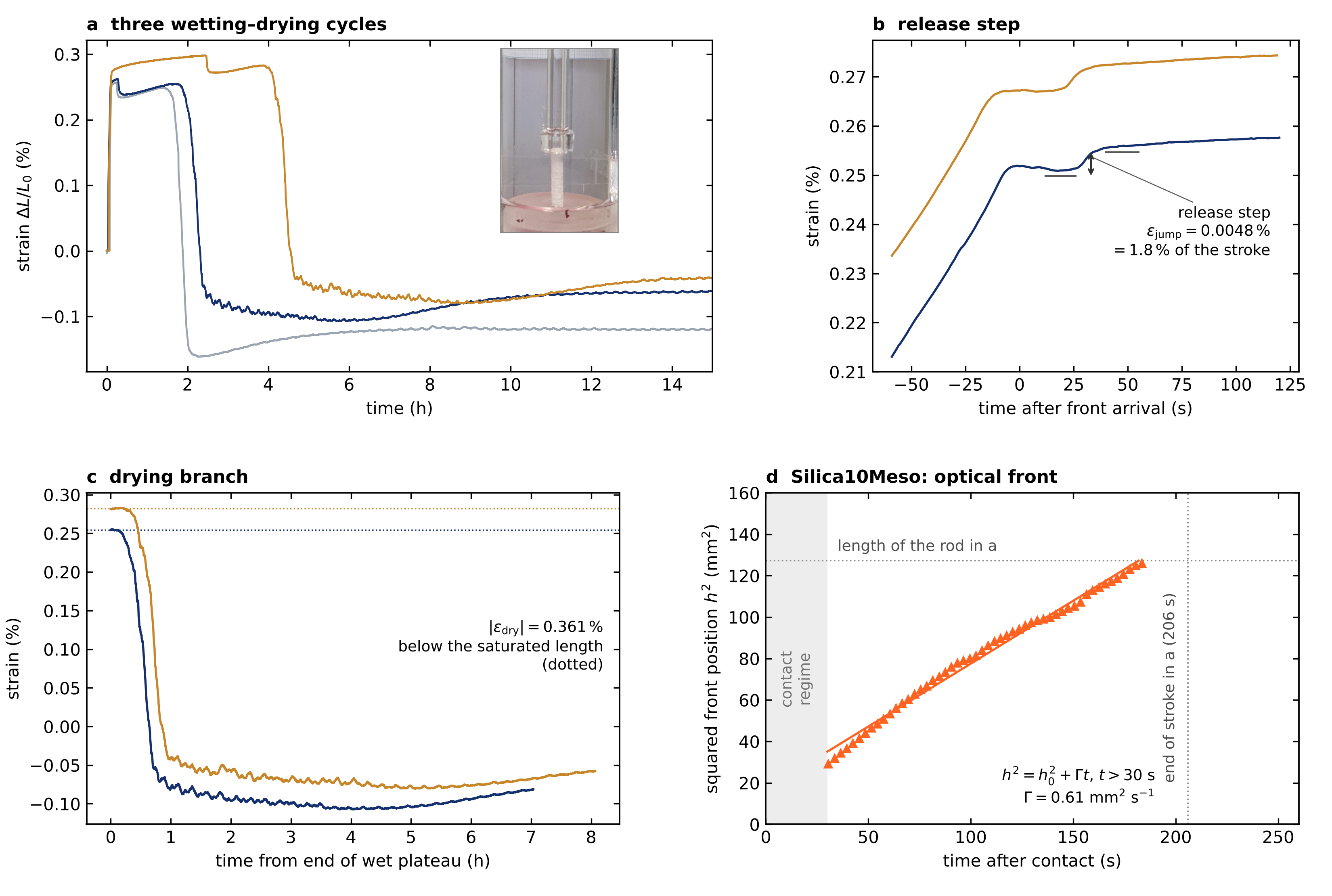}
\caption{\textbf{Dilatometric and optical records behind Fig.~\ref{fig:imbibition}d.}
\textbf{a}--\textbf{c}, One 11.3-mm Silica10Meso rod over three wetting--drying cycles.
\textbf{a}, Axial strain against time (grey, blue and orange: cycles 1--3). Each run starts from the dry rod, wetted from a reservoir and dried after its removal (cycle~1 from the as-prepared state). Inset, the dry rod under the glass pushrod.
\textbf{b}, End of imbibition, cycles 2 and 3: when the front reaches the far end, the Laplace contraction is released in a step (arrow; grey bars, averaging windows) of $0.0048\,\%$, $1.8\,\%$ of the stroke, against $36\,\%$ for Vycor~7930.
\textbf{c}, Drying, cycles 2 and 3: receding menisci contract the rod $0.36\,\%$ below its saturated length (dotted).
Ratios of the three strains give $\Delta f=-103$ to $-109$~mJ\,m$^{-2}$ and a meniscus-to-surface pore radius ratio of 38, independently of rod length and modulus (Supplementary Note~7).
\textbf{d}, Squared front height in a second Silica10Meso rod ($2.3$~mm diameter), followed optically (Methods), beyond the contact regime (grey); line, $h^2=h_0^2+\Gamma t$ fitted for $t>30$~s, $\Gamma=0.61$~mm$^2$\,s$^{-1}$. The front reaches the length of the rod in \textbf{a} after $186$~s. The stroke ends after $206$~s (dotted).}
\label{fig:elastocap}
\end{figure}
\clearpage

\clearpage
\setcounter{section}{0}
\setcounter{equation}{0}
\setcounter{table}{0}
\setcounter{footnote}{0}
\renewcommand{\theequation}{S\arabic{equation}}
\renewcommand{\theHequation}{S.\arabic{equation}}
\renewcommand{\thetable}{\arabic{table}}
\renewcommand{\theHtable}{SI.\arabic{table}}
\renewcommand{\tablename}{Supplementary Table}
\renewcommand{\textfraction}{0.05}
\renewcommand{\topfraction}{0.95}
\renewcommand{\bottomfraction}{0.95}
\renewcommand{\floatpagefraction}{0.9}
\null\vskip 2em
\begin{center}
{\LARGE \textbf{Supplementary Information for}\\[0.6cm]
{\Large Architecting water into silicon and silica}\par}
\vskip 1.5em
{\large \lineskip .5em
\begin{tabular}[t]{c}\small Manfred May, Philipp Timm, Maria Isabelle Maiwald, Serhan Acikgöz,\\ \small Dirk Herzog, Jingxuan Zeng, Imke Greving, Sami Wirtensohn,\\ \small Berit Zeller-Plumhoff, Andreas Moschallski, Arne Speerforck, Ingomar Kelbassa,\\ \small Michael Fröba, Howard A. Stone, Manuel Brinker and Patrick Huber\textsuperscript{*}\end{tabular}\par}
\end{center}
{\renewcommand{\thefootnote}{\fnsymbol{footnote}}\footnotetext[1]{Corresponding author: \texttt{patrick.huber@tuhh.de}}}
\par\vskip 1.5em
\setcounter{tocdepth}{2}
{\footnotesize\sloppy\setlength{\emergencystretch}{2em}\tableofcontents}

\section*{Scope and nomenclature}

The main text uses H0/H1 for the printed macroscopic topology, H2 for the
micrometre-scale cavities created by dealloying, H3 for the bicontinuous
nanoporous framework and H4 for a finer pore population introduced within its
walls. H4 can be produced by anodic porosification of silicon or, after
oxidation, by pseudomorphic mesostructuring of silica with the surfactant cetyltrimethylammonium bromide (CTAB). These are
alternative routes rather than successive treatments of the same specimen.
Si10 and Si40 denote dealloyed structures made from AlSi10Mg and AlSi40,
respectively. Silica10 is fully oxidized, whereas Silica40 reaches only
$72.2\pm0.5\%$ conversion and is therefore an oxidized Si--SiO$_2$ body.
Silica10Meso denotes pseudomorphically mesostructured Silica10.

\paragraph{Pore-size terms.} Pore classes follow the IUPAC recommendation\cite{Thommes2015}: mesopores are $2$--$50$~nm wide, macropores are wider than about $50$~nm, and nanopore is the collective term for pores up to about $100$~nm. The printed network (H0/H1) is macroscopic and lies outside this classification. The micrometre-scale cavities (H2) are macropores. The wall pores (H4), $16$~nm wide in anodized silicon and $4$~nm in Silica10Meso, are mesopores. The gaps of the framework (H3), $30$--$100$~nm wide between ligaments of $50$--$200$~nm (Supplementary Note~3), lie on either side of the $50$-nm boundary, so this level is called nanoporous. Vycor and the mesoporous silicon film are mesoporous in this classification. Where the class is not at issue, they are called nanoporous, as is common for such materials.

\section{Supplementary Note 1: Fabrication of the fourth hierarchy level and structural characterization}

The first three hierarchy levels establish the hydraulic architecture of the vascular materials. Laser powder-bed fusion defines the macroscopic transport topology (H0/H1), selective dealloying generates the micrometre-scale transport network (H2) together with the bicontinuous nanoporous framework responsible for capillary pressure generation and dynamic surface activation (H3). Introducing an additional hierarchy level (H4) offers the possibility of further increasing the internal surface area while preserving the hydraulic transport architecture. We therefore evaluated three complementary approaches for adding a fourth level without degrading the hierarchical hydraulic framework.

\paragraph{Metal-assisted chemical etching: fast etching that leaves the internal framework intact}

Metal-assisted chemical etching (MACE) was explored with three silver-deposition routes (I--III, Extended Data Fig.~4a). The etching solution was HF (48\,\%):ethanol (99.8\,\%):\ce{H2O2} (30\,\%) at a volume ratio of 2:3:1. In all three routes it etched the silicon ligaments rapidly from the outside. Within approximately 30~s the near-surface ligaments were removed, whereas the internal coral-like framework remained intact and crystalline (Extended Data Fig.~5b). The specific surface area changed only slightly, from
$S_m=5.2$ to $4.7$~m$^{2}$\,g$^{-1}$. Under these conditions MACE thus reshapes the framework from the outside rather than adding internal interface, and anodic etching was chosen to introduce the fourth hierarchical level. \textbf{Safety:} Before immersion in the etching solution, the pore network was completely filled with water to prevent excessively vigorous reactions and splashing of the HF solution.

\paragraph{Anodic etching: extending the hydraulic hierarchy}

Residual aluminium incorporated during dealloying acts as a p-type dopant, as confirmed by hot-point-probe measurements, thereby enabling electrochemical anodization of the bicontinuous silicon framework\cite{Sailor2011,Canham2018}. Anodic etching acts inside the ligaments: it preserves the hierarchical hydraulic architecture while introducing a sparse population of mesopores with an average diameter of $16.4\pm5.9$~nm inside the silicon ligaments. The specific surface area increases by 44\,\%, from
$S_m=5.2$ to $7.5$~m$^{2}$\,g$^{-1}$, while the coral-like transport framework remains unchanged. Nitrogen sorption measurements (Extended Data Fig.~4c) confirm the increase in internal surface area, although the mesopore volume is too small to permit a reliable pore-size-distribution analysis.

Etching was performed galvanostatically under the conditions given in Methods. Because the current was held constant, the current per internal area decreases as etching adds surface. Wireless anodization, in which the specimen is polarized by the field between two feeder electrodes instead of being contacted, has been demonstrated for titanium\cite{Sopha2021}, and contactless etching produces porous silicon on wafers\cite{Zhao2016}. Applied to the dealloyed framework, it could remove the wired contact and with it the limit on the current density, and so reach higher specific surface areas.

\paragraph{Pseudomorphic transformation: Ordered mesopores in the silica walls}

The fourth hierarchical level can also be engineered after oxidation, in the
silica rather than in the silicon. Treating an oxidized Silica10 monolith
with an alkaline solution of the structure-directing surfactant CTAB at
115\,\textdegree C converts the wall material into an MCM-41-type hexagonal
mesophase by pseudomorphic transformation\cite{Babin2007}: the silica
dissolves and reprecipitates around the surfactant micelles \emph{in place}, so
that the external form of the object and the pore architecture above the
mesoscale are retained while the interior of the walls is rebuilt. Calcination
then removes the template (Methods). The material obtained in this way is
referred to as Silica10Meso. Nitrogen physisorption at 77~K (3Flex, Micromeritics; samples degassed at 150~$^{\circ}$C for 20~h; evaluation with MicroActive 7.01) gives an NLDFT mesopore diameter of 4.2~nm (Extended Data Fig.~8a). Water vapour sorption at 298.15~K (VSTAR, Quantachrome; evaluation with Vstar Isotherms Analysis 2.0.3) on the trunk and branch regions of the monolith yields similar isotherms, indicating similar mesostructures in the sampled trunk and branch regions (Extended Data Fig.~8b).

The treatment is designed as a pseudomorphic wall transformation rather than
as an etch, and microscopy confirms retention of the external form and coarser
pathways. Before transformation, water imbibes into the trunk of a printed
Silica10 tree at $\Gamma=0.88\pm0.11$~mm$^{2}$\,s$^{-1}$, read from the
advancing front in the thermographic records (Fig.~4a; Supplementary Note~4).
After transformation, the front followed optically in a second rod gives
$\Gamma=0.61$~mm$^{2}$\,s$^{-1}$ (Extended Data Fig.~10d). Independently, the water-triggered
strain of an 11.3-mm Silica10Meso rod is complete after 206~s, giving
$\Gamma_{\mathrm{wall}}=L^{2}/t=0.62$~mm$^{2}$\,s$^{-1}$ (Supplementary
Note~7). The agreement is consistent with the mechanical response time being largely set by vascular
delivery. Both measurements retain about $70\,\%$ of the parent rate. Filling the mesoporous walls thus
slows the response only moderately, as expected for mesopores grown inside the
conduit walls, while the delivery architecture itself is retained.
What changes
most strongly is the internal interface and, with it, the pore volume. The BET specific surface area rises from $33$ to
$606$~m$^{2}$\,g$^{-1}$ (see Extended Data Fig.~8a) and the interfacial density
$a_v=S_m\rho_{\mathrm{app}}$ (Methods) from $13.6$ to
$500$~m$^{2}$\,cm$^{-3}$, a thirty-sevenfold increase, while the gravimetric
porosity falls from $0.813$ to $0.625$ and the apparent density rises
correspondingly from $0.41$ to $0.825$~g\,cm$^{-3}$: mesoporous wall substance
now occupies volume that was previously macropore. The increase in internal surface area is therefore accompanied by a decrease in the volumetric sorptivity
$\SsV=\varphi\sqrt{\Gamma}$, from $0.76$ to
$0.49$~mm\,s$^{-1/2}$. Transmission electron micrographs of a parent wall and of a
transformed wall are compared in Fig.~3d (centre and right).

\paragraph{Phase analysis and oxidation}

Neither anodic etching nor metal-assisted chemical etching produced detectable broadening of the silicon Bragg reflections (Extended Data Fig.~5b), consistent with retention of the long-range crystalline order of the silicon ligaments. Laboratory X-ray diffraction detects no crystalline $\upalpha$-Al phase after dealloying in either precursor alloy (Extended Data Fig.~5a) and no \ce{Mg2Si} phase in Si10, in contrast to previous reports\cite{hadadzadeh_contribution_2019}. Aluminium retained in the silicon at dopant level, which enables anodic etching, lies below the detection limit of this method. Thermal oxidation reduced the specific surface area by $31\,\%$ (Si10) and $25\,\%$ (Si40), more than the 15--20\,\% typical of planar mesoporous silicon\cite{riikonen_surface_2012}, indicating coarsening within the ligament walls rather than oxide growth alone.

\paragraph{Crystallographic texture of the printed precursors.}
The preferred crystallographic orientation is most clearly revealed by the Al(200) reflection (Extended Data Fig.~2b,c). The fourfold symmetry of the Al(111) and Al(200) intensity distributions reflects the rectangular laser scan strategy used during PBF-LB/M. The Al(200) planes preferentially align parallel to the scan tracks, consistent with directional solidification under the high cooling rates ($10^{3}$--$10^{8}$~K\,s$^{-1}$) characteristic of laser powder-bed fusion\cite{das_laser_2010,Herzog2016}. Under these conditions, constitutional undercooling promotes the cellular microstructure that later gives rise to the coral-like pore network after dealloying, while the extended solubility of silicon favours preferential growth of the cubic $\langle100\rangle$ direction. Because the melt pool is surrounded by the previously solidified material, heat is extracted predominantly into the underlying layers, producing radial thermal gradients that generate the observed crystallographic texture\cite{Thijs2013}.

The same solidification mechanism applies to AlSi40, where a cellular microstructure is likewise present. Here, however, primary silicon crystallites solidify first and can act as randomly oriented nucleation sites for the subsequent $\upalpha$-Al phase, substantially reducing the in-plane texture (Extended Data Fig.~2f). A weaker preferred orientation remains along the build direction: whereas randomly oriented aluminium typically exhibits a stronger Al(111) than Al(200) reflection\cite{persson2020al}, both reflections have comparable intensity in AlSi40 (Extended Data Fig.~5a), indicating a residual out-of-plane texture arising from the directional heat flow during solidification.

\paragraph{Pore orientation.} In the directional dark-field images of a Si10 strut (Fig.~3b) the H2 cavities are elongated and aligned with the build direction, perpendicular to the powder bed. They are the former $\upalpha$-Al cells, which in laser powder-bed fusion grow along the direction of heat extraction, consistent with the solidification texture of the printed alloy (Extended Data Fig.~2).

\paragraph{X-ray nanotomography: optics and segmentation.}
In the transmission X-ray microscope (Methods), a 1.8~mm condenser provided a $100\times100$~\textmu m$^{2}$ field of view, and a 300~\textmu m Fresnel zone plate served as the objective. Both optics had a minimum zone width of 50~nm and were combined with matching Zernike phase rings in the back focal plane. Directional dark-field imaging was implemented by replacing the phase rings with dark-field apertures that suppressed the direct beam and selecting the illumination direction with an additional condenser aperture. For the analysis, volumes were cropped to remove preparation artefacts. The pore network was separated from the surrounding air using a two-dimensional convex hull, and edge artefacts were suppressed by three-dimensional erosion with a 10-voxel cubic kernel and six-neighbourhood connectivity.

\section{Supplementary Note 2: Hydraulic descriptors and the design map}

The hydraulic design map of Fig.~4c plots the interface-wetting speed $a_v\Gamma$ against the imbibition rate $\Gamma$. Spontaneous imbibition into the vascularized architectures is characterized by four
intrinsic hydraulic descriptors. The first two describe how liquid moves, the
last two what the advancing front generates.

\paragraph{Imbibition rate.} The slope of the Lucas--Washburn law,
$h^{2}(t)=\Gamma t$. It is the primary descriptor used here, and the abscissa of
the hydraulic design map, because it is measured directly, without a closure or
an assumed tortuosity. One rate per vascularized architecture is used: the plateau of the position-resolved reading of its trunk (Supplementary Notes~3 and~4). The balance records of
Fig.~4b support this and check its level (Supplementary Note~4).

\paragraph{Darcy permeability.} The classical descriptor of forced flow,
$u=-(k/\eta)\nabla p$, obtained here not under applied pressure but from 
capillary-rise experiments, by combining the Lucas--Washburn law with the
Kozeny--Carman closure,

\begin{equation}
k=\frac{\varphi\tau^{2}\eta^{2}\Gamma^{2}}{2\sigma^{2}\cos^{2}\theta},
\label{si:eq:perm}
\end{equation}

as set out in the Methods. It is the only one of the four that requires a
structural closure and an assumed tortuosity. With the conservative $\tau=1.2$
adopted throughout, the tabulated permeabilities are lower bounds within this single-radius closure, that is, equivalent values
(Supplementary Note~5).

\paragraph{Volumetric sorptivity.} The cumulative uptake 
of liquid volume, $I(t)=\SsV\sqrt{t}$, as introduced by Philip\cite{Philip1957}, which in the sharp-front limit becomes

\begin{equation}
\SsV=\varphi\sqrt{\Gamma},
\label{si:eq:sorptivity}
\end{equation}

and is therefore fixed by the measured porosity and imbibition
rate\cite{Hall1989,HallHoff2021}. The product $\rho_w\SsV$ is the water absorption coefficient used in standards for porous construction materials (EN ISO 15148). It also sets the dry-out-limited heat flux,
$q_{\mathrm{cap}}=\rho h_{fg}\SsV^{2}/(2\varphi L)$, which follows from the $q_{\mathrm{cap}}$ of the Methods.

\paragraph{Surface-activation sorptivity.} The surface-activation sorptivity extends Philip's concept of sorptivity to the liquid--solid internal interface wetted during imbibition,

\begin{equation}
\SsS=a_v\sqrt{\Gamma},
\end{equation}

with $a_v$ the volumetric internal surface area. It measures the rate at which
imbibition converts dry internal surface into wetted, hydraulically active
interface.

\subsection{Single-scale reference and conservative bound}

In a material where one pore population carries the flow and provides the interface, both are governed by the same radius:

\begin{equation}
a_v=\frac{2\varphi}{r},
\qquad
\Gamma=\frac{r\sigma\cos\theta}{2\eta\tau^{2}},
\end{equation}

so that

\begin{equation}
\SsS=\frac{\varphi\sigma\cos\theta}{\eta\tau^{2}}\,\Gamma^{-1/2},
\qquad\text{equivalently}\qquad
a_v\Gamma=\frac{\varphi\sigma\cos\theta}{\eta\tau^{2}}.
\label{si:eq:ceilingSI}
\end{equation}

The radius cancels. The interface gained by refining the pores is exactly cancelled by the transport speed lost, and a single-scale material can only move along the locus $\SsS\propto\Gamma^{-1/2}$ for a specified tortuosity and
contact angle. Equation~\eqref{si:eq:ceilingSI} is therefore the single-scale limit for a given porosity, tortuosity and contact angle, not a universal numerical ceiling. The single-scale limit in Fig.~4c uses $\tau^2=3.6$, the tortuosity adopted for Vycor\cite{Gruener2009}, and $\cos\theta=1$. The two Vycor batches (below) lie at $0.64$ and $0.87$ of their lines. Because $\tau\geq1$ and $\cos\theta\leq1$, the assumption-independent favourable bound, the ideal capillary-bundle limit of straight, fully wetting cylindrical capillaries, is
\begin{equation}
a_v\Gamma\leq\frac{\varphi\sigma}{\eta}.
\label{si:eq:universalbound}
\end{equation}

The map is plotted against $\Gamma$ rather than against $k$. The two carry the same information, since $k\propto\Gamma^{2}$, but the permeability axis would import the
Kozeny--Carman closure and the assumed tortuosity into the horizontal
coordinate.

The hierarchical architectures violate the single-scale assumption directly. Their internal surface resides on the nanoporous ligament walls (H3/H4) while
transport is carried by the interconnected micrometre network (H2). The geometric hydraulic radius $r_g=2\varphi/a_v$, which reflects the total internal
surface, therefore does not coincide with the effective transport radius $r_{\mathrm{eff}}$ inferred from the imbibition rate: $r_g=120$--$212$~nm against $r_{\mathrm{eff}}=21$--$83$~nm (Supplementary Table~\ref{si:tab:designmap}). Their
ratio is informative rather than contradictory, and is analysed in Supplementary
Note~5.

Silica10Meso provides the decisive scale separation. Its mesoporous walls give
$a_v=500$~m$^2$\,cm$^{-3}$ and $r_g=2.5$~nm, whereas the directly observed
optical front gives $\Gamma=0.61$~mm$^2$\,s$^{-1}$ (Extended Data Fig.~10d) and hence
$a_v\Gamma=304$~m\,s$^{-1}$. It therefore lies about 24-fold above the
$\tau^2=3.6$ reference relation and 6.8-fold above the ideal capillary-bundle
limit of Eq.~\eqref{si:eq:universalbound}, the upper bound of Lucas--Washburn flow for any single
pore size at the same porosity. The independent strain-derived rate, $0.62$~mm$^2$\,s$^{-1}$,
agrees within $2\,\%$ (Supplementary Note~7).

\subsection{Reference materials}

\paragraph{Measured references.} Four single-scale materials with directly measured imbibition rates serve as references (Supplementary Table~\ref{si:tab:designmap}). Two batches of
Vycor~7930 glass, a model system for the dynamics of fluids in mesopores\cite{Valiullin2006}, with pore radii of $3.3$ and $4.7$~nm give
$\Gamma=0.0210$ and $0.0401$~mm$^{2}$\,s$^{-1}$ from the neutron-radiography and
filling-time measurements of Gruener et al.\cite{Gruener2009,Gruener2012}. Both were measured in our laboratory on monoliths about $30$~mm high, sealed except for the bottom face. The front was followed to the top, so the comparison over 3~cm needs no extrapolation in height. Independent
evaluation routes agree within $1\,\%$. A mesoporous silicon film measured in the present work gives $\Gamma=0.032$~mm$^{2}$\,s$^{-1}$ and provides the
chemistry-matched silicon reference. None of the measured single-scale materials exceeds $0.04$~mm$^{2}$\,s$^{-1}$, against $0.52$--$2.08$~mm$^{2}$\,s$^{-1}$ for the architectures.

The fourth reference, CoralPor~1000 (Schott AG, Mainz, Germany), is a porous glass with a modal pore diameter of $8.5$~nm. Measured in our laboratory on a plate $12.5$~mm high, it gives $\Gamma=0.034$~mm$^{2}$\,s$^{-1}$, with $\varphi=0.284$ and $a_v=169$~m$^{2}$\,cm$^{-3}$ from nitrogen sorption. With these values and the same imported $\tau^{2}=3.6$ as for Vycor, it lies at about $1.0$ times Eq.~\eqref{si:eq:ceilingSI} (Supplementary Table~\ref{si:tab:designmap}).

\paragraph{Hierarchical reference materials.} The division of labour between a coarse pore population that carries the flow and a fine one that provides the interface is established for silica monoliths made by sol--gel processing accompanied by phase separation\cite{Nakanishi2006,Nakanishi2007,Feinle2016}. Micrometre-sized macropores surround a skeleton that contains mesopores of about $10$~nm, and such monoliths serve as chromatographic columns\cite{Minakuchi1996} and as flow reactors\cite{Galarneau2016}. Their skeleton can be converted into an MCM-41-type mesophase by the pseudomorphic transformation used here for Silica10Meso\cite{Babin2007,Galarneau2016}, and hierarchically porous silica and nanoporous glass have also been shaped by three-dimensional printing\cite{Putz2018,Moore2020}. These materials are characterized by their permeability under forced flow. We are not aware of measured rates of spontaneous imbibition for them, and they are therefore not shown in Fig.~4c, which contains only materials whose imbibition rate was measured. Because their flow and their interface also reside in different pore populations, they are not bound by Eq.~\eqref{si:eq:ceilingSI} and are expected to lie above the single-scale limit as well.

\section{Supplementary Note 3: Extracting imbibition rates}

\subsection*{Front positions from the infrared records}

The front records of Fig.~4a were extracted from the infrared recordings of the four experiments, one frame per second of experiment time (data deposit, see Data availability). The recordings are colour-mapped exports whose colour bar rescales from frame to frame, so every frame was first decoded to its own colour-bar scale, and the burnt-in overlays were masked. The conduit centrelines are the axes of straight strut segments fitted to the wetted outline at the end of each record. The front height $h$ is the arc length along this centreline from the water surface. Along it the signal was normalized twice: against the dry background and the reservoir of the same frame, which removes the drift of the uncooled camera and the rescaling of the colour bar, and then position by position between the dry state ($q=0$) and the final wetted state ($q=1$) of the same pixel. The front is the furthest position at which $q$ crosses one half, cooled behind and dry ahead, followed from frame to frame. Positions whose final cooling stays below half that of the trunk, thin or partly wetted strut sections, are excluded. The contact instant is the first frame in which the base of the conduit begins to cool.

The half-depth criterion is needed because the cold region has no sharp edge. Heat conducted along the skeleton from the dry part, water drawn up from the warmer reservoir and the blur of the camera spread the thermal front over $2.9$, $3.2$, $7.4$ and $4.5$~mm in Si10, Silica10, Si40 and Silica40. It is broadest in Si40, whose silicon skeleton conducts heat best. A one-dimensional model of a wetted conduit with these ingredients (evaporative sink, conduction, advection of reservoir water, camera blur, colour quantization and noise), driven by an imposed front $h=\sqrt{\Gamma t}$, shows that the half-depth position returns $\Gamma$ with median deviations of $-1$ to $+4\,\%$ and interquartile ranges within $-8$ to $+7\,\%$ for all four materials (Extended Data Fig.~9c). Single parameter sets at the edge of the measured front width return up to $40\,\%$ less. A front placed at the first detectable cooling overestimates $\Gamma$ by $19$--$24\,\%$ in the median, and by $47\,\%$ in Si40.

The image scale is that of the original analysis of the same recordings, $6.43$, $7.00$, $8.00$ and $6.71$ pixels per mm. A check against the printed trunk width agrees only to $5$--$10\,\%$, so the scale is taken as uncertain by $\pm5\,\%$, which is $\pm10\,\%$ in $\Gamma$. The imbibition rate used throughout is the plateau of the position-resolved reading of each trunk (Supplementary Note~4). Its uncertainty combines in quadrature the spread of that reading over the velocity windows, with its regression error and the bracket on $j_e$, the image scale, the front criterion (the deviation found on the simulated records) and the centreline geometry (a second geometry from a different late-time window). The zero point of $h$ and the contact instant drop out of a derivative. The totals are $13$--$18\,\%$ (Supplementary Table~\ref{si:tab:trunkfit}). The image scale and, for Silica40, the reading itself are the largest terms.

\subsection*{The trunk stage and the closed-form solution}

Evaporation removes water from the wetted column, so every record bends below its own tangent $\Gamma t$, and at the trunk--branch node the cross-section, the evaporating perimeter and the volume activated per unit rise change at once. While $h\le L_t$, the cross-section $A_t$ and the wetted perimeter $P_t$ are constant, and the transport equation of Supplementary Note~4 integrates to\cite{Fries2008}

\begin{equation}
h^{2}(t)=h_\infty^{2}+\bigl(h_0^{2}-h_\infty^{2}\bigr)\,\mathrm{e}^{-2\beta t},
\qquad
\beta=\frac{j_eP_t}{2\varphi A_t},
\qquad
h_\infty^{2}=\frac{\Gamma}{2\beta},
\label{si:eq:trunkclosed}
\end{equation}

whose short-time limit is $h^{2}\to\Gamma t$ and whose long-time limit is an evaporation-limited plateau. Fitted with three parameters per specimen ($\Gamma$, $\beta$, $h_0$) and no fitted geometry, it describes each trunk record as a whole, with root-mean-square deviations of $0.27$--$0.86$~mm in $h$ and $R^{2}=0.986$--$0.998$, and it fixes the initial front position $h_0$ (Supplementary Table~\ref{si:tab:trunkfit}). It is not used to determine $\Gamma$. A single fit has to absorb the faster filling of the contact regime near the reservoir and, within the fit window up to the printed trunk length $L_t=31.6$~mm, part of the deceleration beyond the node, which lies at $17$--$26$~mm in the trees of Fig.~4a. Its $\Gamma$ therefore exceeds the trunk plateau by $25$ and $57\,\%$ in Silica10 and Silica40, where the contact regime is strongest, and its $\beta$ does not measure evaporation alone. The Si40 record shows no evaporative curvature and rises above the closed form beyond about $250$~s. These biases are why $\Gamma$ is read position by position (Supplementary Note~4).

Since $\Gamma$ is read on the plateau, each trunk record anchored at the start of its plateau ($h_p$, $t_p$) and divided by its $\Gamma$ falls on one Lucas--Washburn line, $(h^{2}-h_p^{2})/\Gamma=t-t_p$ (Extended Data Fig.~9d). From contact, $h^{2}-h_0^{2}=\Gamma t$ is a line of slope 1 on logarithmic axes. Lines of slope 1 fitted from $100$~s to the node return $\Gamma=0.50$, $0.98$, $1.33$ and $2.51$~mm$^{2}$\,s$^{-1}$ for Si10, Silica10, Si40 and Silica40, within $11\,\%$ of the trunk plateau for the first three and $21\,\%$ above it for Silica40, whose contact regime contributes most to the filling accumulated before the window.
In the first $20$--$30$~s Si10 and Si40 lie below $\Gamma t$, while the front is still close to $h_0$ or, in Si40, has not yet set in. Silica10 and Silica40 lie above it, because the contact regime near the reservoir fills faster than the plateau rate.

\subsection*{Gravity is negligible at the specimen heights studied}

Imbibition is treated throughout as a purely capillary process, with no gravitational term. This assumption is justified below. The relevant scale is the capillary length of water,

\begin{equation}
\lambda_c=\sqrt{\frac{\sigma}{\rho g}}=2.71~\mathrm{mm},
\label{si:eq:caplength}
\end{equation}

with $\sigma=0.0720$~N\,m$^{-1}$, $\rho=998$~kg\,m$^{-3}$ and $g=9.81$~m\,s$^{-2}$. A pore of radius $r$ has Bond (Eötvös) number $\mathrm{Bo}=\rho g r^{2}/\sigma=(r/\lambda_c)^{2}$, which measures gravitational against surface-tension forces, and holds, statically, a water column of Jurin height $h_J=2\sigma\cos\theta/(\rho g r)$. Both are listed below for complete wetting, $\cos\theta=1$, which is the optimistic choice for $h_J$. At the centimetre heights reached here $\cos\theta$ would have to fall below
$4\times10^{-3}$ (within $0.2^{\circ}$ of non-wetting) before gravity became comparable to the capillary driving pressure.

\begin{center}
\small
\begin{tabular}{llccc}
\toprule
Pore population & material & $r$ (nm) & $\mathrm{Bo}$ & $h_J$ \\
\midrule
H2 transport cavity          & Si10          & 3800    & $2.0\times10^{-6}$  & 3.9~m \\
H2 transport cavity          & Si40          & 400     & $2.2\times10^{-8}$  & 37~m \\
H2 cavity (nanotomography)   & Silica10  & 313     & $1.3\times10^{-8}$  & 47~m \\
H3 inter-ligament spacing    & Si10, Si40    & 15--50  & $3\times10^{-11}$--$3\times10^{-10}$ & 0.3--1.0~km \\
H4 mesopore (anodic etching) & Si40-AE       & 8.2     & $9\times10^{-12}$   & 1.8~km \\
\midrule
\multicolumn{5}{l}{\emph{effective transport radius $r_{\mathrm{eff}}$ that reproduces the measured imbibition rate}} \\
                             & Si10          & 21      & $5.9\times10^{-11}$ & 707~m \\
                             & Silica10  & 35      & $1.7\times10^{-10}$ & 418~m \\
                             & Si40          & 60      & $4.9\times10^{-10}$ & 245~m \\
                             & Silica40  & 83      & $9.4\times10^{-10}$ & 177~m \\
\bottomrule
\end{tabular}
\end{center}

Three consequences follow. First, the gravitational correction to the capillary driving pressure is $h/h_J$. At the tallest front position reached here, $h\simeq50$~mm, it is at most $1.3\,\%$ even in the widest H2 cavity, and below
$0.05\,\%$ in the pore population that sets $\Gamma$, smaller than the
root-mean-square residuals of the fits. Gravity is not neglected for convenience. It is unresolvable in these data. Second, the static rise limit of the \emph{body} is set by its finest continuously connected network. Because the
H3 framework is bicontinuous throughout the monolith, water remains held in it to
$0.3$--$1.0$~km even above the roughly $4$~m at which the micrometre H2 cavities
of Si10 would drain. Third, the plateau that some records approach is evaporative, not gravitational: Eq.~\eqref{si:eq:trunkclosed} gives
$h_\infty=(\Gamma\varphi A_t/j_eP_t)^{1/2}$, which depends explicitly on the evaporative flux, whereas a gravitationally limited plateau would sit at $h_J$
and not depend on $j_e$ at all. The plateaus of the three records that show evaporative curvature, $31$--$36$~mm, lie three to four orders of magnitude below the corresponding Jurin heights.

\section{Supplementary Note 4: Hydraulic network, conduit classes and capillary inversion}

Both experiments of Fig.~4 are described by a single model. They were carried out on different objects, and the distinction matters throughout this note. The tracked cold fronts of Fig.~4a were recorded on trees carrying \emph{two}
branches (three in the Si10 tree) on a short trunk, whereas the gravimetric series of Fig.~4b was
recorded on a single \emph{four}-branch tree with a longer trunk, printed from the same build and the same material. Only the four-branch tree can be fed
through roots as well as through its trunk, which is why the wiring experiment
uses it. The model is a network of
porous conduits carrying Darcy flow, driven by the capillary pressure at each
moving front, closed by Kirchhoff's rule at the junctions, with evaporation
entering as a distributed current sink and an immersion term setting the initial
front position. The model is used in two directions. Forward, it is fitted to whole records with one imbibition rate per conduit class. Inverse, a record is read position by position, which returns at each position the coefficient a uniform conduit would need and tests whether a conduit is uniform in the first place.

\subsection{The model}

For a single porous conduit of cross-section $A$, porosity $\varphi$ and filled
length $\ell$, with capillary pressure $\Delta p_c$ at the front, Darcy flow gives

\begin{equation}
\ell^{2}=\Gamma t,
\qquad
\Gamma=\frac{2k\,\Delta p_c}{\eta\,\varphi},
\label{si:eq:gammadef}
\end{equation}

which is the definition of the imbibition rate used throughout. Taking
$\Delta p_c$ as the unit of pressure, the capillary conductivity of the medium is
$M=\varphi\Gamma/2=k\,\Delta p_c/\eta$, and a filled conduit of cross-section $A$ and length $L$ has the conductance $MA/L$, so that $\Gamma$, a directly measured quantity, replaces the pair $(k,\Delta p_c)$ and no closure is required. The one exception is the groove conductance of the Fig.~4b analysis below, where the permeability follows from $k=\beta_k r_p^{2}$ and $\Delta p_c=2\sigma/r_p$ with $\beta_k=0.0727$ from the rod measurements.

The tree is then a network with three rules.

\begin{enumerate}
\item \textbf{Nodes and potentials.} The reservoir is held at $p=0$ and every
moving front at $p=-\Delta p_c$. A conduit that is completely filled is a
conductance
\begin{equation}
G=\frac{\varphi\Gamma A}{2L},
\end{equation}
and a partially filled one, whose front has advanced a distance $\ell$, is a
terminated branch of conductance
\begin{equation}
c=\frac{\varphi\Gamma A}{2\ell}.
\label{si:eq:sink}
\end{equation}
Each conduit carries its
own $\Gamma$, so trunk and branches need not be hydraulically identical.
\item \textbf{Junctions.} At every node the flows balance, $\sum Q=0$. The junction has no transition resistance of its own.
\item \textbf{Evaporation.} Evaporation is a current sink distributed along each wetted conduit. Water that evaporates at a distance $s$ from the inlet has crossed only that stretch, so the sink loads the conduit with half the pressure drop it would cause at the front. For a single conduit of wetted length $\ell$
\begin{equation}
\varphi A\,\frac{\mathrm{d}\ell}{\mathrm{d}t}
= \frac{\varphi\Gamma A}{2\ell}-\frac{j_e P\,\ell}{2} ,
\label{si:eq:frontode}
\end{equation}
with $P$ the wetted perimeter and $j_e$ the evaporative flux. This produces a finite supply length
\begin{equation}
\ell_{\max}=\left[\frac{\varphi\Gamma A}{j_e P}\right]^{1/2},
\end{equation}
the plateau a record approaches, and integrates to the closed form of Eq.~\eqref{si:eq:trunkclosed}. The trunk-stage analysis of Supplementary Note~3 is thus the one-conduit limit. The same sink enters the front records of Fig.~4a, the gravimetric wirings of Fig.~4b and the closed form alike.
\end{enumerate}

A single additional ingredient is required by the data. The front records do
not start at zero: the first readable positions are $1.4$, $3.0$, $0.6$ and
$1.0$~mm for Si10, Silica10, Si40 and Silica40, reached $2.5$, $0.5$, $7.5$ and
$0.5$~s after contact, which is the immersed section plus the liquid that infiltrates
laterally through the outer menisci within the first instants. Starting the front
at $h(0)=h_0$ rather than at zero turns the single-conduit law into
$h^{2}=h_0^{2}+\Gamma t$ and removes the apparent sub-Washburn exponent at short
times. The fitted $h_0$ exceeds the first tracked position by up to a factor of
three to four (Supplementary Tables~\ref{si:tab:trunkfit} and~\ref{si:tab:network}), because it
absorbs not only the immersed section but everything that fills faster than the
first usable frame: lateral infiltration through the outer menisci and the
radial filling of the immersed strut. It is an effective offset, not a measured
height, and the $\Gamma$ used throughout does not depend on it, because the
position-resolved reading uses only the derivative of the record (Supplementary Note~3). For Si40 the fitted $h_0$ is zero.

The printed trunk cross-section is $A_t=3.185$~mm$^{2}$. In the analysis of the trees
of Fig.~4a the branches enter with the combined cross-section $A_2=2.06\,A_t$, and in the
four-branch tree used for the gravimetric series each thin conduit has
$A_b=1.640$~mm$^{2}$. Differences between the specimens in immersion depth and in dimensions are included by taking the path length of each tree from
the same infrared images, along the centreline from the water surface to the
branch tip: $29.1$, $35.0$, $40.4$ and $34.2$~mm.

\subsection{Capillary inversion: reading a record position by position}

Capillary inversion also turns an imbibition record into a structural probe. Gas sorption and mercury intrusion return pore-size distributions averaged over the whole specimen without spatial resolution, the latter destructively, and electron microscopy and tomography resolve structure only in sectioned or small volumes. The advancing front instead samples the full cross-section of an intact part along the entire path the liquid travels, and weights each pore by its contribution to transport. The inverse problem of capillary filling was formulated for single channels of varying cross-section\cite{Elizalde2014,Hayek2024} and used to screen the axial pore-diameter profile of nanoporous alumina membranes non-destructively from their imbibition kinetics\cite{Cencha2019}. Here it is applied to printed hierarchical monoliths over several centimetres. The reading resolves structure along the flow path but averages over the cross-section, and it returns the wetted column as a harmonic mean, so a local value requires the second derivative of the record.

The network fits assume that each conduit class carries one $\Gamma$. Whether a conduit is uniform can be tested by reversing the procedure: instead of predicting a record from $\Gamma$, the record is used to read $\Gamma$ at the position the front has just reached. While the front is in the first conduit fed by the reservoir, Eq.~\eqref{si:eq:frontode} solved for $\Gamma$ gives
\begin{equation}
\Gamma(x)=\frac{\mathrm{d}(\ell^{2})}{\mathrm{d}t}+\frac{j_eP}{\varphi A}\,\ell^{2},\qquad x=\ell ,
\label{si:eq:inversion}
\end{equation}
the coefficient a uniform conduit needs to reproduce the front velocity measured at $x$. It is Eq.~\eqref{si:eq:trunkclosed} in differential form. Only the first derivative of the record enters, so an offset such as $h_0$ drops out. Once the first conduit is full it is a series resistance of known conductance, and the velocity of the fronts in the second conduit reads their capillary suction, expressed again as $\Gamma$ through $k=\beta_k r_p^{2}$. Where a conduit's grooves are fed by the bath, their conductance is subtracted first.

\paragraph{What the reading returns.} Behind a front at $x$ in a conduit of cross-section $A$, the volume flow at $s$ carries the advance of the front and the evaporation between $s$ and $x$, $Q(s)=\varphi A\,\mathrm{d}x/\mathrm{d}t+j_eP(x-s)$, and Darcy's law sums the pressure drop over the wetted column,
\begin{equation}
\Delta p_c(x)=\frac{\eta}{A}\int_0^{x}\frac{Q(s)}{k(s)}\,\mathrm{d}s .
\label{si:eq:inversiondarcy}
\end{equation}
For uniform $k$ this is Eq.~\eqref{si:eq:frontode} multiplied by $x$, and Eq.~\eqref{si:eq:inversion} follows with $\Gamma=2k\Delta p_c/\eta\varphi$. For a conduit that is not uniform, the same expression returns, without evaporation,
\begin{equation}
\Gamma(x)=\frac{2\Delta p_c(x)}{\eta\varphi}\left[\frac{1}{x}\int_0^{x}\frac{\mathrm{d}s}{k(s)}\right]^{-1},
\label{si:eq:inversionmean}
\end{equation}
the capillary drive at the front, which it reads locally, and the permeability of the wetted column, which it reads as a harmonic mean. A plateau in $\Gamma(x)$ is therefore consistent with a uniform conduit, and a step can indicate a change of the drive or of the cross-section. A change of permeability appears smoothed over the column behind the front. On a synthetic record whose permeability halves at $10$~mm, $\Gamma$ falling from $2.0$ to $1.0$~mm$^{2}$\,s$^{-1}$, processed exactly like the measured records, the reading returns $1.71$, $1.50$ and $1.25$~mm$^{2}$\,s$^{-1}$ at $12$, $15$ and $25$~mm, the harmonic means of the column. The local value would follow from $1/\Gamma_{\mathrm{loc}}=\mathrm{d}(x/\Gamma)/\mathrm{d}x$, a second derivative of the record, which the measured records do not support with useful precision.

\paragraph{Numerical reading of the thermographic records.} The front records of Fig.~4a are staircases: steps of $0.13$--$0.16$~mm, one frame per second, occasional flicker. The derivative is therefore taken on first-passage times $t_{\mathrm{fp}}(h_k)$, the first instant at which the running maximum of $h(t)$ reaches the tracked level $h_k$. On a grid of positions spaced $0.25$~mm, a straight line is fitted to $t_{\mathrm{fp}}$ against $h_k^{2}$ within $\pm w$. Its slope is $1/[\mathrm{d}(h^{2})/\mathrm{d}t]$. Four half-widths, $w=1.0$, $1.5$, $2.0$ and $2.5$~mm, form an ensemble, each window requiring at least eight levels and $4$~s. The quoted value is the median over the windows. Its uncertainty combines their spread with the regression error and, on the plateau, the bracket on $j_e$. The plateau is the longest contiguous stretch within $\pm20\,\%$ of its own median. The node is the steepest descent of $\ln[\mathrm{d}(h^{2})/\mathrm{d}t]$ on a 6-mm baseline within $\pm6$~mm of the fitted node, refined on a 2-mm baseline.

\paragraph{Numerical reading of the gravimetric records.} The records of Fig.~4b, weighed in absolute mass with the external menisci removed, give the pore water $m_d(t)$, which with full saturation behind the front and the immersed section subtracted is the front position: $\ell_1=m_d/(\rho\varphi A_1)$ until the first conduit is full, then $\ell_2=(m_d-\rho\varphi A_1L_1)/(\rho\varphi A_2)$. The front velocity at each position follows from a local quadratic fit of $\ell(t)$ in windows of $\pm2.5$, $4$ and $6\,\%$ of the conduit length. With $k=\beta_k r_p^{2}$ the capillary drive is $\Delta p_c=C_0/\sqrt{k}$, $C_0=2\sigma\sqrt{\beta_k}$, and Darcy's law becomes a quadratic in $\sqrt{k}$. In the first conduit, $C_0Ak-\eta B\sqrt{k}+C_0c_g=0$, with $B=\varphi A\ell\,\mathrm{d}\ell/\mathrm{d}t+j_eP\ell^{2}/2$ and $c_g$ the conductance of bath-fed grooves. In the second, behind the filled first conduit, the pressure drops along both conduits add up to $\Delta p_c$, a quadratic in $1/\sqrt{k}$ with two roots. The physical root is the one on which a uniform conduit with the reference coefficient lies, and readings within a factor of two of the singular point, where the two drops are equal, are discarded. Then $\Gamma=4\sigma\sqrt{\beta_k k}/\eta\varphi$. The reading is repeated over the ensemble of windows and, for Fig.~4b, over the start and the sampling of the network fit. The median is quoted and the ensemble gives its range. Porosity and external water shift the whole profile. They are quoted separately, as the uncertainty of its level.

\paragraph{Checks.} Applied to synthetic records of uniform conduits cut into 0.15-mm steps, coarser than the measured ones, or to the model curves, the inversion returns its input to within $1\,\%$ in the median and $5\,\%$ locally.

The inversion is not free of the model. The evaporative flux, and for a second conduit its path length and the conductance of the first, come from the forward analysis: for Fig.~4a the thermographic $j_e$, for Fig.~4b the joint fit. Taking the trunk conductance from the fit instead of its own reading changes the branch reading by $3\,\%$. For Fig.~4b only the trunk-fed record is read: there the conduits fill in series and no groove in the path is fed by the bath.

Because it needs only a balance or an infrared camera, the same reading could serve as a non-destructive quality check of printed porous parts, as imbibition kinetics already do for the pore geometry of nanoporous membranes\cite{Cencha2019}.

\subsection{Fig.~4a: the four thermographically tracked fronts}

In the trees of Fig.~4a the trunk takes the same fraction of the printed path. Each is therefore described as a trunk of height $h_t=fL$ that feeds branches of length $h_b=(1-f)L$, where $L$ is the path length of the tree above the water surface (Section~4.1) and the shape factor $f$ is shared by all four. The front records cannot separate the branch rate from the trunk rate, which
trade off against the evaporative flux, so one $\Gamma$ per specimen is used.
With three parameters per specimen ($\Gamma$, $h_0$ and $j_e$) and the shared $f$, the
network follows the four records with a total root-mean-square deviation of
$0.55$~mm over front excursions of $28$--$34$~mm (Supplementary
Table~\ref{si:tab:network}). The shape factor, left free, returns $f=0.636$,
against $0.646$ from the print file. These records bound the evaporative flux
only from above. The gravimetric runs of Fig.~4b (below) fix it at
$0.14$~mm\,h$^{-1}$ for Silica10, a latent-heat flux of
$0.0097$~W\,cm$^{-2}$, the value shown in Fig.~5d.

Read position by position with Eq.~\eqref{si:eq:inversion}, each trunk shows three regimes. Near the reservoir the apparent rate
reaches about twice the plateau value, because the immersed section, the
exterior meniscus and lateral infiltration feed the front in parallel. Above
this contact regime $\Gamma$ settles on a plateau, whose median is the
imbibition rate used throughout this work (Supplementary
Table~\ref{si:tab:trunkfit}). At the junction the rate drops, and the drop
locates the node without a model, at $17.4$, $21.9$, $25.8$ and $22.5$~mm,
within $1.1$~mm of the fitted $h_t$. The drop, a factor of $0.47$--$0.59$,
matches the printed area step $A_t/A_2=0.49$ (Section~4.1). The branches are not read,
because there the front record no longer separates rate from evaporation.

\subsection{Fig.~4b: three wirings of one specimen}

\paragraph{Balance records.} The three records of Fig.~4b were taken as described in Methods. The external water held by the menisci at the inlets, measured as the drop in the reading when the tree was lifted out of the bath, was $63.7$~mg for the trunk-fed run, $44.4$~mg for one root and $170.5$~mg for four roots. After each run the freely hanging tree holds the same pore water in all three wirings to within $\pm1.3\,\%$.

\paragraph{One parameter set for three wirings.} The network model of this Note describes the three records jointly to within $0.5$--$0.7\,\%$ of the pore volume. It uses the printed cross-sections and full saturation behind the front. Four parameters are shared by all three runs: the rate in the trunk, its ratio to the rate in the thin conduits (roots and branches), a groove factor $g$ (below) and the evaporative flux. Each run adds only its immersed length and a small water loss on lifting. The fit returns $\Gamma_{\mathrm{trunk}}=0.96$~mm$^{2}$\,s$^{-1}$, $\Gamma_{\mathrm{thin}}/\Gamma_{\mathrm{trunk}}=1.08$, $g=2.0$ for the four-root run and $j_e=0.14$~mm\,h$^{-1}$, the value behind the latent-heat flux quoted in the main text. Across the variants
of the fit (porosity, start time, external water, sampling) these stay within
$0.90$--$1.04$~mm$^{2}$\,s$^{-1}$, $1.05$--$1.11$, $1.8$--$2.2$ and
$0.13$--$0.16$~mm\,h$^{-1}$. The gravimetric $\Gamma$ lies $9\,\%$ above the thermographic trunk plateau of Fig.~4a, $0.88\pm0.11$~mm$^{2}$\,s$^{-1}$ (Supplementary Table~\ref{si:tab:trunkfit}), within its uncertainty, although tree, experiment and observable differ. The thermographic value is used throughout this work, and
the gravimetric value checks its level. Read position by position (Eq.~\eqref{si:eq:inversion}), the trunk-fed record gives
medians of $0.98$~mm$^{2}$\,s$^{-1}$ along the trunk and
$1.07$~mm$^{2}$\,s$^{-1}$ along the branches, consistent with the fit. The reading itself spans $0.95$--$0.99$ and $1.03$--$1.08$~mm$^{2}$\,s$^{-1}$. Porosity and external water shift the level by $\pm7\,\%$ and $\pm6\,\%$ for the trunk, and by $\pm8\,\%$ and $\pm11\,\%$ for the branches.

\paragraph{Further specimens.} Besides the trees of Fig.~4a and the wiring tree of Fig.~4b, further specimens of every material were cut from at least two printed subtrees. They were weighed and filmed simultaneously while taking up water from a reservoir, with ambient temperature, humidity and pressure logged (more than 40 imbibition and drying runs, data deposit). Specimens without an open surface groove, that is single strands, taped strands and strands fed through the body of a tree, give rates within about $15\,\%$ of the tree values of Fig.~4a. Open grooves fed directly from the bath raise the apparent rate by a factor of $2.1$--$2.2$ on three materials. This is the groove factor $g$ of the wiring fit.

\paragraph{Printed grooves speed up the root-fed runs.} Each strut is printed as two adjoining strands. Where they touch, they leave a groove along the strut. Its corner meniscus pulls
with about $2\times10^{2}$~Pa, against some $4\times10^{6}$~Pa inside the
porous body, so it cannot run a front of its own. It only adds a conductance in
parallel with the strut, and only where the bath feeds it. In the trunk-fed run
all thin conduits stand in air and their grooves stay dry. In the root-fed runs
the same conduits dip into the bath. A bath-fed groove of conductance $c_g$ multiplies the
conductance of its conduit by $g=1+c_g/(kA)$, so the front advances as
$\ell^{2}=g\,\Gamma t$ while the pore space, and with it $\Gamma$, is unchanged.
The fit returns $g=2.0$, close to the $2.1$--$2.2$ measured on the further specimens (see above).
Without the grooves the deviation more than doubles. The grooves therefore
explain the high apparent rate of the four-root run in the model-free analysis,
$2.15$~mm$^{2}$\,s$^{-1}$ (Supplementary Table~\ref{si:tab:alphafit}), against
$g\,\Gamma_{\mathrm{thin}}=2.06$~mm$^{2}$\,s$^{-1}$ from the fit. With the
grooves resolved, trunk and thin conduits imbibe at the same rate to within
about $8\,\%$.

\paragraph{Filling times.} The three wirings differ most in how long they take
to complete. Measured times (s) to $50$, $90$ and $99\,\%$ of the pore water
held in contact, $226$~mg, with the model in brackets, are

\begin{center}
\small
\begin{tabular}{lccc}
\toprule
Wiring & $t_{50}$ & $t_{90}$ & $t_{99}$ \\
\midrule
trunk $\rightarrow$ branches & 2188 (2252) & 9158 (9164) & -- (12\,734) \\
4 roots $\rightarrow$ trunk  &  156 (147)  & 1625 (1575) & 2556 (2358) \\
1 root $\rightarrow$ trunk   & 2006 (1960) & 5505 (5500) & 7479 (7378) \\
\bottomrule
\end{tabular}
\end{center}
A dash marks a fraction not reached within the
$11\,500$-s record. Opening the four roots fills $90\,\%$ of the pore volume
$5.6$ times sooner than feeding the trunk ($5.8$ in the model). The advantage is
largest while the trunk is still filling and shrinks towards complete filling,
because in the end every wiring wets the same body. The gain at $t_{50}$ is inflated by the immersed root sections, which fill within seconds, so $t_{90}$ is quoted in the main text. In the optical record (data deposit) the dry silica is white and turns grey on wetting, and the four branch tips turn last, which shows where the last per cent is taken up.

\section{Supplementary Note 5: Wettability and hydraulic tortuosity}
Spontaneous imbibition is itself the first statement about wettability. Water enters a pore only if
the contact angle is below $90^{\circ}$, so that the meniscus is concave and the liquid behind it is
under a negative Laplace pressure, $\Delta p_c=2\sigma\cos\theta/r$\cite{Butt2023}. Every front of Fig.~4 is
therefore direct evidence of hydrophilic pore walls. The
silicon was dealloyed in aqueous HCl and never exposed to HF, so its ligaments carry a native oxide
rather than the poorly wetting hydride termination that HF leaves behind, and oxidation lowers the
water contact angle of porous silicon markedly\cite{Spencer2023}. The silica is wetted through its
surface silanol groups. Thermal oxidation at $850\,^{\circ}$C leaves them sparse, and they are
restored on contact with water\cite{BrinkerScherer1990}. In both cases water meets an oxide surface,
as in the nanoporous glasses that serve as reference\cite{Gruener2009,Huber2015}. The imbibition
rates quantify how hydrophilic the walls are.

Lucas--Washburn theory determines only the combination
\begin{equation}
\Lambda\equiv\frac{2\eta\Gamma}{\sigma}=\frac{r_{\mathrm{eff}}\cos\theta}{\tau^{2}},
\label{si:eq:lambda}
\end{equation}
with $r_{\mathrm{eff}}$ the effective transport radius, $\theta$ the in-pore contact angle and
$\tau$ the hydraulic tortuosity. The geometric hydraulic radius $r_g=2\varphi/a_v$, obtained from
the measured porosity and BET area, supplies a second relation. With
the assumption $r_{\mathrm{eff}}\approx r_g$, made in this Note only, one measured imbibition rate constrains wettability and tortuosity
together. For Si10, Silica10, Si40 and Silica40, $\Lambda=14$, $24$, $42$ and $58$~nm, against $r_g=141$, $120$, $212$ and $204$~nm.

\paragraph{Upper bounds on the contact angle.}
Because $\tau\geq1$, $\theta\leq\arccos(\Lambda/r_g)$, which gives $84^{\circ}$, $78^{\circ}$, $79^{\circ}$ and $74^{\circ}$. These bounds rest only on measured quantities and on $r_{\mathrm{eff}}\approx r_g$.

\paragraph{Flow-derived tortuosity.}
Assuming instead the strong wetting of a hydroxylated oxide surface, which both material classes
present to water,
$\tau=\sqrt{r_g\cos\theta/\Lambda}$. At $\theta=10^{\circ}$ this gives $\tau=3.1$, $2.2$, $2.2$ and $1.9$. Because $\tau\propto\sqrt{\cos\theta}$, the values change by less than $7\,\%$ between
$\theta=0^{\circ}$ and $30^{\circ}$. For Silica40 the value equals the $\tau=1.9$ ($\tau^{2}=3.6$) commonly adopted for Vycor\cite{Gruener2009}. Silica10 lies slightly above it, and the two silicon architectures well above. For the latter the assumption of strong wetting is the less secure one, and part of the excess more likely reflects a larger contact angle on the native oxide than a longer flow path (below). These values do not contradict the $\tau=1.2$ of the design map. The measurement fixes only $\Lambda$: the map assumes $\tau=1.2$ and reads $r_{\mathrm{eff}}=21$--$83$~nm from it, whereas this Note assumes $r_{\mathrm{eff}}\approx r_g$ and reads $\tau$.

\paragraph{Geometric tortuosity.}
Dijkstra shortest-path analysis between $1000$ randomly selected void pairs on segmented electron
micrographs gives $\tau=1.25\pm0.64$ for Si10 and $1.40\pm0.55$ for Si40 (Supplementary
Tables~\ref{si:tab:alsi10mg} and~\ref{si:tab:alsi40}). These are lower bounds, because shortest-path
analysis weights only geometric connectivity, whereas hydraulic tortuosity is also weighted by the
distribution of flow. They agree with the conservative $\tau=1.2$ used in the permeability
analysis.

\paragraph{Wettability from two specimens of one architecture.}
The Si10 tree of Fig.~4a imbibes at $\Gamma=0.52\pm0.07$~mm$^{2}$\,s$^{-1}$. A $7.44$-mm Si10 rod of the same material, recorded in the dilatometer, imbibes at $1.3$--$1.6$~mm$^{2}$\,s$^{-1}$ (Supplementary Note~7). If the difference is attributed to wettability alone, with $r_{\mathrm{eff}}$ and $\tau$ fixed by the pore architecture, Eq.~\eqref{si:eq:lambda} reduces to $\cos\theta_{\mathrm{rod}}/\cos\theta_{\mathrm{tree}}=\Gamma_{\mathrm{rod}}/\Gamma_{\mathrm{tree}}=2.8$ ($2.5$--$3.1$). For near-complete wetting of the rod, this would place the tree at $\theta\approx69^{\circ}$ ($66$--$71^{\circ}$), within the bound of $84^{\circ}$ above, and the flow-derived tortuosity of Si10 would become $1.9$, the value of Silica40 and Vycor. The degree of oxidation and hydroxylation of the native oxide shifts the water contact angle of porous silicon by tens of degrees\cite{Spencer2023}. The rate is most sensitive at intermediate angles, $\mathrm{d}\ln\Gamma/\mathrm{d}\theta=-\tan\theta$: about $5\,\%$ per degree at $70^{\circ}$ against $0.3\,\%$ at $10^{\circ}$. Sessile-drop angles are ill defined on rough, porous surfaces. The imbibition rate constrains the angle where it acts, inside the pores.

\section{Supplementary Note 6: Steady-state cooling and the wet-bulb limit}

Once the hydraulic front has reached the outer surfaces and capillary uptake
balances evaporation, the surface temperature is set not by the imbibition
dynamics but by the coupled heat and mass transfer between the wetted surface and
ambient air. In steady state the latent heat withdrawn by evaporation is supplied
by sensible heat transfer from the air,
$h_c\,(T_\mathrm{amb}-T_s)=\dot{m}''h_{fg}$, while the evaporative flux follows from
convective mass transfer across the same boundary layer,
$\dot{m}''=h_m\rho\,[Y_\mathrm{sat}(T_s)-Y_\mathrm{amb}]$, with $h_m$ the
mass-transfer coefficient, $\rho$ the density of humid air and $Y$ the humidity
ratio.

The two transfer coefficients are not independent. Heat and mass cross the same
boundary layer and are linked by the Chilton--Colburn
analogy\cite{Chilton1934},

\begin{equation}
\frac{h_c}{h_m\,\rho\,c_p}=Le^{2/3},
\label{si:eq:chilton-colburn}
\end{equation}

with $Le=a/D$ the Lewis number formed from the thermal diffusivity of air and the
diffusion coefficient of water vapour in air. Eliminating $h_c$ and $h_m$,

\begin{equation}
T_\mathrm{amb}-T_s=\frac{h_{fg}}{c_p\,Le^{2/3}}\,
\bigl[Y_\mathrm{sat}(T_s)-Y_\mathrm{amb}\bigr].
\label{si:eq:steady-depression}
\end{equation}

Where convection dominates the heat supply, the attainable temperature reduction is therefore independent of $h_c$, of
$h_m$, of the air velocity and of the wetted area: it is a thermodynamic
property of the surrounding air rather than a transport property of the
architecture, provided the network replenishes the evaporated liquid fast enough
to keep the exterior saturated. For air--water vapour $Le=0.86$ at
$25\,^\circ$C ($Pr=0.71$, $Sc=0.60$)\cite{BaehrStephan2019}, and the exponent is
only weakly regime-dependent ($2/3$ forced, $\approx3/4$ laminar natural
convection), so the Lewis factor stays near $0.90$ in either case. Setting
$Le=1$\cite{Lewis1922} is therefore a standard approximation (retaining
$Le=0.86$ would deepen the predicted depression by $0.1$--$0.3$~K), and
Eq.~\eqref{si:eq:steady-depression} reduces to the defining equation of the
thermodynamic wet-bulb temperature,

\begin{equation}
c_p\,(T_\mathrm{amb}-T_\mathrm{wb})
=h_{fg}\,\bigl[Y_\mathrm{sat}(T_\mathrm{wb})-Y_\mathrm{amb}\bigr],
\label{si:eq:wet-bulb}
\end{equation}

so that $T_s\rightarrow T_\mathrm{wb}$.

The wetted trunk of the Si40 tree of Fig.~4a settles about $6$~K below the dry background of the same thermogram (data deposit, see Data availability). With the laboratory at about $23\,^\circ$C, this is the wet-bulb depression of air at $53\,\%$ relative humidity, i.e.\ ordinary laboratory conditions. The wetted trunk of the Silica10 tree settles about $9$~K below the dry background of the same thermogram, which corresponds to $35\,\%$ relative humidity. Because parasitic heat gains can only
raise the surface above $T_\mathrm{wb}$, the inferred humidities are upper bounds.
Three such effects act, all in the same direction: radiative exchange with the
laboratory enclosure, which is at $T_\mathrm{amb}$ and is neglected in
Eq.~\eqref{si:eq:wet-bulb}; sensible heat conducted into the cooled region along the
solid skeleton and along the liquid column from the reservoir, a fin-type leak
that is largest near the trunk and produces an axial temperature gradient along
the wetted column; and, thermographically, emissivity uncertainty, reflected
ambient radiation and branches comparable to the instantaneous field of view, all
of which bias the recorded minimum towards $T_\mathrm{amb}$.

The hierarchy therefore controls how rapidly, and over how large an area, the
wet-bulb limit is reached, but not the limiting temperature itself.

\section{Supplementary Note 7: Capillary actuation}

Wetting a nanoporous silica changes both the Laplace pressure and the surface
stress at the pore walls and so deforms the solid
skeleton\cite{Balzer2017,Sanchez2024}, an effect also used in moisture-driven ceramic actuators\cite{VanOpdenbosch2016}. In Silica10Meso the strain-generating
interface lies in the ordered wall mesopores, while the coarser network
supplies the water. The actuation time therefore measures the arrival of water
at the functional interface.

\paragraph{Speed.} An 11.3-mm Silica10Meso rod reaches an axial strain of
0.26\% after 206~s (Fig.~4d), which gives a wall-filling rate
$\Gamma_{\mathrm{wall}}=L^{2}/t=0.62$~mm$^{2}$\,s$^{-1}$, about $70\,\%$ of the
trunk rate of the parent Silica10 (Supplementary Note~1). The water front, filmed in a second rod (Extended Data Fig.~10d, Methods), reaches the same height after $186$~s and rises at $\Gamma=0.61$~mm$^{2}$\,s$^{-1}$. The mass taken up at the same time lags the visible front by $1.2$--$2$~mm ($\Gamma=0.45$~mm$^{2}$\,s$^{-1}$), because the rod is not yet saturated behind it. The Vycor~7930
reference\cite{Sanchez2024} was measured on an 11.99-mm rod and rescaled to
11.3~mm with $t\propto L^2$. It reaches 0.09\% after $1.34\times10^4$~s.
Silica10Meso thus completes a 2.9 times larger stroke about 65 times sooner, so
its mean strain rate, $1.3\times10^{-3}$ against
$6.7\times10^{-6}$\,\%\,s$^{-1}$, is higher by a factor of 190. This factor combines the larger stroke with the shorter time. Comparing the imbibition rates alone,
$0.62$ against $0.021$~mm$^{2}$\,s$^{-1}$ for Vycor~7930 V5 (Supplementary
Table~\ref{si:tab:designmap}), gives the more conservative factor of $30$. Because
both materials follow $t=L^{2}/\Gamma$, these ratios do not depend on the rod
length.

\paragraph{Mechanism.} Two terms set the strain of a wetted nanoporous
solid\cite{Sanchez2024}. Replacing the solid--vapour by the solid--liquid
interface changes the surface stress by $\Delta f<0$ and expands the skeleton
by $\varepsilon_{\mathrm{B}}=-\Delta f/(M_{\mathrm{PL}}r_s)$, where
$M_{\mathrm{PL}}$ is the pore-load modulus\cite{Gor2015} and $r_s$ the radius of the pores
that carry the surface. The negative Laplace pressure behind the menisci, of
radius $r_c$, contracts the wetted length during imbibition, and this
contraction is released when the front reaches the far end. In Vycor~7930
surface and menisci reside in the same pores. In Silica10Meso the surface lies
in the wall mesopores and the menisci in the conduits.

\paragraph{Three strains, three results.} Three consecutive wetting--drying
cycles of the rod (Extended Data Fig.~10a--c) give three strains, which after the
first cycle repeat to within $1$--$7\,\%$. The stroke is
$\varepsilon_\infty=0.26$--$0.28\,\%$. In three further runs the same rod swells by $0.20$--$0.23\,\%$ when the humidity is stepped from dry to water-saturated vapour. When the front arrives, a release step
of $\varepsilon_{\mathrm{jump}}=0.0048\,\%$ follows, $1.8\,\%$ of the stroke.
On drying the rod contracts by $|\varepsilon_{\mathrm{dry}}|=0.36\,\%$ below
its saturated length, the full Laplace tension $2\sigma/(M_{\mathrm{PL}}r_m)$
of menisci receding through wall mesopores of radius $r_m$. Ratios of these
strains require neither the rod length nor the modulus (table below).

\emph{(i) Same surface stress as Vycor.} With $r_m=r_s$ and complete wetting
(Supplementary Note~5),
$\Delta f=-2\sigma\,\varepsilon_\infty/|\varepsilon_{\mathrm{dry}}|=-103$ to
$-109$~mJ\,m$^{-2}$, against $-116$~mJ\,m$^{-2}$ for
Vycor\cite{Sanchez2024}.

\emph{(ii) Softer and finer walls.} The drying branch gives
$M_{\mathrm{PL}}r_s=2\sigma/|\varepsilon_{\mathrm{dry}}|=40$~N\,m$^{-1}$,
against $129$~N\,m$^{-1}$ for Vycor. The about threefold larger stroke
therefore comes from softer and finer walls, a factor of $3.3$, and not from a
stronger surface effect, which contributes $0.9$. With $r_m=1.6$--$2.5$~nm the
modulus is $M_{\mathrm{PL}}=16$--$25$~GPa, against $39$~GPa for Vycor. The surface-stress change then acts on the pore wall like a pressure $|\Delta f|/r_s=M_{\mathrm{PL}}\varepsilon_\infty=40$--$70$~MPa, that is, several hundred atmospheres (about $500$ at mid-range), the figure quoted in the main text. The rod, $0.060$~cm$^{3}$ in volume, holds $a_vV=30$~m$^{2}$ of mesopore wall. Counted in segments one pore diameter long, this corresponds to $a_vV/(\pi d^{2})=4$--$9\times10^{17}$ pores for $d=2r_m=3.2$--$5.0$~nm, each of which widens by $\varepsilon_\infty d\approx10$~pm.

\emph{(iii) The two scales resolved mechanically.} The release step gives
$r_c/r_m=|\varepsilon_{\mathrm{dry}}|/(2\varepsilon_{\mathrm{jump}})=38$. In
Vycor the step is $36\,\%$ of the stroke and $r_c/r_s\approx1.7$, so the
menisci pull on the same walls whose surface stress changes. In
Silica10Meso they sit 38 times further out, at $r_c=60$--$95$~nm in the
conduits, of the order of the transport radius implied by the wall-filling rate ($17$~nm for $\tau=1$, $61$~nm for $\tau^{2}=3.6$).
The stroke is thus almost pure surface-stress release.

\begin{center}
\small
\begin{tabular}{lcc}
\toprule
 & Vycor 7930\cite{Sanchez2024} & Silica10Meso \\
\midrule
final strain $\varepsilon_\infty$ & $0.090\,\%$ ($50\,\%$ RH) & $0.26$--$0.28\,\%$ \\
Laplace release step & $0.032\,\%$ ($36\,\%$ of $\varepsilon_\infty$) & $0.0048\,\%$ ($1.8\,\%$) \\
$\Delta f$ (mJ\,m$^{-2}$) & $-116$ & $-103$ to $-109$ \\
$M_{\mathrm{PL}}r_s$ (N\,m$^{-1}$) & $129$ & $40$ \\
$M_{\mathrm{PL}}$ (GPa) & $39$ & $16$--$25$ \\
$r_c/r_s$ & $1.7$ & $38$ \\
\bottomrule
\end{tabular}
\end{center}

The raw dilatometry of all three cycles and the
analysis scripts are provided as a dataset.

\paragraph{Si10 in water and in 0.5 M NaCl.} A dealloyed Si10 rod, $7.44$~mm
long, was wetted from a drop of deionized water or of $0.5$~M aqueous NaCl
(Fig.~5e,g; Methods). Normalized by stroke and completion time, the strain
records of both liquids collapse onto one curve. The rates from the $\sqrt{t}$
rise, $1.3$--$1.6$~mm$^{2}$\,s$^{-1}$ for water and
$1.3$--$1.4$~mm$^{2}$\,s$^{-1}$ for the solution, are about three times the rate of the Si10 tree of Fig.~4a (Supplementary Note~5), and agree with the reduction of about
$3\,\%$ expected from $\Gamma\propto\sigma/\eta$ (surface tension $+1\,\%$\cite{Weissenborn1996},
viscosity $+4\,\%$\cite{Kestin1981}). The stroke is $0.064\,\%$ in water and
$0.036\,\%$ in the solution. After drying in air, the water-wetted rod of Fig.~5g returns to its initial length, whereas the salt-wetted rod remains about $0.03\,\%$ below
its initial length.
The difference therefore lies in the strain generated per unit wetted interface,
not in the rate of liquid delivery. The dealloyed ligaments present a
hydroxylated native oxide. At $0.5$~M, the Debye length is only about
$0.43$~nm. Na$^+$ strongly screens and partly neutralizes silanolate
charge\cite{Dishon2009,Kumar2022}, and concentrated electrolyte reorganizes
interfacial water\cite{Schaefer2017,Hunger2022}. Because surface stress in
nanoporous silicon couples directly to interfacial charge\cite{Brinker2022},
these changes provide a potential origin for the smaller stroke despite
unchanged filling kinetics. However, pre-imbibition hydration remains an alternative
contribution: the water and salt runs were recorded six days apart, and in
nanoporous glass hydration can change the Bangham stress release by about a
factor of two\cite{Sanchez2024}. We therefore interpret the result as evidence
that working-fluid composition is associated with the actuation amplitude, without
assigning the reduction to a single microscopic contribution.

\section{Supplementary Note 8: Comparison with capillary wicks}
The flux quoted in the main text, $q_{\mathrm{cap}}=\rho h_{fg}\varphi\Gamma/2L$ (Methods), is a
hydraulic resupply limit: the largest evaporative heat flux that capillary suction can feed
through a supply length $L$ before the evaporating surface dries out. At $L=1$~mm the four architectures give $56$, $88$, $103$ and $119$~W\,cm$^{-2}$
(Si10, Silica10, Si40, Silica40; Supplementary Table~\ref{si:tab:designmap}). The chemistry-matched
reference is the mesoporous silicon film measured in this work ($\varphi=0.550$,
$\Gamma=0.032$~mm$^{2}$\,s$^{-1}$), which gives $2.2$~W\,cm$^{-2}$ at the same $L$. The
architectures exceed it by factors of $26$ to $56$, whatever the supply length, because $q_{\mathrm{cap}}\propto1/L$ for all of them. The hierarchy offers two levers on $q_{\mathrm{cap}}\propto\varphi\Gamma/L$: coarse pores keep $\Gamma$ high, and branching shortens the path from the reservoir to an evaporating surface.

Silicon is an established wick material for micro heat pipes and vapour
chambers\cite{Liu2021}. The closest analogue is the biporous evaporator of
\'Coso et al.\cite{Coso2012}, in which lithographic microchannels carry the liquid and
pin-fin arrays generate the suction: the same separation of transport from suction pursued
here. It sustains about $120$~W\,cm$^{-2}$ before dry-out in the regime dominated by thin-film
evaporation. That is a demonstrated device flux, and it is therefore not directly comparable with
$q_{\mathrm{cap}}$. The difference lies in where the suction comes from. In a lithographic wick
both tiers are bounded by the micrometre gaps that patterning can resolve: $r=1$--$10$~\textmu m
gives $\Delta p_c=2\sigma\cos\theta/r\approx0.014$--$0.14$~MPa. Here pores tens of nanometres wide generate
$\Delta p_c=1.7$--$7.0$~MPa (Supplementary Table~\ref{si:tab:designmap}), ten to several hundred times more, and they do so throughout the volume of the
body rather than in a patterned surface layer.

\enlargethispage{2\baselineskip}
Additive manufacturing has recently been used to optimize wicks directly. Laser powder-bed fusion gives hybrid steel wicks of $0.6$-mm channels with porous walls\cite{Peng2025} and porous AlSi10Mg wicks with effective pore radii of $0.2$--$0.3$~mm\cite{Kodio2026}, and hierarchically structured ceramic wicks have been printed as well\cite{Li2026wicks}. For the metal wicks, the ratio of permeability to effective pore radius, the figure of merit of a heat-pipe wick, is $3$--$5$~\textmu m. It exceeds that of the present materials, $1$--$3$~nm (Supplementary Table~\ref{si:tab:designmap}), by three orders of magnitude. These wicks are built for throughput. At pore radii of $0.2$--$0.3$~mm the capillary pressure of water stays below a kilopascal. In the design map of Fig.~4c they would lie near the fast end of the single-scale line, because the interface-wetting speed of a single pore size does not depend on that size (Supplementary Note~2). Silica10Meso leaves that line. The printed alloy is only the precursor, and dealloying leaves the nanoporous network that supplies megapascal suction, $5$--$500$~m$^{2}$\,cm$^{-3}$ of interface and the strain response, none of which a printed wick provides. Lithographic and printed wicks thus maximize throughput at low suction, whereas the present materials trade permeability for megapascal suction and a large internal interface.

\clearpage

\begin{landscape}
\begin{table}[p]
\refstepcounter{section}
\phantomsection
\addcontentsline{toc}{section}{\protect\numberline{\thesection}Supplementary Tables}
\centering
\caption{\textbf{Every material of the hydraulic design map, with the full parameter set behind Fig.~4c.}
Symbols as in Supplementary Note~2 and Methods, with $r_{\mathrm{eff}}$ the effective transport radius that reproduces the measured $\Gamma$, $r_g=2\varphi/a_v$ the geometric radius implied by the internal surface (for Vycor, the nominal pore radius) and $\ell_\Gamma=\Gamma\eta/(\sigma\cos\theta)$ the imbibition length. Water constants ($\sigma=0.0720$~N\,m$^{-1}$, $\eta=1.0\times10^{-3}$~Pa\,s, $\rho=998$~kg\,m$^{-3}$, $h_{fg}=2.45\times10^{6}$~J\,kg$^{-1}$) and $\cos\theta=1$. At the $23\,^\circ$C of the experiments $\sigma/\eta$ is $8\,\%$ larger, which leaves $\Gamma$, the sorptivities and $a_v\Gamma$ unchanged. $\tau^{2}=3.6$ for the glasses and $1.44$ for the vascularized architectures. The flow-derived tortuosities of Supplementary Note~5 raise every permeability $2.4$- to $6.7$-fold but leave $\SsV$, $\SsS$ and $q_{\mathrm{cap}}$ unchanged. The last column is the single-scale reference $\varphi\sigma\cos\theta/\eta\tau^{2}$, Eq.~\eqref{si:eq:ceilingSI}.
$^{\ast}$Film: $\tau^{2}=5.02$, chosen so that it closes on its own single-scale line.
$^{\dagger}$Geometric bound $2\varphi/r$, not BET.
$^{\P}$Optical front rate (Extended Data Fig.~10d) with $\tau^2=1$, so its reference is the ideal capillary-bundle limit, Eq.~\eqref{si:eq:universalbound}. It is not used for a dry-out flux.}
\label{si:tab:designmap}
\scriptsize\setlength{\tabcolsep}{3.2pt}\renewcommand{\arraystretch}{1.08}
\resizebox{\textheight}{!}{%
\begin{tabular}{llccccccccccccc}
\toprule
 & & \multicolumn{5}{c}{structure} & \multicolumn{6}{c}{hydraulic response} & \multicolumn{2}{c}{limits} \\
\cmidrule(lr){3-7}\cmidrule(lr){8-13}\cmidrule(lr){14-15}
Material & $\Gamma$ from
 & $\varphi$ & $a_v$ & $r_{\mathrm{eff}}$ & $r_g$ & $\tau^{2}$
 & $\Gamma$ & $\ell_\Gamma$ & $k$ & $\Delta p_c$ & $\SsV$ & $\SsS$
 & $a_v\Gamma$ & reference \\
 & &
 (--) & (m$^{2}$cm$^{-3}$) & (nm) & (nm) & (--)
 & (mm$^{2}$s$^{-1}$) & (nm) & (m$^{2}$) & (MPa) & (mm\,s$^{-1/2}$) & ($10^{3}$s$^{-1/2}$)
 & (m\,s$^{-1}$) & (m\,s$^{-1}$) \\
\midrule
\multicolumn{15}{l}{\emph{this work --- 3D-printed hierarchical Si / silica monoliths}} \\
Si10          & measured & 0.887 & 12.6 & 21  & 141 & 1.44 & $0.52\pm0.07$ &  7.2 & $3.28\times10^{-17}$ & 7.0 & $0.637\pm0.047$ & $9.1\pm1.4$ &  6.5 & 44.3 \\
Silica10  & measured & 0.813 & 13.6 & 35  & 120 & 1.44 & $0.88\pm0.11$ & 12.3 & $8.78\times10^{-17}$ & 4.1 & $0.764\pm0.054$ & $12.8\pm1.9$ & 12.0 & 40.6 \\
Silica10Meso$^{\P}$ & optical front & 0.625 & 500 & 16.9 & 2.5 & 1.00 & 0.61 & 8.4 & $2.22\times10^{-17}$ & 8.5 & 0.487 & 389 & 304 & 45.0 \\
Si40          & measured & 0.563 &  5.3 &  60 & 212 & 1.44 & $1.50\pm0.20$ & 20.9 & $1.76\times10^{-16}$ & 2.4 & $0.690\pm0.048$ & $6.5\pm0.6$ &  8.0 & 28.1 \\
Silica40  & measured & 0.470 &  4.6 &  83 & 204 & 1.44 & $2.08\pm0.38$ & 28.8 & $2.82\times10^{-16}$ & 1.7 & $0.677\pm0.066$ & $6.6\pm0.7$ &  9.6 & 23.5 \\
\midrule
\multicolumn{15}{l}{\emph{unimodal references, kinetics measured}} \\
Vycor 7930 V5        & measured & 0.290 & 176.5$^{\dagger}$ & 2.1 & 3.3 & 3.60 & 0.021 & 0.3 & $4.44\times10^{-20}$ & 68.6 & 0.042 & 25.6 & 3.7 & 5.8 \\
Vycor 7930 V10       & measured & 0.300 & 128.6$^{\dagger}$ & 4.0 & 4.7 & 3.60 & 0.040 & 0.6 & $1.68\times10^{-19}$ & 35.9 & 0.060 & 25.7 & 5.2 & 6.0 \\
CoralPor 1000        & measured & 0.284 & 169.0 & 3.4 & 3.4 & 3.60 & 0.034 & 0.5 & $1.13\times10^{-19}$ & 42.6 & 0.052 & 31.1 & 5.7 & 5.7 \\
Mesoporous Si film   & measured & 0.550 & 241.2$^{\dagger}$ & --$^{\ast}$ & 4.6 & 5.02$^{\ast}$ & 0.032 & 0.4 & $2.67\times10^{-19}$ & 32.6 & 0.098 & 42.9 & 7.6 & 7.9 \\
\bottomrule
\end{tabular}}
\end{table}
\end{landscape}

\begin{table}[p]
\ContinuedFloat
\centering
\caption{\emph{(continued)} \textbf{Dry-out-limited supply fluxes and comparison systems.} $q_{\mathrm{cap}}$ (Methods) for a wick $L=1$~mm thick, from the hydraulics above. It scales as $1/L$, so ratios between materials do not depend on $L$. It is a hydraulic resupply limit, not a device flux. Ratios are taken relative to the mesoporous silicon film measured here, which shares element, surface chemistry and working fluid. Wick values are demonstrated device fluxes, not hydraulic limits.}
\small\setlength{\tabcolsep}{5pt}\renewcommand{\arraystretch}{1.15}
\resizebox{\linewidth}{!}{%
\begin{tabular}{lccl}
\toprule
Comparison system & heat flux (W\,cm$^{-2}$) & $\times$ film & basis \\
\midrule
Si10 / Silica10 / Si40 / Silica40 (this work) & 56 / 88 / 103 / 119 & 26 / 41 / 48 / 56 & $q_{\mathrm{cap}}$, $L=1$~mm \\
Mesoporous Si film (single-scale) & 2.2 & 1 & $q_{\mathrm{cap}}$, $L=1$~mm \\
\midrule
Silicon micropillar / biporous silicon wicks          & 98--120             & --- & demonstrated device flux\cite{Coso2012,Liu2021} \\
\bottomrule
\end{tabular}}
\end{table}

\begin{table}[htbp]
\centering
\caption{\textbf{Evolution of the hierarchical pore architecture in the near-eutectic AlSi10Mg system.} Successive stages from the as-printed alloy (H1) through dealloying (H2+H3) to oxidation. The upper block lists the silicon, the lower block the silica architectures. ``Within H3'' denotes the porosity inside the H3 ligament network. Dashes, not measured or not applicable.}
\label{si:tab:alsi10mg}
\footnotesize
\setlength{\tabcolsep}{3pt}
\renewcommand{\arraystretch}{1.25}
\begin{tabular}{|L{3.1cm}|C{2.1cm}|C{2.1cm}|C{2.1cm}|C{2.1cm}|C{2.1cm}|}
\hline
\textbf{Parameter} & \textbf{PBF-LB/M (H1)} & \textbf{Dealloyed} & \textbf{H2} & \textbf{H3} & \textbf{within H3} \\
\hline\hline
Porosity $\varphi$ [\%]  & -- & 88.7 $\pm$ 1.4$^{\mathrm{a}}$ & 48.3 $\pm$ 2.0$^{\mathrm{c}}$ & 39.4 $\pm$ 3.4$^{\mathrm{d}}$ & 76.2 $\pm$ 9.7$^{\mathrm{d}}$ \\ \hline
$S_m$ [m$^{2}$/g]     & -- & 48$^{\mathrm{b}}$ & 4.8$^{\mathrm{d}}$ & 45.6$^{\mathrm{d}}$ & -- \\ \hline
$a_v$ [m$^{2}$/cm$^{3}$] & -- & 12.6$^{\mathrm{b}}$ & -- & -- & -- \\ \hline
Cavity size (SEM)     & -- & -- & 1.6--7.6~\textmu m & -- & -- \\ \hline
Cavity size (tomo.)   & -- & -- & 419 $\pm$ 95~nm & -- & -- \\ \hline
Ligament size         & -- & -- & -- & 50--200~nm & -- \\ \hline
Tortuosity $\tau$     & -- & 1.25 $\pm$ 0.64$^{\mathrm{d}}$ & -- & -- & -- \\ \hline
Length scale          & $<$mm to m & $<$\textmu m & -- & -- & -- \\
\hline\hline
\end{tabular}
\par\nointerlineskip
\begin{tabular}{|L{3.1cm}|C{11.3cm}|}
\textbf{Parameter} & \textbf{Silica10} \\
\hline\hline
Porosity $\varphi$ [\%]      & 81.3 $\pm$ 2.3$^{\mathrm{a}}$ \\ \hline
$S_m$ [m$^{2}$/g]         & 33.0$^{\mathrm{b}}$ \\ \hline
Cavity size (tomo.)       & 626 $\pm$ 153~nm \\ \hline

Silica content [\%]       & 100 \\ \hline
\end{tabular}
\vspace{2mm}
\begin{flushleft}\footnotesize
\textbf{Methods:} $^{\mathrm{a}}$ gravimetry; $^{\mathrm{b}}$ \ce{N2} sorption; $^{\mathrm{c}}$ X-ray nanotomography; $^{\mathrm{d}}$ calculated. Tortuosity: mean and standard deviation of the shortest-path distribution (Supplementary Note~5); effective transport radii in Supplementary Table~\ref{si:tab:designmap}.
\end{flushleft}
\end{table}

\begin{table}[htbp]
\centering
\caption{\textbf{Evolution of the hierarchical pore architecture in the hypereutectic AlSi40 system.} As Supplementary Table~\ref{si:tab:alsi10mg}. The upper block adds the two routes tested for H4, anodic etching (AE) and metal-assisted chemical etching (MACE).}
\label{si:tab:alsi40}
\footnotesize
\setlength{\tabcolsep}{3pt}
\renewcommand{\arraystretch}{1.25}
\begin{tabular}{|L{3.0cm}|C{1.72cm}|C{1.72cm}|C{1.72cm}|C{1.72cm}|C{1.72cm}|C{1.72cm}|}
\hline
\textbf{Parameter} & \textbf{PBF-LB/M (H1)} & \textbf{Dealloyed} & \textbf{H2} & \textbf{H3} & \textbf{AE (H4)} & \textbf{MACE} \\
\hline\hline
Porosity $\varphi$ [\%]  & -- & 56.3 $\pm$ 0.9$^{\mathrm{a}}$ & -- & -- & -- & -- \\ \hline
$S_m$ [m$^{2}$/g]     & -- & 5.2$^{\mathrm{b}}$ & -- & -- & 7.5$^{\mathrm{b}}$ & 4.7$^{\mathrm{b}}$ \\ \hline
$a_v$ [m$^{2}$/cm$^{3}$] & -- & 5.3$^{\mathrm{b}}$ & -- & -- & -- & -- \\ \hline
Cavity size           & -- & -- & 0.8 $\pm$ 0.23~\textmu m & -- & -- & -- \\ \hline
Ligament size         & -- & -- & -- & 50--200~nm & -- & -- \\ \hline
Mesopore size         & -- & -- & -- & -- & 16.4 $\pm$ 5.9~nm & -- \\ \hline
Tortuosity $\tau$     & -- & 1.40 $\pm$ 0.55$^{\mathrm{d}}$ & -- & -- & -- & -- \\ \hline
Length scale          & $<$mm to m & $<$\textmu m & -- & -- & -- & -- \\
\hline\hline
\end{tabular}
\par\nointerlineskip
\begin{tabular}{|L{3.0cm}|C{11.4cm}|}
\textbf{Parameter} & \textbf{Silica40} \\
\hline\hline
Porosity $\varphi$ [\%]      & 47 $\pm$ 1.5$^{\mathrm{a}}$ \\ \hline
$S_m$ [m$^{2}$/g]         & 3.9$^{\mathrm{b}}$ \\ \hline

Degree of oxidation [\%]  & 72.2 $\pm$ 0.5 \\ \hline
Oxidation time [h]        & 144 \\ \hline
\end{tabular}
\vspace{2mm}
\begin{flushleft}\footnotesize
\textbf{Methods:} $^{\mathrm{a}}$ gravimetry; $^{\mathrm{b}}$ \ce{N2} sorption; $^{\mathrm{c}}$ X-ray nanotomography; $^{\mathrm{d}}$ calculated. Tortuosity: mean and standard deviation of the shortest-path distribution (Supplementary Note~5); effective transport radii in Supplementary Table~\ref{si:tab:designmap}.\\[2pt]
\textbf{Note:} Metal-assisted chemical etching (MACE) etches the silicon ligaments from the outside without adding internal interface (Supplementary Note~1). Anodic etching was adopted for H4.
\end{flushleft}
\end{table}

\begin{table}[htbp]
\centering
\caption{\textbf{Laser powder-bed fusion parameters.} TruPrint 1000 for the trees and all parameter studies, EOS M290 for plates, grids and lattices. Both sets give comparable volumetric energy densities.}
\label{si:tab:pbf}
\small
\begin{tabular}{lccc}
\toprule
Parameter & Unit & TruPrint 1000 & EOS M290 \\
\midrule
Focal diameter $d_{\mathrm{foc}}$   & \textmu m & 55 & 105 \\
Laser power $P_{\mathrm{L}}$        & W & max.\ 200 & max.\ 400 \\
Volumetric energy density (VED)     & J\,mm$^{-3}$ & 36.5 & 35 \\
\bottomrule
\end{tabular}
\end{table}

\begin{table}[htbp]
\centering
\caption{\textbf{Imbibition rates from the trunk stage.} $\Gamma$ is the median of the position-resolved trunk reading over its plateau (Supplementary Note~4). Its uncertainty combines the spread of the reading, the image scale, the front criterion and the centreline geometry (Supplementary Note~3). The last column gives the closed-form trunk solution, Eq.~\eqref{si:eq:trunkclosed}, for comparison only.}
\label{si:tab:trunkfit}
\small
\resizebox{\linewidth}{!}{%
\begin{tabular}{lcccccccc}
\toprule
 & plateau & $\Gamma$, plateau & \multicolumn{5}{c}{relative uncertainty (\%)} & closed form \\
\cmidrule(lr){4-8}
Specimen & (mm) & (mm$^{2}$\,s$^{-1}$) & reading & image scale & front criterion & centreline & total & $\Gamma$ (mm$^{2}$\,s$^{-1}$) / $h_0$ (mm) \\
\midrule
Si10 & 6.7--16.9 & $0.52 \pm 0.07$ & 10 & 10 & 1 & $<1$ & 14 & 0.52 / 4.09 \\
Silica10 & 12.2--21.9 & $0.88 \pm 0.11$ & 7 & 10 & 2 & 4 & 13 & 1.10 / 5.72 \\
Si40 & 5.8--25.6 & $1.50 \pm 0.20$ & 9 & 10 & 2 & 1 & 13 & 1.30 / 0.00 \\
Silica40 & 15.5--22.5 & $2.08 \pm 0.38$ & 14 & 10 & 7 & $<1$ & 18 & 3.25 / 2.99 \\
\bottomrule
\end{tabular}}
\end{table}

\begin{table}[htbp]
\centering
\caption{\textbf{The hydraulic network model fitted to the four front records of Fig.~4a} (Supplementary Note~4). One rate is fitted per specimen, and the heights $h_t$ and $h_b$ follow from the shared shape factor $f=0.636$. The table lists the initial front position $h_0$, the evaporative flux $j_e$ (an upper bound only) and, in the last column, the root-mean-square deviation in front position. No parameter is constrained by a prior. The rates agree with Supplementary Table~\ref{si:tab:trunkfit}, except that of Silica40, which also carries the fast contact regime.}
\label{si:tab:network}
\small\setlength{\tabcolsep}{6pt}
\begin{tabular}{lccccccc}
\toprule
Specimen & $\varphi$ & $\Gamma$ & $h_t$ & $h_b$ & $h_0$ & $j_e$ & r.m.s.d. \\
 & (--) & (mm$^{2}$\,s$^{-1}$) & (mm) & (mm) & (mm) & (mm\,h$^{-1}$) & (mm) \\
\midrule
Si10     & 0.887 & 0.505 & 18.5 & 10.6 & 3.21 & 0.18 & 0.356 \\
Silica10 & 0.813 & 0.982 & 22.3 & 12.7 & 5.41 & 0.12 & 0.351 \\
Si40     & 0.563 & 1.335 & 25.7 & 14.7 & 0.00 & 0.00 & 0.877 \\
Silica40 & 0.470 & 2.854 & 21.7 & 12.4 & 3.56 & 0.71 & 0.456 \\
\bottomrule
\end{tabular}
\end{table}

\begin{table}[htbp]
\centering
\caption{\textbf{Model-free $\sqrt{t}$ fits to the raw balance records of one four-branch Silica10 tree fed through three inlets.} $m(t)=m_0+\alpha\sqrt{t-t_0}$ is fitted over $5$--$100$~s, with $t_0$ read from the raw record. $\Gamma=(\alpha/\rho\varphi A)^{2}$ follows with the printed inlet cross-section $A$ and $\varphi=0.81$, without a transport model, and is the rate of the conduit each wiring fills first. The spread between the runs is the apparent trunk-to-branch contrast that Supplementary Note~4 traces to bath-fed grooves and immersed inlets, not to the material.}
\label{si:tab:alphafit}
\small
\resizebox{\linewidth}{!}{%
\begin{tabular}{lccccc}
\toprule
Configuration & $\alpha$ (mg\,s$^{-1/2}$) & $m_0$ (mg) & r.m.s.\ (mg) & $A$ (mm$^{2}$) & $\Gamma$ (mm$^{2}$\,s$^{-1}$) \\
\midrule
trunk $\to$ branches                        & $2.612\pm0.014$ & $58.37\pm0.10$ & 0.624 & 3.19 & 1.03 \\
four roots $\to$ trunk $\to$ branches       & $7.758\pm0.021$ & $184.48\pm0.15$ & 0.935 & 6.56 & 2.15 \\
one root $\to$ trunk $\to$ branches         & $1.732\pm0.004$ & $44.65\pm0.03$ & 0.170 & 1.64 & 1.71 \\
\bottomrule
\end{tabular}}
\end{table}

\clearpage
\bibliographystyle{unsrtnat}
\setlength{\bibsep}{3.2pt plus 2pt minus 1pt}
\bibliography{references}

\end{document}